\documentclass[aps,prl,reprint,superscriptaddress,amsmath,amssymb,nofootinbib]{revtex4-2}
\usepackage{graphicx,xcolor,booktabs}
\newtheorem{theorem}{Theorem}
\newtheorem{lemma}{Lemma}
\newtheorem{corollary}{Corollary}

\makeatletter
\@ifundefined{proof}{\newenvironment{proof}{\par\noindent\textit{Proof.}\enspace}{\hfill$\square$\par}}{}
\makeatother
\usepackage{microtype}
\usepackage[hidelinks]{hyperref}
\newcommand{\eps}{\varepsilon}
\newcommand{\tr}{\operatorname{Tr}}
\newcommand{\E}{\mathbb E}
\newcommand{\arx}[1]{\href{https://arxiv.org/abs/#1}{arXiv:#1}}
\newcommand{\lead}[1]{\par\emph{#1.}\enspace\ignorespaces}
\newcommand{\stage}[2]{\par\leavevmode\phantomsection\pdfbookmark[0]{#2}{part#1}\emph{#2.}\enspace\ignorespaces}
\newcommand{\result}[2]{\par\smallskip\noindent\textbf{#1}\enspace\emph{(#2).}\enspace\ignorespaces}
\newcommand{\smref}[2]{\hyperref[#1]{#2}}
\hypersetup{pdftitle={Classical Feedback Enables Quadratic Savings in Distributed Quantum Readout}}
\ifdefined\pdfglyphtounicode
  \InputIfFileExists{glyphtounicode-cmex.tex}{}{}
\fi
\begin{document}
\title{Classical Feedback Enables Quadratic Savings in Distributed Quantum Readout}
\author{Yu Wang}
\email{wangyu@himis-sz.cn}
\affiliation{Hetao Institute of Mathematics and Interdisciplinary Sciences, Shenzhen, Guangdong 518017, China}
\author{Keren Li}
\email{likr@szu.edu.cn}
\affiliation{College of Physics and Optoelectronic Engineering, Shenzhen University, Shenzhen 518060, China}
\affiliation{Quantum Science Center of Guangdong-Hong Kong-Macao Greater Bay Area (Guangdong), Shenzhen 518045, China}
\hypersetup{pdfauthor={Yu Wang and Keren Li}}
\date{\today}
\begin{abstract}
How much quantum communication is required to estimate a joint observable across two laboratories while matching the sample complexity of a global measurement? For $N=\Theta(\eps^{-2})$ pairs of $n$-qubit registers with $2^n\geq\eps^{-2}$, we show that estimating a bounded observable to accuracy $\eps$ requires $\Theta(nN)$ qubits in the worst case under one-way communication, even if all samples are encoded jointly. With coherent access to all samples, adding classical feedback reduces the optimal cost to $\Theta(n\sqrt N)$ qubits. Our protocol coherently encodes information from the quantum samples as relative phases for quantum counting, while uniformly random classical replies specify the phase corrections needed to preserve interference. For a family of separable states, we identify a high-dimensional regime in which the optimal Fisher information at zero correlation grows linearly with the per-execution communication budget under one-way protocols and quadratically with feedback, up to saturation. Retaining $99\%$ of the quantum Fisher information with feedback requires only $\Theta(n\sqrt N)$ qubits, whereas full retention requires exactly $nN$ qubits.
\end{abstract}
\maketitle
\lefthyphenmin=3\righthyphenmin=3

\begingroup
\clubpenalty=6000\widowpenalty=10000\brokenpenalty=10000\frenchspacing
\abovedisplayskip=4.5pt plus 1pt minus 2pt\belowdisplayskip=\abovedisplayskip
\setlength{\textfloatsep}{11pt plus 1pt minus 2pt}
\stage{1}{Introduction}
Alice and Bob, working in separate laboratories, aim to estimate the expectation value of a joint observable. In each experimental run, they each receive an $n$-qubit register. What happens if Bob shifts his sequence of registers by one run before the measurement?

Consider the swap $F$. For independent copies of two fixed states, the mean swap $\langle F\rangle=\tr(\rho_A\rho_B)$ is independent of the pairing~\cite{swap1,swap2,cross,greganti,dalton,knorzer}, as in distributed inner product estimation~\cite{anshu,arun,gong}. Now suppose that in each run Alice receives a Haar-random pure state and Bob receives a second copy with probability $f$, or an independent draw otherwise. Neither laboratory alone can infer $f$, since both reduced states are maximally mixed. Yet shifting Bob's list by one run changes the mean swap from $f+(1-f)/d$ to $1/d$, where $d=2^n$.

In this example, all information about $f$ is encoded in the correlations between the two registers. How efficiently can two distant laboratories read out such correlations~\cite{sirius,tsang}? For general joint states, estimating $\langle F\rangle$ to error $\eps$ using only classical communication requires $\Theta(d/\eps^2)$ pairs in the worst case [Supplemental Material (SM), Sec.~\smref{sec:free}{E.1} \cite{sm}]. Direct swap measurements require only $N=\Theta(\eps^{-2})$ pairs~\cite{toolbox,dariano}. Alice can achieve this sample complexity by sending all her registers to Bob at a cost of $nN$ qubits [SM, Fig.~\smref{fig:routes}{S1}(b)].

For $d\ge\eps^{-2}$, we show that estimating a bounded joint observable at this sample size requires $\Theta(nN)$ qubits in the worst case under one-way communication, even if Alice encodes all $N$ registers jointly. With full coherent access to the samples, classical feedback reduces the optimal cost to $\Theta(n\sqrt N)$ qubits.

\stage{2}{The cost of distributed readout}Given $N$ independent copies of an unknown $\rho_{AB}$, Bob wants the mean of a prescribed Hermitian $O$ with $\|O\|_\infty\le1$. We keep the joint sample budget of order $\eps^{-2}$ pairs \cite{toolbox,dariano}.

Let $B$ count all qubits sent, including Bell halves and failed attempts. Classical messages are free. The laboratories receive no shared entanglement or preparation oracle. In a one-way protocol only Alice sends messages. She may encode all $N$ registers jointly. The feedback model also lets Bob reply. It even permits qubits in both directions, whereas our protocol uses only forward qubits and classical replies. Between resets the feedback protocol can touch at most $L$ pairs, $1\le L\le N$, counting every candidate in a superposition. Only classical records and untouched pairs survive a reset. How much can feedback save at a given $L$?

\begin{samepage}
\result{Theorem 1}{One prescribed observable}
Fix $N=\lceil C/\eps^2\rceil$ as a cap on every path. Require additive error $\eps$ with probability at least $2/3$ for $\tr(\rho_{AB}O)$. For sufficiently large fixed $C$, sufficiently small $\eps$ and $d\ge\eps^{-2}$, the optimal worst-case expected costs over states and Hermitian contractions are
\begin{equation}
 B^*_{\to}=\Theta_C(nN),\qquad
 B^*_{\rm fb}(L)=\Theta_C(nN/\sqrt L).
 \label{eq:main}
\end{equation}
The upper bounds hold on every path for each prescribed $O$. Both lower bounds already hold for the swap on separable inputs.
\par\end{samepage}

Since $N=\Theta(\eps^{-2})$, the one-way cost is of order $n/\eps^2$. With full coherent access ($L=N$), classical feedback reduces it to order $n\sqrt N$, or $n/\eps$ (SM, Secs.~\smref{sec:upper}{A.3}--\smref{sec:remote}{A.5}).

\stage{3}{Quantum counting with classical feedback}Imagine measuring the swap on each of $t\le L$ pairs in a batch. If $K$ outcomes are positive, the sample mean is $2K/t-1$. Since $K$ has standard deviation at most $\sqrt t/2$, resolving it to order $\sqrt t$ suffices for order $1/\sqrt t$ accuracy. Quantum counting \cite{count,bhmt} reaches this resolution in order $\sqrt t$ queries. But who has the signs?

In distributed search and related tasks \cite{bcwsearch,aa,raz,gapham,tang}, each party holds classical data. A sign string here could be sent for free, but neither laboratory holds it. Standard amplitude estimation needs a preparation circuit and its inverse \cite{kos}. We have only the samples.

The samples can imprint their signs on an address register [Fig.~\ref{fig:feedback}(a)]. For the swap, $U_i=F_i$ on pair $i$. The $U_i$ commute. Let $P_x$ project onto the joint eigenspace with eigenvalues $x_i=\pm1$. On this space the operation
\begin{equation}
 S=\sum_i|i\rangle\langle i|\otimes U_i,\quad
 \langle s|S|s\rangle=t^{-1}\sum_i U_i
 \label{eq:select}
\end{equation}
acts on the address as $S_x=\mathrm{diag}(x_i)$, with $|s\rangle=t^{-1/2}\sum_i|i\rangle$. Each call preserves $x$. For batch input $\Omega$, discarding the data averages over fixed sign strings since $\tr(P_x\Omega P_y)=0$ for $x\ne y$. Paths within one sector can still interfere.

For general $O$, Bob adds a qubit in $|0\rangle$ per pair. The Hermitian unitary $U$ with diagonal blocks $O,-O$ and off-diagonal blocks $\sqrt{I-O^2}$ then has mean $\mu=\tr(\rho_{AB}O)$ \cite{halmos}. Thus Eq.~(\ref{eq:select}) encodes the average of the $U_i$ for any $O$ \cite{qubit}.

For the signs $(+,+,+,-)$ the uniform address becomes $(1,1,1,-1)/2$. A Hadamard test gives a positive result with probability $3/4$, exactly as for a random pair. Applying $S_x$ again would undo the first call. Instead Alice reflects about $|s\rangle$ with $D=2|s\rangle\langle s|-I$, giving $(0,0,0,1)$. In general $DS_x$ rotates the span of $|s\rangle,S_x|s\rangle$ through an angle whose cosine is the sample mean $m_x=\sum_i x_i/t$ \cite{grover}.

To read this cosine, Alice prepares a sine-weighted clock \cite{clock,lu,agk}. Its levels $-q\le k\le q$ control powers $(DS)^k$ on the same batch. Round $j$ enables a call for $|k|\ge j$, reversing the reflection order for negative powers. All levels share $q$ calls. For either eigenphase, neighboring levels acquire a relative phase with cosine $m_x$. Measuring the normalized sum of the clock shift and its adjoint gives a bounded reading $Z$ of conditional mean $m_x$ and variance $\lambda_q(1-m_x^2)$, where $\lambda_q=\frac{q}{q+1}\tan^2[\pi/(2q+2)]\sim\pi^2/(4q^2)$. Averaging over sectors gives $\E Z=\mu$ and
\begin{equation}
 \mathrm{Var}(Z)=(1-\mu^2)\left[
 \underbrace{1/t}_{\text{sampling}}+
 \underbrace{(1-1/t)\lambda_q}_{\text{readout}}\right].
 \label{eq:variance}
\end{equation}

\begin{figure}[t]
\centering
\includegraphics[width=0.94\columnwidth]{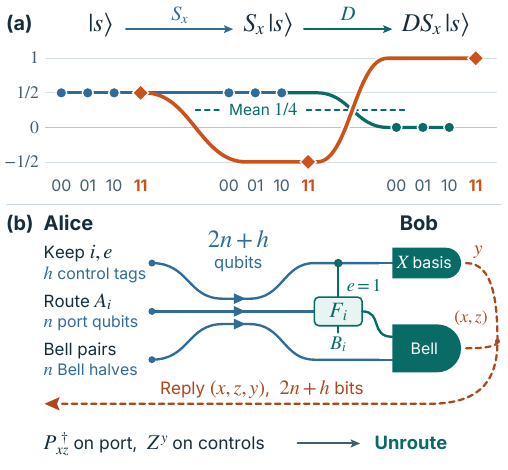}
\caption{(a) For signs $(+,+,+,-)$, reflection about the mean amplitude $1/4$ (dashed) concentrates the amplitude on $11$. The quantity of interest is the cosine $m_x$ of the rotation angle. (b) Bob reports Bell outcomes $(x,z)$ for the port and $X$-basis outcomes $y$ for the phase correction.}
\label{fig:feedback}
\end{figure}

Why does a classical reply suffice? Bob must return the selected register and erase the record of which register was selected. Teleportation~\cite{tele} accomplishes the first task, while a quantum eraser~\cite{herzog} accomplishes the second. Both leave corrections that Alice can perform using Bob's classical reply.

To implement a controlled call to $S$ across the two laboratories, Alice routes $A_i$ to a port and coherently copies the address and enable bit into $h=1+\lceil\log_2 t\rceil$ tags. She sends the port, tags and halves of $n$ Bell pairs [Fig.~\ref{fig:feedback}(b)]. Bob applies the selected gate and teleports the port back. Measuring the tags in the $X$ basis reveals no address. Outcome $y$ leaves a known phase $(-1)^{u\cdot y}$ on each control string $u$ (address and enable bit). Alice uses Bob's reply to correct the port Pauli and these phases, then reverses the route. For a fixed schedule these replies are jointly uniform on every input (SM, Sec.~\smref{sec:remote}{A.5}). Fresh random bits would leave the phase errors uncorrected. Alice sends Bob the final clock reading.

Each call costs $2n+h=O(n)$ qubits, compared with $nt$ for sending the whole batch. Choose $q=O(\sqrt t)$ so that $(t-1)\lambda_q\le1$. Weighting independent batch readings by $t/N$ gives variance at most $2/N$ by Eq.~(\ref{eq:variance}). Chebyshev's inequality gives the required confidence. Filling batches of size $L$ before the last partial batch costs $O(nN/\sqrt L)$ qubits in total.

\emph{Why one cannot do better.} An estimate of the swap with error $\eps$ must distinguish $f=0$ from $f=5\eps$ in the introductory example. A complete set of mutually unbiased bases gives the same source, with basis and vector labels hidden from both parties. After one-way encoding, give a decoder Alice's classical record, the basis of a random run and all earlier labels. A reliable test lets the decoder guess that run's vector index from Alice's quantum message with constant average success. Even though the decoder may choose a different measurement for each run, this requires order $nN$ qubits. With feedback, protocols may adapt and stop early. We bound the slope of the probability of accepting $f=0$ within budget throughout $0\le f\le5\eps$. Its value at zero alone would not suffice (SM, Secs.~\smref{sec:families}{B.1}--\smref{sec:cut-converse}{B.3}).

The bounds in Theorem~1 also hold for a spatial reflection \cite{elben} and a swap-based entanglement test (SM, Sec.~\smref{sec:D}{D}). For product inputs the protocol estimates the overlap. The corresponding lower bound remains open.

\stage{4}{Fisher information under limited communication}For $t=N$, order $\sqrt N$ calls bring the readout noise in Eq.~(\ref{eq:variance}) down to the sampling noise. If the link can carry fewer qubits, how much does feedback still help?

We return to the pairing problem used to prove the lower bounds in Theorem~1. There we fixed the precision and minimized the worst-case expected cost. We now cap each execution at $b$ qubits and ask how much Fisher information Bob's record retains about the pairing rate $f$ at $f=0$. Averaging over the preparations gives the separable state
\begin{equation}
 \rho_f=(1-f)\frac{I}{d^2}+f\frac{I+F}{d(d+1)},\qquad 0\le f\le1 .
 \label{eq:source}
\end{equation}

The state remains positive semidefinite for $-1\le f<0$. This extension gives a two-sided derivative at zero, with no probability interpretation for negative $f$. Write $\mu_f=\tr(F\rho_f)$. The swap signs have probabilities $(1\pm\mu_f)/2$. Within each sign sector the state is fixed. Given the count $K$ of positive signs, their order is independent of $f$. Thus $K$ contains all the Fisher information \cite{bcfi}. At independence ($f=0$) the quantum Fisher information is
\begin{equation}
 J=\mathcal J_N(0)=\frac{(\partial_f\E_f K|_{f=0})^2}{\mathrm{Var}_0(K)}
 =N\frac{d-1}{d+1}.
 \label{eq:jmain}
\end{equation}
The score (log-likelihood derivative) $s_0(K)=2dK/(d+1)-N$ has variance $J$. Bob's record $Y$, including failures, has score $\E_0[s_0(K)\mid Y]$. Its variance $I_Y=\mathcal I_Y(0)$ is the Fisher information Bob retains, a fraction $I_Y/J$ of the total.

With classical communication alone the optimum is $\Theta(N/d)$ [SM, Sec.~\smref{sec:free}{E.1}]. Comparing outcomes in a common basis already yields $J/(d+1)$.

\begin{samepage}
\result{Theorem 2}{Information under a hard cap}
For the states of Eq.~(\ref{eq:source}) at $f=0$, let $I^*(b)$ be the supremum of $I_Y$ subject to $B\le b$ on every path. Fix $0<\gamma<1$, let $N\le d^{1-\gamma}$ and put $r=b/n\ge4$. With full coherent access ($L=N$),
\begin{align}
 I^*_{\to}(b)&=\Theta_\gamma(\min\{N,r\}),\nonumber\\
 I^*_{\rm fb}(b)&=\Theta_\gamma(\min\{N,r^2\}).
 \label{eq:budgetmain}
\end{align}
\end{samepage}

\pagebreak[2]
Consider a link that can carry $N^{1/4}$ registers. Even a joint one-way encoding recovers only order $N^{1/4}$ information. With feedback the same link recovers as much as a joint measurement on order $\sqrt N$ pairs [Fig.~\ref{fig:batch}(a)].

The clock explains the quadratic growth. Set $t=N$ and $q=\lfloor b/(2n+h)\rfloor=\Theta(r)$. The covariance of $Z$ with its score equals $\partial_f\mu_f$. Cauchy--Schwarz and Eq.~(\ref{eq:variance}) give
\begin{equation}
 I_Z\ge J/[1+(N-1)\lambda_q].
 \label{eq:attained}
\end{equation}
For $1\ll q\ll\sqrt N$, readout noise dominates and $q$ calls recover at least order $q^2$ information. For $q\gg\sqrt N$, sampling noise dominates. Additional calls now reduce the \emph{deficit}, bounded above by $J(N-1)\lambda_q$.

Direct transmission is nearly optimal among all one-way encodings. For every $N$,
\begin{equation}
 I_Y/J\le \E_0 B/(nN)+O(1/d).
 \label{eq:oneconstant}
\end{equation}
For each encoding branch $c$ with operator $K_c$, retaining a large fraction of $J$ requires high entropy of the normalized $K_c^\dagger K_c$ \cite{fang}. This entropy in bits cannot exceed the number of qubits sent on that branch, so averaging gives Eq.~(\ref{eq:oneconstant}) (SM, Sec.~\smref{sec:sharp}{C.3}). Sending $\min(N,\lfloor r\rfloor)$ registers achieves the linear order.

\emph{Why $r^2$ is the limit.} By Eq.~(\ref{eq:source}), each outcome probability $p_y(f)$ is a polynomial. In the regime of Theorem~2, even with feedback, $b$ qubits limit its effective degree to $O_\gamma(b/n)$. After partial transposition, each factor of $f$ contributes at most $2/d$ in trace norm, while each transmitted qubit can compensate by a factor of two. Summing over subsets of $j$ pairs gives
\begin{equation}
 \sum_y |[f^j]p_y(f)|\le 2^b\binom Nj(2/d)^j .
 \label{eq:polynomial}
\end{equation}
For $N\le d^{1-\gamma}$, the right-hand side is at most $2^{b-(\gamma n-1)j}$ since $\binom Nj\le N^j$. Thus the total absolute coefficient mass $\tau$ above degree $k=\lceil16r/\gamma\rceil$ is $o(N^{-2})$ as $d$ grows.

Fisher information is four times the squared speed of the vector $(\sqrt{p_y(f)})_y$ as $f$ varies. Adding the absolute tail mass to each truncated polynomial makes it nonnegative on $[-1,1]$. With $f=\sin 2z$, each becomes the squared modulus of a wave with frequencies in $[-k,k]$ \cite{fejer}. Taking moduli cannot increase the speed of the vector of waves. Bernstein's inequality \cite{bernstein} bounds its speed by $k$ times its maximum norm. Restoring the original probabilities adds at most $N^2\tau$, even for rare outcomes (SM, Sec.~\smref{sec:budgetfi}{C.2}). Thus
\begin{equation}
 I_Y\le k^2(1+2\tau)+N^2\tau=O_\gamma(r^2).
 \label{eq:square}
\end{equation}
This matches the quadratic gain of the clock in Eq.~(\ref{eq:attained}). The restriction on $N$ matters. At $N=d$, screening for matching subspaces lets the information grow with $n$ even at $r=4$ (SM, Sec.~\smref{sec:blocksfi}{C.7}).

For a full batch of $L$ pairs, readout and sampling noise become comparable after $\Theta(\sqrt L)$ calls. Further calls can probe fresh batches. With resets, Theorem~2 becomes
\begin{equation}
 I^*_{\rm fb}(b,L)=\Theta_\gamma(\min\{N,r^2,r\sqrt L\}).
 \label{eq:resetfi}
\end{equation}
The quadratic law is specific to a hard cap. With only $\E_0B\le b$, the optimum is $\Theta_\gamma(\min\{N,r\sqrt L\})$. For $L=N$ and $r<\sqrt N$, spend order $n\sqrt N$ qubits to recover order $N$ information with probability of order $r/\sqrt N$. Otherwise stop. Keeping a record of this choice scales cost and information by the same factor. Adaptive spending cannot improve this order (SM, Secs.~\smref{sec:blocksfi}{C.7}--\smref{sec:adaptivefi}{C.8}).

\begin{samepage}\stage{7}{The cost of information retention}Theorem~2 determines the retained information only up to constant factors, so it cannot distinguish keeping half of $J$ from keeping all of it. Yet these targets place very different demands on how well Bob must know the count $K$ [Fig.~\ref{fig:batch}(b)]. Since the score is affine in $K$, total variance gives
\begin{equation}
 \ell_Y=1-I_Y/J
 =\frac{\E_0[\mathrm{Var}_0(K\mid Y)]}{\mathrm{Var}_0(K)} .
 \label{eq:residual}
\end{equation}\end{samepage}
At $99\%$ retention the rms uncertainty can be a tenth of the original standard deviation. At $100\%$ Bob must distinguish even neighboring counts.

\begin{samepage}
\result{Theorem 3}{Cost of information retention}
Minimize $\E_0B$ subject to $\ell_Y\le\ell$ for Eq.~(\ref{eq:source}). Fix $C'>0$ and $0<\alpha_0<1$. As $N\to\infty$ with $N\le C'd$, uniformly for $1\le L\le N$ and $0\le\ell\le1-\alpha_0$,
\begin{equation}
 B^*_{\to}=\Theta(nN),\quad
 B^*_{\rm fb}=\Theta\!\left(\frac{nN}{\sqrt{1+\ell L}}\right).
 \label{eq:precision}
\end{equation}
The same orders hold for a hard cap. At zero loss both costs equal $nN$ for every $n,N$.
\end{samepage}

\begin{figure}[b]
\centering
\includegraphics[width=0.965\columnwidth]{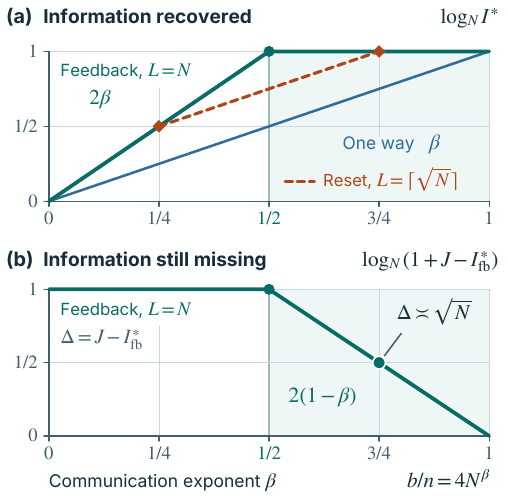}
\caption{Limiting exponents under the cap $b/n=4N^\beta$. (a) Feedback doubles the initial slope. For $L=\lceil\sqrt N\rceil$ the slope returns to one at $\beta=1/4$ (Theorem~2 with resets). (b) At $L=N$ the deficit $\Delta=J-I^*_{\rm fb}$ keeps falling after $I^*_{\rm fb}$ reaches order $N$. The plateau in (a) does not determine the retained fraction. Panel (b) shows that it approaches one for $\beta>1/2$.}
\label{fig:batch}
\end{figure}

At $L=N$, Eq.~(\ref{eq:precision}) gives the resolution trade-off of quantum counting. Allowing an rms uncertainty $\sigma=\sqrt{\ell\,\mathrm{Var}_0(K)}$ in the count $K$ costs order $nN/(1+\sigma)$ qubits, provided $\sigma$ stays a fixed fraction below the prior spread $\sqrt{N(1-d^{-2})}/2$.

\begin{samepage}
Consider $n=20$ and $L=N=65{,}536$. The count has standard deviation close to $128$, so $99\%$ retention allows about $13$ counts of rms uncertainty. With $228{,}000$ qubits, any one-way protocol retains at most $17.4\%$ of $J$, while our clock retains at least $99\%$. It uses $4000$ replies totaling $228{,}000$ classical bits and $1{,}310{,}720$ data qubits per site (SM, Sec.~\smref{sec:hardware}{E.3}).
\par\end{samepage}

Why is exact retention so costly? At zero loss $Y$ must determine $K$, hence also the parity $(-1)^{N-K}$, the sign of the swap of two entire $d^N$-dimensional registers. The fixed-supply argument is related to positive-partial-transpose discrimination of states and Werner--Holevo channels \cite{zhu,whcost}. For variable costs the same partial transpose applied to all cost classes on a common Bell supply gives $\E_0 2^{-B}\le d^{-N}$. Jensen's inequality forces $\E_0 B\ge nN$.

For $L=N$ measure the allowed loss in units of one pair's information, $\Lambda=N\ell$. The price is then of order $nN/\sqrt{1+\Lambda}$. A loss budget worth just one pair still requires order $nN$ qubits. Equivalently, for $n\sqrt N\lesssim b=o(nN)$ the missing information $J-I^*_{\rm fb}$ falls as $(nN/b)^2$ [Fig.~\ref{fig:batch}(b)]. A fractional loss of $\ell=N^{-1/2}$ permits an rms uncertainty of order $N^{1/4}$ in $K$ [Eq.~(\ref{eq:residual})] and reduces the feedback cost to order $nN^{3/4}$. Thus, the retained fraction of Fisher information approaches unity, while the communication cost relative to direct transmission vanishes as $N^{-1/4}$.

For coarser resolution replace parity by $e^{i\theta(2K-N)}$. At $L=N$ choose $\theta$ a small multiple of $(1+\ell N)^{-1/2}$. Equation~(\ref{eq:residual}) lets Bob predict this phase with constant correlation. Let $p(f)$ be the expected complex conjugate of Bob's prediction, with paths over budget contributing zero. Evaluating $p$ at a complex $f$ of magnitude $O(\theta)$ then requires growth $\exp[\Omega(N\theta^2)]$. A bounded degree-$k$ polynomial grows at most as $\exp[O(k\theta)]$. For large $N\theta^2$ this forces order $N\theta$ degrees, giving the cost in Eq.~(\ref{eq:precision}) by Eq.~(\ref{eq:polynomial}). The argument extends to groups of complete batches (SM, Secs.~\smref{sec:fraccost}{C.5}--\smref{sec:near}{C.6}).

To attain these costs, send a batch of size $t$ directly for $\ell t\le1$. Otherwise choose the least $q$ with $(t-1)\lambda_q\le\ell/(1-\ell)$ in Eq.~(\ref{eq:attained}) for that batch (SM, Sec.~\smref{sec:precision}{C.4}).

\stage{8}{Conclusion}With full coherent access, classical feedback can reduce the worst-case quantum communication cost of distributed readout by a factor of order $\sqrt N$. Bob's uniformly random replies specify the corrections that let Alice reuse the samples coherently. In the regime of Theorem~2, feedback changes the scaling of the optimal Fisher information with the per-execution communication budget from linear to quadratic, up to saturation.

In the pairing model at $f=0$, even a growing uncertainty in the count $K$ is compatible with a vanishing fractional loss of Fisher information [Eq.~(\ref{eq:residual})]. For $L=N$ and $N=O(d)$, nearly all the information can thus be retained at a vanishing fraction of the direct transmission cost [Eq.~(\ref{eq:precision})]. Our results show that spatially separated laboratories can approach the sensitivity of a global measurement without resolving its exact outcome.

Full retention, however, requires Bob to determine $K$ exactly, including its parity. At $f=0$, this single bit carries an exponentially small fraction of the Fisher information about $f$ (SM, Sec.~\smref{sec:fraccost}{C.5}). Yet reading it out without error costs exactly $nN$ qubits, as much as sending all of Alice's registers.

\lead{Data availability}All derivations appear here or in the Supplemental Material. No experimental data were used.
\begin{samepage}\lead{AI Use Disclosure}
Under the authors' direction, \mbox{OpenAI} ChatGPT (Codex, GPT-6) and Anthropic Claude Sonnet 5.5 assisted with literature searches, mathematical derivations, proof development, numerical checks, figure preparation, and manuscript revision. The authors verified the mathematical arguments and numerical results and take full responsibility for the manuscript.\par\end{samepage}

\begingroup\linespread{0.84}\lineskiplimit=-0.3pt

\endgroup
\endgroup
\microtypesetup{activate=false}

\onecolumngrid
\clearpage
\begin{center}
{\large\bfseries Supplemental Material}
\end{center}
\raggedbottom
\setlength{\parindent}{1.2em}
\setlength{\parskip}{.75pt plus .5pt}
\renewcommand{\arraystretch}{1.16}
\clubpenalty=8000\widowpenalty=8000
\emergencystretch=2em
\fontsize{10.95}{13.72}\selectfont
\setcounter{equation}{0}
\setcounter{table}{0}
\setcounter{figure}{0}
\renewcommand{\thefigure}{S\arabic{figure}}
\renewcommand{\theHfigure}{sm.figure.\arabic{figure}}
\renewcommand{\theequation}{S\arabic{equation}}
\renewcommand{\theHequation}{sm.eq.\arabic{equation}}
\renewcommand{\thetable}{S\arabic{table}}
\renewcommand{\theHtable}{sm.table.\arabic{table}}
\newcounter{smsection}
\newcounter{smsubsection}[smsection]
\renewcommand{\thesmsection}{\Alph{smsection}}
\renewcommand{\thesmsubsection}{\thesmsection.\arabic{smsubsection}}
\providecommand{\theHsmsubsection}{}
\renewcommand{\theHsmsubsection}{sm.\arabic{smsection}.\arabic{smsubsection}}
\newcommand{\reservespace}[1]{\par\begingroup
\dimen0=#1\relax\vskip0pt plus\dimen0\penalty-100\vskip0pt plus-\dimen0
\vskip\dimen0\penalty9999\vskip-\dimen0\vskip0pt\endgroup}
\newcommand{\smhead}[1]{\reservespace{9\baselineskip}\addvspace{14pt}\nobreak
\refstepcounter{smsection}\pdfbookmark[0]{\thesmsection. #1}{sm.\thesmsection}
\noindent{\bfseries\large\thesmsection\quad #1}\par\nobreak\vspace{4pt}\nobreak\ignorespaces}
\newcommand{\smsub}[1]{\reservespace{6\baselineskip}\addvspace{10pt}\nobreak
\refstepcounter{smsubsection}\pdfbookmark[1]{\thesmsubsection. #1}{sub.\thesmsubsection}
\noindent{\bfseries\thesmsubsection\quad #1}\par\nobreak\vspace{3pt}\nobreak\ignorespaces}
\newcommand{\smpar}[1]{\reservespace{3\baselineskip}\addvspace{4pt}\noindent{\itshape #1}\enspace\ignorespaces}
\phantomsection\label{contentspage}\pdfbookmark[0]{Supplemental Material}{smcontents}
\begingroup
\setlength{\parindent}{0pt}\setlength{\parskip}{0pt}
\fontsize{10.75}{13.9}\selectfont
\newcommand{\sectionentry}[2]{%
  \noindent\hyperref[#1]{\makebox[2.25em][l]{\textbf{\ref*{#1}}}\textbf{#2}\enspace\dotfill\enspace\textbf{\pageref*{#1}}}\par}
\newcommand{\subentry}[2]{%
  \noindent\hspace*{1.25em}\hyperref[#1]{\makebox[2.65em][l]{\ref*{#1}}#2\enspace\dotfill\enspace\pageref*{#1}}\par}
\sectionentry{sec:A}{From State Comparison to Distributed Quantum Readout}
\subentry{sec:model}{One experiment and three ways to read it}
\subentry{sec:access}{Communication model and the fixed-confidence result}
\subentry{sec:upper}{From a joint observable to an address phase}
\subentry{sec:clock}{Repeated reflections and a sine clock}
\subentry{sec:remote}{A remote call, uniform replies and the total cost}

\vspace{8pt}
\sectionentry{sec:B}{Communication Lower Bounds}
\subentry{sec:families}{A common test for both communication models}
\subentry{sec:oneway}{A one-way lower bound from label recovery}
\subentry{sec:cut-converse}{How far feedback can reduce communication}
\subentry{sec:confidence-ext}{Extension to arbitrary confidence}

\vspace{8pt}
\sectionentry{sec:C}{Statistical Information and the Cost of Precision}
\subentry{sec:localinfo}{The information in a count}
\subentry{sec:budgetfi}{Fisher information under a hard cap}
\subentry{sec:sharp}{What a collective one-way encoding can retain}
\subentry{sec:precision}{The precision theorem and an attaining protocol}
\subentry{sec:fraccost}{Two limits of resolution: a fixed fraction and exact retention}
\subentry{sec:near}{From parity to a phase at variable resolution}
\subentry{sec:blocksfi}{Communication budgets near the dimension scale}
\subentry{sec:adaptivefi}{An upper bound for adaptive spending}

\vspace{8pt}
\sectionentry{sec:D}{Further Physical Applications}
\subentry{sec:baseline}{State comparison and correlations between laboratories}
\subentry{sec:negative}{Distributed entanglement detection}
\subentry{sec:reflection}{Reflection of a spin interval}

\vspace{8pt}
\sectionentry{sec:E}{Resource Limits and Finite-Size Performance}
\subentry{sec:free}{Sample cost without a quantum channel}
\subentry{sec:screen}{Sending qubits only on matching blocks}
\subentry{sec:worked}{Finite communication, memory and rounds}
\par\vspace{7pt}\hrule height .35pt\vspace{5pt}
\fontsize{10}{12.5}\selectfont
\newcommand{\letterproof}[3]{\noindent\makebox[6.8em][l]{\textbf{Theorem #1}}\makebox[12em][l]{#2}#3\par}
\letterproof{1}{Cost of one mean}{\ref{sec:upper}--\ref{sec:remote} and \ref{sec:families}--\ref{sec:cut-converse} (Theorem~\ref{thm:main})}
\letterproof{2}{Information at fixed cost}{\ref{sec:localinfo}--\ref{sec:sharp}, with resets in \ref{sec:blocksfi}--\ref{sec:adaptivefi} (Theorem~\ref{thm:allbudgets})}
\letterproof{3}{Cost of precision}{\ref{sec:precision}--\ref{sec:near} (Theorem~\ref{thm:precision})}
\vspace{4pt}\hrule height .35pt
\endgroup

\smhead{From State Comparison to Distributed Quantum Readout}\label{sec:A}
\smsub{One experiment and three ways to read it}\label{sec:model}
Two processors prepare one register each per run. How much does the comparison depend on matching the run numbers? For independent preparations with fixed marginal states, any pairing gives the same swap mean. If the processors share a source, the two measurements
\[
 \text{same run:}\quad \tr(F\rho_{AB}),\qquad
 \text{different runs:}\quad \tr(\rho_A\rho_B)
\]
can disagree even when both local states are maximally mixed. A simultaneous relabeling of the lists preserves the first quantity. Shifting just one list by a run probes the second. Section~\ref{sec:baseline} uses the difference to isolate the contribution from correlations.

\smpar{What can be compared locally.}
For $O=F$ and independent inputs, the overlap $\tr(\rho_A\rho_B)$ is the numerator in the comparison of Ref.~\cite{cross}. Its normalization there divides by $\max\{\tr\rho_A^2,\tr\rho_B^2\}$. The squared Uhlmann fidelity is $\|\sqrt{\rho_A}\sqrt{\rho_B}\|_1^2$. Two identical maximally mixed states have raw overlap $1/d$ and both normalized similarities equal one. Repeating a fixed product preparation makes the pairing immaterial. For general joint inputs a comparison across independent runs gives only the marginal overlap.

The product case includes pure-state comparison and purity measurement \cite{swap1,swap2,knorzer}. Shared random bases have been used across platforms and between modules \cite{greganti,dalton,zhucross,wumod,toolbox}. The cost of comparing two independent states depends on the allowed measurements \cite{zhengdipe,huanglocal}, state structure \cite{hinsche} and quantum communication \cite{arun,gong}. Related protocols compare processes and channels \cite{zhengproc,zhengchannel}. Our lower bounds use correlations within a run. Two networked processors \cite{main,photonic} can hold just such a joint output. Interferometry illustrates the role of correlations \cite{sirius,tsang,optical,telescopy}, without requiring a particular optical source model here.

\smpar{The sample cost of local comparison.}
In Fig.~\ref{fig:routes}(a), measuring both registers in a shared random basis allows a comparison using only classical records. For arbitrary joint inputs the worst-case sample cost of estimating the same-run swap mean at fixed confidence grows as $d/\eps^2$, with $d=2^n$ (Sec.~\ref{sec:free}). In (b), sending one register per run lets Bob measure the swap on each pair and average the outcomes~\cite{dariano}. Can we keep its sample budget while sending fewer qubits? In (c), the choice of which pair uses the link remains coherent. One logical call can then involve the entire batch. Section~\ref{sec:screen} examines a different option, sending qubits only after a local comparison succeeds.

\begin{figure}[!htb]
\centering
\includegraphics[width=.99\linewidth]{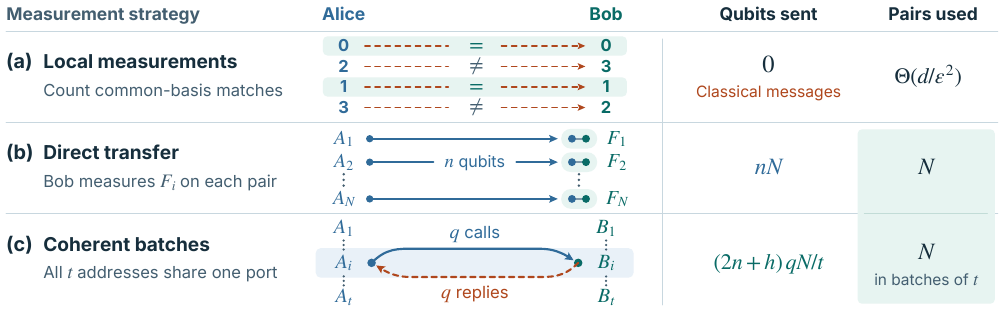}
\caption{Three ways to estimate the same-run swap mean for arbitrary joint inputs. Panel (a) gives the optimal worst-case sample order without a quantum link (Sec.~\ref{sec:free}). Panels (b) and (c) use $N=\lceil C/\eps^2\rceil$ at fixed confidence, with $C$ sufficiently large and $d=2^n\ge\eps^{-2}$. For $t\mid N$, $h=1+\lceil\log_2 t\rceil$ and $q=O(\sqrt t)$ as chosen in Sec.~\ref{sec:budget}, panel (c) costs $O(nN/\sqrt t)$ qubits. In (c) the shaded pair is one component of the address superposition. Each of the $q$ replies per batch carries $2n+h$ bits.}
\label{fig:routes}
\end{figure}

\smpar{The general task.}

Alice receives $A_i$ and Bob receives $B_i$ in run $i$. Each register contains $n$ qubits. Their joint state $\rho_{AB}$ is unknown and independent of the run index. For one known Hermitian contraction $O$ the goal is an estimate of $\mu=\tr(\rho_{AB}O)$ within $\eps$ with probability at least $1-\delta$. Our inputs are independent across runs. Within a run they may be correlated.

Measuring $O$ on every pair would give independent bounded readings. Equivalently, let $O_i$ act on pair $i$ and set $\bar O=N^{-1}\sum_i O_i$. On $\Omega_0=\rho_{AB}^{\otimes N}$ the disjoint terms commute, and $\tr(\Omega_0 O_iO_j)=\mu^2$ for $i\ne j$. Consequently
\[
 \tr(\Omega_0\bar O)=\mu,\qquad
 \tr(\Omega_0\bar O^2)=\frac{\tr(\rho_{AB}O^2)}N+\frac{N-1}N\mu^2,\qquad
 \mathrm{Var}_{\Omega_0}(\bar O)=\frac{\mathrm{Var}_{\rho_{AB}}(O)}N .
\]
The variance specifies the precision to match. It does not say how to implement the measurement at separated sites.

\smsub{Communication model and the fixed-confidence result}\label{sec:access}

Fix an error probability $0<\delta\le1/3$ and put $H=\ln(1/\delta)$. A test must achieve this error bound under each hypothesis. An estimate must be within $\eps$ of the target with probability at least $1-\delta$ on every allowed input. The target is specified before readout. The processors have only the completed outputs of the experiment and no oracle for their preparation.

For general confidence the copy cap $N=\lceil CH/\eps^2\rceil$ applies on every execution. For the Letter at fixed confidence we absorb $H$ into $C$. The communication cost $B$ counts the qubits sent on that execution, including qubits spent on failed branches. Equivalently we count fresh Bell pairs. Sending half a locally prepared pair establishes one shared pair, and teleportation consumes one pair to transmit one qubit with the permitted classical messages \cite{tele}. With feedback, even a backward quantum transmission can be implemented by distributing a pair forward and sending the classical corrections backward. Shared randomness and permitted classical messages are free. There is no free shared entanglement or catalyst, and discarded resources earn no refund.

\smpar{Coherent access.}
With feedback, at most $L$ copies may be touched between full resets, where $1\le L\le N$. Accessing either half counts the copy. A coherently addressed operation counts every candidate pair on which it acts. The set of newly accessed pairs, the reset decisions and the costs are classical path records. Since unused pairs are independent and identically distributed, we may relabel them at first access while preserving the pairing. After a reset the processors may retain arbitrary classical records and entirely untouched inputs. They discard both halves of every touched copy and all quantum workspace. For example, keeping one ancilla coherent across a sequence of $t$ inputs places all $t$ in a single batch. We write $M=\min\{L,\eps^{-2}\}$ for the batch size that enters the bound.

An explicit example will give a communication upper bound for any one prescribed observable. For expectation estimation with coherent state preparation see Ref.~\cite{kos}. The lower bounds will use sources with hidden labels. Their role differs from that of known bit strings in distributed search, counting and communication problems \cite{bcwsearch,aa,raz,gapham,tang}. Other settings compare the power of local protocols with different patterns of interaction \cite{ch,lim,wak} or study strong converses and error exponents under rate constraints \cite{cheng,zero}.

\smpar{One batch, many calls.}
For equal batches the input can be grouped as
$\Omega_0=(\rho_{AB}^{\otimes t})^{\otimes N/t}$.
Here $N$ counts runs, $L$ bounds pairs touched between resets, $t\le L$ is the size we choose, and $q$ counts controlled calls on those same $t$ pairs. Each address selects one entire pair. With $n=3$, $N=12$ and $t=4$, each site can process three successive batches of 12 data qubits each if the inputs arrive in batches. The experiment supplies 36 data qubits per site. Storage of inputs delivered in advance is additional. The reset rule constrains access. The hardware may have additional memory.

If a batch of size $t_b$ yields an unbiased score $Z_b$ of variance at most $c/t_b$, then on disjoint independent batches with fresh work registers and independent randomness,
\[
 \widehat\mu=\frac1N\sum_b t_b Z_b,\qquad
 \mathrm{Var}(\widehat\mu)=\frac1{N^2}\sum_b t_b^2\mathrm{Var}(Z_b)\le\frac cN .
\]
This includes a shorter final batch. In the example it gives the ordinary mean of three scores. The variance calculation is specific to our implementation. The converses allow adaptive protocols with classical records carried between batches.

In the strictly one-way model Alice may encode all $N$ inputs together. She alone sends messages, including unlimited classical bits. Their lengths depend only on her classical record. Bob makes the decision and cannot signal by timing or requests.

Resource requests and cumulative counts are classical and recorded when incurred. Protocols terminate almost surely, with classical records on standard Borel spaces. The transcript used in the proofs includes private records, costs and stopping flags. This convention gives the analyst access to those records while leaving the communication rules unchanged.

We use regular conditional laws. Conditional identities hold almost surely in the prior history. For a continuous instrument outcome we work with a density on each message-length sector, using the outcome law for a maximally mixed input as reference. Indeed, a positive effect of zero trace vanishes. The reference law therefore dominates every input law, and taking matrix entries of the Choi measure gives a completely positive density almost everywhere. Section~\ref{sec:twoconstraints} gives a common dominating law for the parameter-dependent transcripts.

\smpar{The target of the proof.}
At failure probability $1/3$, $N=\lceil C/\eps^2\rceil$ and $d\ge\eps^{-2}$, for sufficiently large fixed $C$ and small $\eps$, Theorem~1 of the Letter gives
\[
 B^*_{\to}=\Theta_C(nN),\qquad
 B^*_{\rm fb}(L)=\Theta_C(nN/\sqrt L).
\]
These are worst-case expected qubit costs. We first give a pathwise upper bound for every prescribed $O$. The lower bounds need only a swap on separable states with correlations within a run. They do not assert hardness for two independently prepared states or for every observable. Theorem~\ref{thm:main} specifies the tasks and the dependence on confidence.

\smsub{From a joint observable to an address phase}\label{sec:upper}

Had we measured $t$ binary signs, their count would have standard deviation at most $\sqrt t/2$. This is the scale on which an additional readout error is tolerable for estimating the mean. Our first problem is to make the count accessible without recording those signs or preparing another copy of the batch.

In a run-by-run measurement, the index $i$ labels a classical record. Here the same index labels a basis state $|i\rangle$ of Alice's address register. Each path acts on $(A_i,B_i)$ from the same run. By keeping the choice of pair coherent, we can make amplitudes for different choices interfere. The source prepares the runs independently.

\begin{figure}[!htb]
\centering
\includegraphics[width=.99\linewidth]{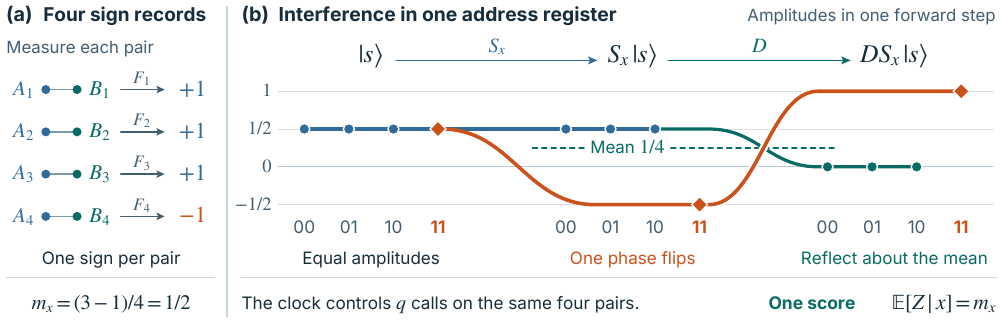}
\caption{What interferes. Both panels use the same four pairs in a joint swap sector with signs $(+,+,+,-)$. (a) A separate measurement gives a record per pair. (b) The four paths are alternatives in a single address register. The highlighted address $11$ acquires a minus sign. Reflecting about the mean amplitude $1/4$ takes that amplitude from $-1/2$ to $1$ and the other three to zero. This is one forward step of Fig.~\ref{fig:algorithm}. The phase correction in the Letter's Fig.~1(b) restores their relative phases for the next step. No sign record is made in (b).}
\label{fig:paths}
\end{figure}

The communication bound is uniform in $O$, although synthesizing a general $O$ locally may be expensive.
The counting subroutine of Tang \emph{et al.}~\cite{tang} has coherent access to classical bit strings at the two sites. Those strings can be sent directly under the free forward classical communication convention here. We must first obtain an operation on the address from the quantum samples, and its repeated use must be valid on the same data.

\begin{samepage}
\begin{lemma}[Exact batch variance]\label{lem:batch}
For integers $t,q\geq 1$, one batch of $t$ independent copies suffices
to produce a score $Z\in[-1,1]$ using at most
$q(2n+\lceil\log_2 t\rceil+1)$ forward qubits and classical feedback, or equivalently that many Bell pairs with classical communication. It obeys
\begin{align}
 \mathbb E Z&=\mu,\qquad
 \operatorname{Var}(Z)=(1-\mu^2)\left[\frac1t+
             \left(1-\frac1t\right)\lambda_q\right],\label{eq:batchvariance}\\
 \lambda_q&=\frac{q}{q+1}\tan^2\!\left(\frac{\pi}{2q+2}\right).
 \nonumber
\end{align}
\end{lemma}
\end{samepage}

The term $(1-\mu^2)/t$ is the variance we would get from learning all $t$ signs.
The remaining variance is the price of reading their mean with $q$ calls.
Since $\lambda_q=O(q^{-2})$, order $\sqrt t$ calls suffice to keep the second contribution no larger than the first. This balance explains the square root in the communication bound.
The construction draws on sine states in
quantum metrology and on unbiased estimation in the hybrid query model
\cite{clock,lu,agk}.

\noindent\textit{Proof of Lemma~\ref{lem:batch}.}\enspace
\emph{Step 1. Represent the observable by signs.}
The swap illustrates why a reflection is useful. Swapping twice returns every vector to itself, and $F=F^\dagger$. For $a<b$ define $|ab,\pm\rangle=(|a\rangle|b\rangle\pm|b\rangle|a\rangle)/\sqrt2$. Then
\[
 |aa\rangle\xrightarrow{\ F\ }|aa\rangle,\qquad
 |ab,+\rangle\xrightarrow{\ F\ }|ab,+\rangle,\qquad
 |ab,-\rangle\xrightarrow{\ F\ }-\,|ab,-\rangle .
\]
These vectors form an orthonormal basis. Thus every input vector has the decomposition
\[
 |\psi\rangle=|\psi_+\rangle+|\psi_-\rangle,\qquad
 |\psi_\pm\rangle=\frac{I\pm F}{2}|\psi\rangle,\qquad
 F|\psi_\pm\rangle=\pm|\psi_\pm\rangle .
\]
The components need not be normalized and either can vanish. The same operator serves as a gate and has a two-outcome spectral measurement.

An arbitrary $O$ may shrink a vector. To make the map norm preserving while keeping $O$ in its upper block, route the missing squared norm into a second block. Since $O$ is Hermitian and $\|O\|_\infty\le1$, its eigenvalues lie in $[-1,1]$. Thus $R_O=\sqrt{I-O^2}$ exists, commutes with $O$ and obeys $\|O\psi\|^2+\|R_O\psi\|^2=\|\psi\|^2$. Bob adds one qubit per copy for the Halmos dilation~\cite{halmos}
\[
 \widetilde\rho=|0\rangle\langle0|\otimes\rho_{AB},\qquad
 U=\begin{pmatrix}O&R_O\\R_O&-O\end{pmatrix},
 \qquad U^2=\begin{pmatrix}O^2+R_O^2&[O,R_O]\\{}[R_O,O]&O^2+R_O^2\end{pmatrix}=I .
\]
Now $U^\dagger=U$ and $\langle0|U|0\rangle=O$. In particular $\tr(\widetilde\rho U)=\mu$, while the increase in single-copy variance is $\tr[\rho_{AB}(I-O^2)]$. The ideal average of $t$ reflection signs has variance $(1-\mu^2)/t$, which need not coincide with the variance of the original observable averaged over $t$ pairs.
For the swap $F$ we can simply use $U=F$ without an extra qubit, setting $\widetilde\rho=\rho_{AB}$.
For the second observable $W=F-P$ in Sec.~\ref{sec:families}, $P=\sum_a|aa\rangle\langle aa|$ projects onto equal labels. We have $W^2=I-P$. Thus on equal labels $U$ flips the
extra qubit, and on unequal labels it swaps the data and applies a
Pauli $Z$ to that qubit. A reversible equality test can be uncomputed
afterward because swapping preserves equality.

The spectral projectors obey $I=P_++P_-$ and $U=P_+-P_-$. Hence
\[
 P_\pm=\frac{I\pm U}{2},\qquad
 p_\pm=\tr(\widetilde\rho P_\pm)=\frac{1\pm\mu}{2}.
\]
For $\Omega=\widetilde\rho^{\otimes t}$ let $U_i$ act on augmented pair $i$. The disjoint reflections commute. Resolving each identity into these two projectors defines $P_x=\bigotimes_{i=1}^tP_{x_i}$, $x\in\{\pm1\}^t$. The subspaces can be degenerate. On each nonzero one,
\[
 U_iP_x=x_iP_x,\qquad
 \bar U P_x=\left(\frac1t\sum_i U_i\right)P_x
 =\left(\frac1t\sum_i x_i\right)P_x=:m_xP_x .
\]
Thus $m_x$ is both an eigenvalue of the average and the sample mean one would obtain from that string. Different strings can have the same mean. Summing $\bar U P_x$ and taking its expectation yields
\begin{align}
 \mu&=\tr(\rho_{AB}O)=\tr(\widetilde\rho U)=\tr(\Omega\bar U)\nonumber\\
 &=\tr\!\left(\Omega\sum_x m_xP_x\right)=\sum_xm_x\tr(\Omega P_x)=\mathbb E_x m_x .
 \label{eq:targetchain}
\end{align}
Here $\Pr(x)=\tr(\Omega P_x)=\prod_i[(1+x_i\mu)/2]$ by independence. In particular $\mathrm{Var}(m_x)=(1-\mu^2)/t$. The probability law describes a hypothetical simultaneous measurement. The circuit leaves these signs unresolved.

\emph{Step 2. Turn the run index into an address.}
Write $|i\rangle$ for the binary encoding of $i-1$ on $\lceil\log_2 t\rceil$ qubits. Alice applies a local gate $W_s$ to the all-zero register to prepare $|s\rangle=t^{-1/2}\sum_{i=1}^t|i\rangle$. Even when $t$ is not a power of two, a unitary can map the zero label to this normalized vector supported on the valid addresses. Extend $S$ by identity on unused addresses. Restricted to the valid subspace,
\[
 S=\sum_i |i\rangle\langle i|\otimes U_i,\qquad
 (\langle s|\otimes I)S(|s\rangle\otimes I)=\frac1t\sum_i U_i=\bar U .
\]
Contracting the address leaves an operator on the data. Its trace against $\Omega$ gives
$\tr[(|s\rangle\langle s|\otimes\Omega)S]=\mu$.
This block encoding \cite{qubit} does not measure $\bar U$ projectively. Measuring the reflection $S$ once would give variance $1-\mu^2$, even for large $t$.

To justify following a fixed sign string, first observe the operator identity
\[
 S(I\otimes P_x)=S_x\otimes P_x,\qquad S_x=\mathrm{diag}(x_1,\ldots,x_t).
\]
It holds for every vector in the sector. Each controlled call has the same block form, as do gates acting only on the address and clock. Their product is $V=\sum_x V_x\otimes P_x$. For an initial control state $\tau$ and $\Omega=\sum_{x,y}P_x\Omega P_y$, the final control state is therefore
\begin{align}
 \tr_{\rm data}[V(\tau\otimes\Omega)V^\dagger]
 &=\sum_{x,y}V_x\tau V_y^\dagger\,\tr(P_x\Omega P_y)
 =\sum_x\Pr(x)\,V_x\tau V_x^\dagger .
 \label{eq:traceblocks}
\end{align}
Cyclicity gives $\tr(P_x\Omega P_y)=\delta_{xy}\tr(\Omega P_x)$. This removes interference between sectors from the control statistics while preserving interference between addresses within one sector. Step 4 establishes the block form for each \emph{completed} remote call. The partial trace here is taken at the end of the calculation. The data are needed throughout, and conditioning on a clock outcome can change their state.

For instance, on any vector $|\Psi_x\rangle$ in the four-pair sector above, the four branches of the same operation are
\[
\begin{aligned}
 |00\rangle|\Psi_x\rangle &\xrightarrow{\ F_1\ } \phantom{-}|00\rangle|\Psi_x\rangle,&
 |01\rangle|\Psi_x\rangle &\xrightarrow{\ F_2\ } \phantom{-}|01\rangle|\Psi_x\rangle,\\
 |10\rangle|\Psi_x\rangle &\xrightarrow{\ F_3\ } \phantom{-}|10\rangle|\Psi_x\rangle,&
 |11\rangle|\Psi_x\rangle &\xrightarrow{\ F_4\ } -|11\rangle|\Psi_x\rangle .
\end{aligned}
\]
The common vector factors out, leaving $S_x|s\rangle=(1,1,1,-1)/2$. Equations~\eqref{eq:targetchain} and \eqref{eq:traceblocks} now connect the quantum input to counting,
\[
 \tr(\rho_{AB}O)=\mathbb E_x\langle s|S_x|s\rangle,\qquad
 \langle s|S_x|s\rangle=m_x=2K_t/t-1 .
\]
Only the batch count $K_t$ of positive signs matters. Projection onto $|s\rangle$ gives $m_x^2=1/4$ in this example. In a Hadamard test the positive probability is $\|(|s\rangle+S_x|s\rangle)/2\|^2=(1+m_x)/2=3/4$. For each fixed $x$, a uniformly chosen pair gives $+1$ with probability $K_t/t$, exactly as in the Hadamard test.

\smsub{Repeated reflections and a sine clock}\label{sec:clock}

The usual two-reflection description of counting gives a rotation \cite{grover,count,bhmt}. We need two further facts for a communication bound. Opposite powers of that rotation must share the same remote calls, and a finite clock must give a quantitative variance guarantee. We derive both here.

\emph{Step 3. Read the mean by repeating a rotation.}
A second application of $S_x$ would undo the first. Between calls Alice can reflect the address about its initial state using $D=2|s\rangle\langle s|-I$. In the four-path example
\[
 DS_x|s\rangle=2m_x|s\rangle-S_x|s\rangle
 =\tfrac12(1,1,1,1)-\tfrac12(1,1,1,-1)=(0,0,0,1).
\]
This concentration on the exceptional address need not occur for other strings. The useful feature for counting \cite{grover,count,bhmt} is that the rotation angle encodes the mean. Since $D|s\rangle=|s\rangle$, the first reflection about $|s\rangle$ leaves the overlap unchanged. Writing $G_x=DS_x$ gives
\[
 \langle s|G_x|s\rangle=m_x=\cos\theta,\qquad
 \langle s|G_x^2|s\rangle=2m_x^2-1=\cos(2\theta),\qquad 0\le\theta\le\pi .
\]
For $b=\sqrt{1-m_x^2}>0$ let $|u\rangle=(S_x|s\rangle-m_x|s\rangle)/b$. Since $S_x^2=I$, the ordered basis $(|s\rangle,|u\rangle)$ spans an invariant plane in which
\[
 S_x=\begin{pmatrix}m_x&b\\b&-m_x\end{pmatrix},\qquad
 D=\begin{pmatrix}1&0\\0&-1\end{pmatrix},\qquad
 G_x=\begin{pmatrix}m_x&b\\-b&m_x\end{pmatrix}.
\]
The eigenvalues are $e^{\pm i\theta}$. For $m_x=\pm1$ the occupied space is a line and $G_x|s\rangle=m_x|s\rangle$. In either case every occupied phase has cosine $m_x$.

For an eigenvector of phase $\phi$, the amplitudes after $k$ and $k+1$ steps differ by $e^{i\phi}$. Their interference can therefore reveal $\cos\phi$. A clock lets us compare many such neighboring powers on the same batch.

\emph{Clock preparation.} On the full space write $G=DS$, with $D$ acting only on the address. Let $m=2q+1$, $\alpha=\pi/(m+1)$ and $c=\cos\alpha$. Alice labels the clock levels by $j=1,\ldots,m$, encoding $j-1$ in binary. She applies the discrete sine transform $Q$ to the zero register (level 1), obtaining its first column,
\[
 Q_{j\nu}=\sqrt{\frac{2}{m+1}}\sin(j\nu\alpha),\qquad
 |\chi\rangle=\sum_{j=1}^m\chi_j|j\rangle,\qquad \chi_j=Q_{j1}.
\]
The transform is extended by identity on unused clock labels. For the address, $D$ is minus identity on invalid labels. Neither gate leaks amplitude to an unused label. Level $j$ controls $G^k$ with $k=j-q-1$. For any joint address and data vector $|\Psi\rangle$, the desired state before readout is
\[
 \sum_{j=1}^{m}\chi_j|j\rangle G^{j-q-1}|\Psi\rangle .
\]

\begin{figure}[!htb]
\centering
\includegraphics[width=\linewidth]{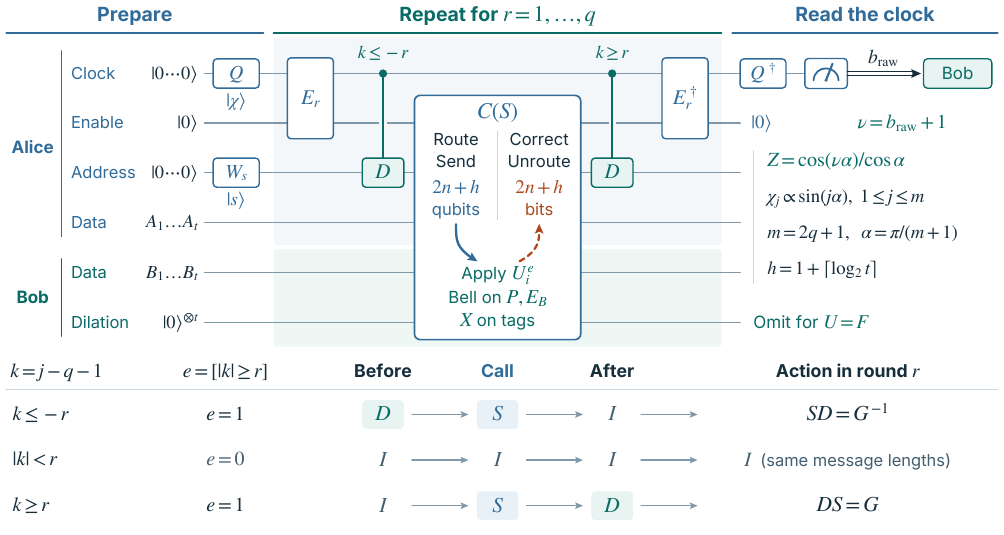}
\caption{One batch of $t$ pairs. Read each row from left to right. The dots test the clock predicates coherently. Each round uses the link once for $C(S)$, with identical message lengths even on idle branches. Figure~\ref{fig:circuit} expands this call for a swap. Bob retains any dilation qubits across rounds. After all $q$ rounds Alice measures only the clock and sends its raw outcome to Bob in a separate classical message.}
\label{fig:algorithm}
\end{figure}

\emph{Sharing a call.} Since $S^2=D^2=I$, $G^{-1}=SD$. The order of the gates changes, but both directions use the same $S$. In round $r=1,\ldots,q$ Alice computes the enable bit with the reversible gate
\[
 E_r|j,e\rangle=|j,e\mathbin{\oplus}[|k|\ge r]\rangle .
\]
Here brackets denote indicators. The bit starts at zero. The shared gate is $C(S)=|0\rangle\langle0|\otimes I+|1\rangle\langle1|\otimes S$. Thus the three middle gates of Fig.~\ref{fig:algorithm} act on level $j$ as
\[
 D^{[k\ge r]}\,S^{[|k|\ge r]}\,D^{[k\le-r]} .
\]
The rightmost factor acts first. Alice reflects before $S$ for $k\le-r$ and after $S$ for $k\ge r$. She then clears the bit with $E_r^\dagger$. Level $j$ acquires $G^k$ in the first $|k|$ rounds and idles thereafter. For example, $k=-1$ requires $SD$ only in the first round. All $q$ exchanges still take place. Skipping one would reveal the enable bit.

\emph{Reading the clock.} Alice applies $Q^\dagger$ and measures in the computational basis. Bob decodes the reported integer $b_{\rm raw}\in\{0,\ldots,m-1\}$ as $\nu=b_{\rm raw}+1$ and computes $Z=\cos(\nu\alpha)/c$. To see what is measured, let $T$ have entries $T_{j,j+1}=T_{j+1,j}=1/2$ and zeros elsewhere. Its expectation is the sum of the real parts of the adjacent coherences. The sine addition rule with zero boundary values gives $TQ_{\cdot\nu}=\cos(\nu\alpha)Q_{\cdot\nu}$. The eigenvalues are distinct and $\sum_j\sin^2(j\nu\alpha)=(m+1)/2$, so $Q$ is orthogonal. Thus the meter measures $T/c$, with scores in $[-1,1]$. Preparing its top eigenvector $\chi$ makes the score exactly one at zero phase.
For an occupied eigenphase $\phi$ the clock amplitudes are
$w_j=\chi_je^{i(j-q-1)\phi}$. Taking $\chi_0=\chi_{m+1}=0$ gives
\[
 [(T-c\cos\phi\, I)w]_j
 = i e^{i(j-q-1)\phi}\sqrt{\frac{2}{m+1}}
    \sin\alpha\,\sin\phi\,\cos(j\alpha).
\]
The right side is orthogonal to $w$ by reflection $j\mapsto m+1-j$.
Its squared norm divided by $c^2$ equals $\lambda_q\sin^2\phi$,
since $\sum_{j=1}^m\cos^2(j\alpha)=(m-1)/2$.
More explicitly the probability of a clock outcome is
\[
 \Pr(\nu\mid\phi)=\left|\sum_{j=1}^m Q_{j\nu}\chi_j e^{i(j-q-1)\phi}\right|^2 .
\]
The two signs of $\phi$ give complex conjugate amplitudes. Tracing out the address averages the phase laws. Both have the same first two moments, so
\[
 \mathbb E[Z\mid x]=m_x,\qquad
 \operatorname{Var}(Z\mid x)=\lambda_q(1-m_x^2).
\]
Averaging the first identity recovers $\mu$ by Eq.~\eqref{eq:targetchain}. Using $\mathbb E_x m_x^2=\mu^2+(1-\mu^2)/t$ gives
\[
 \mathrm{Var}(Z)
 =\underbrace{\mathrm{Var}_x(m_x)}_{\text{finite sample}}
  +\underbrace{\mathbb E_x\mathrm{Var}(Z\mid x)}_{\text{clock readout}}
 =\frac{1-\mu^2}{t}+\lambda_q(1-\mu^2)(1-1/t).
\]
\begin{figure}[!t]
\centering
\includegraphics[width=\linewidth]{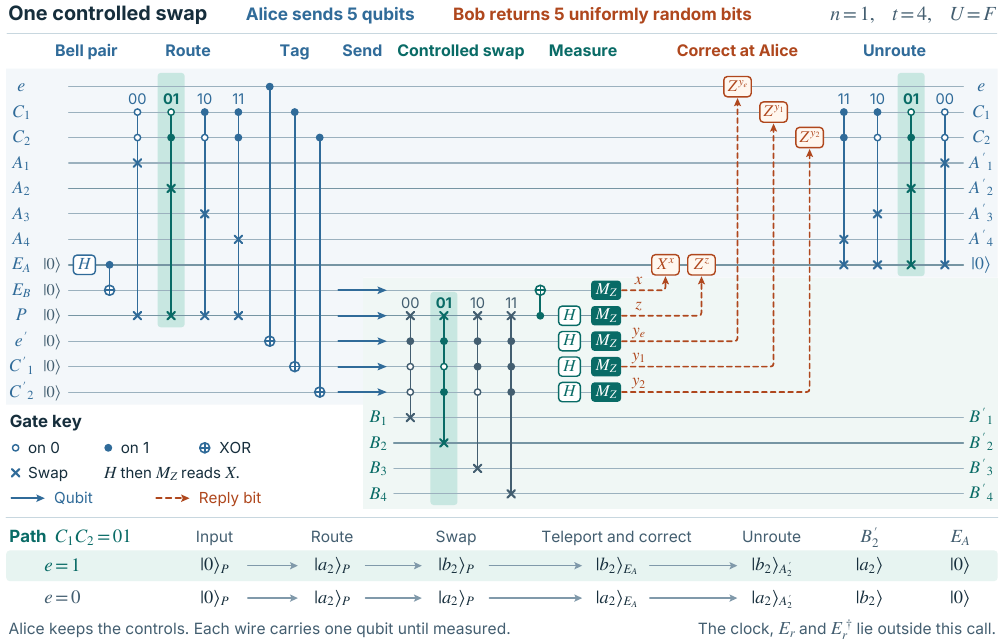}
\caption{The $C(S)$ block of Fig.~\ref{fig:algorithm} for $n=1$, $t=4$ and $U=F$. Open circles control on zero. For address $01$ and $e=1$, the strip tracks the port for basis inputs $|a_2\rangle,|b_2\rangle$. The outputs are $|b_2\rangle$ on $A'_2$ and $|a_2\rangle$ on $B'_2$. The circuit acts coherently on superpositions. Dashed arrows carry the Bell outcomes $x,z$ for the return port and the tag outcomes $y_e,y_1,y_2$ for the retained controls.}
\label{fig:circuit}
\end{figure}

For $q=1$ the levels $j=1,2,3$ compare $G^{-1},I,G$ in a single call. The input amplitudes are $(1/2,1/\sqrt2,1/2)$. The sine transform gives
\[
 \Pr(Z=\pm1\mid x)=\frac{(1\pm m_x)^2}{4},\qquad
 \Pr(Z=0\mid x)=\frac{1-m_x^2}{2}.
\]
In the four-address example the probabilities for $(+1,0,-1)$ are $(9,6,1)/16$. The binary Hadamard test of Step 2 gives $(3,1)/4$ for $(+1,-1)$. Both means are $1/2$, but the clock halves the conditional variance. Here $\lambda_1=1/2$ and the unconditional variance is $(1-\mu^2)(1+1/t)/2$. For $t=1$ the clock adds no noise. Increasing $q$ on a fixed batch reduces only the readout term. Fresh batches also reduce the sampling term.

\smsub{A remote call, uniform replies and the total cost}\label{sec:remote}\label{sec:budget}
Leaving Bob with an address would label the alternatives that Alice must make interfere. The correction has two jobs. It returns the data to the right physical ports and removes the record of which port was used.

\emph{Step 4. Implement the gate between the two laboratories.}
Alice keeps the clock. On valid addresses the shared gate in Fig.~\ref{fig:algorithm} is
\[
 C(S)=\sum_{e=0}^1\sum_i |e,i\rangle\langle e,i|\otimes U_i^e .
\]
Bob must act on pair $i$ without retaining its label. An orthogonal record of $i$ would erase all off-diagonal address entries upon tracing out that record.

\emph{Routing and tags.} Put $h=1+\lceil\log_2 t\rceil$. Alice swaps $A_i$ into a blank $n$-qubit port $P$ controlled on the address alone, also for $e=0$. Write $u=(e,a_i)$ with $a_i$ the binary address. Controlled-NOT gates map $|u\rangle|0^h\rangle$ to $|u\rangle|u\rangle$. On a superposition they correlate the registers without cloning the control state.

Alice retains the controls and sends the tag, the port and Bob's halves $E_B$ of $n$ fresh Bell pairs $E_A E_B$. If enabled, Bob applies $U$ to $P$, $B_i$ and, when required, the $i$th dilation qubit. On unused addresses both parties skip the data operations.

\emph{Returning the port.} Bitwise controlled-NOT from $P$ to $E_B$ followed by Hadamards on $P$ and computational measurements gives $x$ on $E_B$ and $z$ on $P$. With these labels the teleportation identity \cite{tele} gives $2^{-n}P_{xz}$ on $E_A$, where $P_{xz}=X^x Z^z$. This is a branch amplitude and holds for a port entangled with any reference. Alice applies $X^x$ then $Z^z$.

\emph{Erasing the route.} Bob measures the $h$ tags in the $X$ basis~\cite{herzog}. The overlap $\langle y|H^{\otimes h}|u\rangle=2^{-h/2}(-1)^{u\cdot y}$ leaves a known phase on each branch. Here $H$ denotes the Hadamard gate and the dot product is binary. The correction acts also on $e$, since the clock can be in a superposition of enabled and idle steps.

Bob sends $(x,z,y)$ in one classical reply. Alice corrects the return port as above, applies $Z^y$ to the retained controls and reverses the route using $E_A$. On a disabled branch this returns the original $A_i$. In both cases $E_A$ ends blank. For each reply the corrected branch operator on the entire superposition is, up to a global phase,
\[
 2^{-(2n+h)/2}\,C(S) .
\]
A residual address phase generally fails to commute with the $D$ following a forward call. A phase left on $e$ would pass to the clock upon applying $E_r^\dagger$. Alice corrects both before interference.

Every reply has probability $2^{-(2n+h)}$ for any input and any previous reply history. Only the actual reply identifies the Pauli and phase of this call. A fresh draw usually fails. Teleporting the forward transmissions as well gives the equivalent cost of $2n+h$ fresh Bell pairs per call.

\begin{figure}[htbp]
\centering
\includegraphics[width=.96\linewidth]{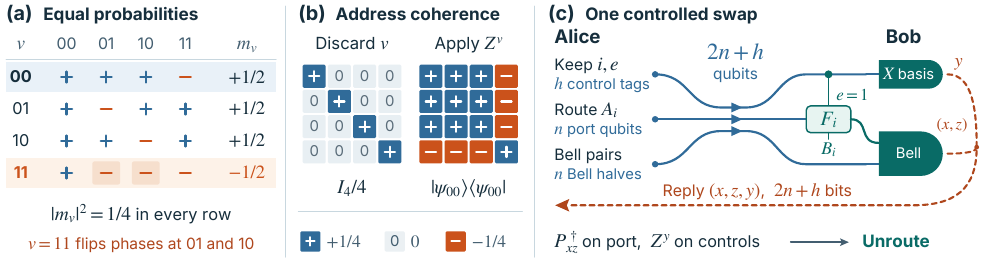}
\caption{What the actual reply restores. (a) In the enabled branch, after port and enable corrections, each row gives the address signs for one outcome $v$. The overlap $m_v$ with $|s\rangle$ changes sign between rows $00$ and $11$ while its squared modulus stays fixed. (b) Discarding $v$ removes the off-diagonal entries. Correcting each branch first preserves them. (c) A single controlled swap sends the port, tags and Bell halves forward. The dashed path carries the measurement outcomes.}
\label{fig:mask}
\end{figure}

\begin{samepage}
To isolate the address correction in Fig.~\ref{fig:mask}(a), take the enabled branch with initial address $|s\rangle$ and fixed signs $x_i$. Correct the port and enable bit and undo the routing. Unrouting commutes with the address correction. Write $v$ for the address part of $y$. The conditional logical state before correcting the address obeys
\[
 |\psi_v\rangle=\frac{1}{\sqrt t}\sum_i x_i(-1)^{a_i\cdot v}|a_i\rangle,\qquad
 \frac{1}{2^{h-1}}\sum_v|\psi_v\rangle\langle\psi_v|=\frac{I_t}{t}.
\]
\end{samepage}
\noindent The average cancels every off-diagonal entry since the labels are distinct. Here $I_t$ acts on the occupied addresses. For $t=4$ the four states are orthonormal by character orthogonality. For the signs $(+,+,+,-)$ all four have $|\langle s|\psi_v\rangle|^2=1/4$. Applying $Z^v$ returns $S_x|s\rangle$ in each case.
For $v=11$ the address phase factor is $(+,-,-,+)$ in binary order. Multiplication acts entry by entry,
\[
 (+,+,+,-)\ \xrightarrow{\ v=11\ }\ (+,-,-,-)
 \ \xrightarrow{\ Z^{11}\ }\ (+,+,+,-).
\]
The measurement flips the phases at addresses $01$ and $10$. The negative sign at $11$ comes from the fourth swap and survives the correction. The same correction rule works for every $v$ because $(-1)^{a_i\cdot v}(-1)^{a_i\cdot v}=1$ for each $i$.

Let $R_j$ denote the full correction reply to call $j$ and $w_j$ its fixed width. The branch identity holds with arbitrary reference systems, so it also holds after conditioning on every earlier outcome of nonzero probability. For the prescribed call schedule,
\[
 \Pr(R_1=r_1,\ldots,R_Q=r_Q)
 =\prod_{j=1}^Q 2^{-w_j}=2^{-\sum_jw_j}.
\]
The identity proves joint uniformity for a fixed schedule. It concerns the classical correction outcomes alone. The tags received at Bob are quantum registers and the clock report to Bob is data dependent. An independent uniform guess leaves a uniform residual mask, just as discarding $v$ does.\hfill$\square$

\smpar{From calls to a communication bound.}

\begin{table}[htbp]\normalsize
\caption{Resources for one batch. Rows with a per-call cost are used $q$ times. The last column specializes to Fig.~\ref{fig:circuit}. Work for gate synthesis is excluded.}
\label{tab:ledger}
\centering\small
\setlength{\tabcolsep}{10pt}\begin{tabular}{@{}lll@{}}
\toprule
Register or message & General cost & Four pairs, $n=1$, swap\\
\midrule
Data held at each site & $nt$ qubits & 4 per site\\
Dilation qubits at Bob & $t$ for general $O$, kept across calls & 0\\
Clock at Alice & $\lceil\log_2(2q+1)\rceil$ qubits & outside call\\
Address and enable at Alice & $h$ qubits & 3\\
Port $P$, tags, Bell wires $E_A,E_B$ & $n+h+2n$ qubits per call & 6\\
Forward quantum message & $2n+h$ qubits per call & 5\\
Classical reply & $2n+h$ bits per call & 5\\
Final report to Bob & $\lceil\log_2(2q+1)\rceil$ bits per batch & 2 for $q=1$\\
\bottomrule
\end{tabular}
\end{table}
Table~\ref{tab:ledger} lists the logical wires in its first five rows. The last three count traffic on the same wires or their measurement records. In Fig.~\ref{fig:circuit} the $8+3+6=17$ wires implement a single call. Each batch uses $q$ rounds of feedback and $(2n+h)q$ forward qubits, including distribution of the return entanglement. Alice reports $b_{\rm raw}=\nu-1$ to Bob in $\lceil\log_2(2q+1)\rceil$ additional classical bits once per batch. A new call can reuse the blank port and allocate fresh Bell pairs. The dilation qubits must retain their state between calls. With serial delivery, the data and working registers occupy $O(nt+t+n+\log t+\log(q+1))$ qubits per site, apart from implementation workspace. This is a property of the construction.

\smpar{Fixed confidence and a shorter last batch.}
For each actual batch size $t_b$ choose the least integer $q_b\ge1$ with $(t_b-1)\lambda_{q_b}\le1$. Then $\mathrm{Var}(\widehat\mu)\le 2/N$ by weighting with $t_b/N$, so $C\ge6$ suffices at error probability $1/3$. The total qubit count and number of sequential replies are
\[
 B=\sum_b q_b(2n+1+\lceil\log_2 t_b\rceil),\qquad Q=\sum_b q_b.
\]
For full batches of $L$ and one remainder $r<L$, $\sum_b\sqrt{t_b}=\lfloor N/L\rfloor\sqrt L+\sqrt r\le2N/\sqrt L$. This proves the fixed-confidence upper bound, since $q_b=O(\sqrt{t_b})$ and $\log_2 N=O_C(n)$. If $t_b=1$ the address takes no qubits, the enable bit remains and $q_b=1$ works. Direct transmission is cheaper for this batch size.

The same construction gives the upper bound for arbitrary confidence by grouping independent estimates (Sec.~\ref{sec:confidence-ext}).

\smhead{Communication Lower Bounds}\label{sec:B}
Both lower bounds start with a source whose marginal states are fixed. For a one-way protocol we ask how many different questions Bob could answer using the same encoding. With feedback the encoding can change after every reply. We instead bound how rapidly a decision probability can vary. Either argument can be read directly after Sec.~\ref{sec:families}.

\smsub{A common test for both communication models}\label{sec:families}\label{sec:confidence}

Write $\pi_d=I/d$ and let $F$ exchange the two registers. In each run the source sends Alice a fresh Haar-random pure state. It sends Bob another copy with probability $f$ and an independent draw otherwise. The run indices are public, but the state labels and the source's choice remain hidden. Averaging gives the state
\[
 \rho_f=(1-f)\pi_d\otimes\pi_d+f\,\frac{I+F}{d(d+1)} .
\]
This is the separable source of the Letter for $0\le f\le1$. Both local states are $\pi_d$. In a common measurement basis, equal outcomes occur with probability $(1-f)/d+2f/(d+1)$. A second source will remove even this small dependence on $f$ in the computational basis.

Let $P=\sum_i|ii\rangle\langle ii|$ select equal computational labels. The operator $W=F-P$ exchanges unequal labels and vanishes on equal ones. With $V_*=(dF-I)/(d+1)$ we can write both families as
\begin{equation}\label{eq:mub}
 \rho_f=(I+fV_*)/d^2,\qquad \sigma_f=(I+fW)/d^2 .
\end{equation}
Both $V_*$ and $W$ are traceless Hermitian contractions with vanishing partial traces. The states are therefore physical throughout $[-1,1]$ and have the same marginals. They coincide at $f=0$. Direct traces give
\[
 \tr(F\rho_f)=\tr(F\sigma_f)=\frac1d+\left(1-\frac1d\right)f,\qquad
 \tr(W\sigma_f)=\left(1-\frac1d\right)f .
\]
We use the full physical interval to bound polynomials below. Only the nonnegative half is needed for the separable preparations.

\smpar{Effect of permuting the runs.}
For example, let $\rho_f$ describe each of two independent runs $i$ and $i+1$. Tracing out $B_i$ and $A_{i+1}$ gives the state of the shifted pair,
\[
 \tr_{B_i A_{i+1}}\!\left(\rho_{f,A_iB_i}\otimes\rho_{f,A_{i+1}B_{i+1}}\right)
 =\frac I d\otimes\frac I d .
\]
Its swap mean is $1/d$ because $\tr F=d$. A simultaneous permutation of the lists preserves each matched pair. Permuting just one list keeps the original mean at fixed points and gives $1/d$ everywhere else. The same-run mean differs from this baseline by $(1-1/d)f$. This cancellation concerns the mean of the shifted comparison. The original pairing can still be restored if the run indices and registers are kept.

\smpar{Finite ensembles for the two sources.}
For $0\le f\le1$, both states in Eq.~\eqref{eq:mub} admit finite ensembles of product states. A complete set of mutually unbiased bases reproduces the Haar second moment. Omitting just the computational basis makes the two computational outcomes independent for every $f$.

Since $d=2^n$, we can choose a complete set containing the computational basis \cite{mub}. Use all $m=d+1$ bases for $\rho_f$ and the $m=d$ noncomputational bases for $\sigma_f$. Independently in each run, draw a basis $b$ uniformly from the selected set and an index $j$ uniformly within that basis. Alice receives the corresponding state $V_v=|v\rangle\langle v|$, with $v=(b,j)$. Bob receives the same state with probability $f$ and an independent draw otherwise. The preparation labels are hidden from both laboratories. The sum over the $md$ vectors satisfies
\[
 \sum_v V_v\otimes V_v=
 \begin{cases}I+F & (m=d+1),\\ I+F-P &(m=d).\end{cases}
\]
The first identity expresses the second moment of a complete set of bases \cite{mub}. To see it, observe that the traceless diagonal subspaces of the $d+1$ bases are orthogonal and span the traceless matrices. Their dephasing maps, including the identity component in each basis, sum to $X\mapsto X+I\tr X$. Taking the unnormalized Choi matrix and transposing the reference gives $I+F$. Removing the computational basis subtracts $P$.

Dividing by $md$ gives the state conditional on a shared preparation. Mixing it with the independent state $I/d^2$ yields Eq.~\eqref{eq:mub}. In the reduced ensemble, every vector has uniform computational probabilities. Each pair of computational outcomes therefore has probability $d^{-2}$ even at $f=1$. Section~\ref{sec:oneway} uses the hidden labels $(b,j)$ to bound the size of Alice's message. No basis information is supplied to either laboratory in the readout protocol.

\smpar{From estimation to a decision.}

Fix $0<\delta\le1/3$ and put $H=\ln(1/\delta)$, $N=\lceil CH/\eps^2\rceil$ and $M=\min\{L,\eps^{-2}\}$. The cap $N$ applies separately on each path, and the cost counts all transmitted qubits, including those spent on failed branches. A test must have error at most $\delta$ under each hypothesis. An estimate must have additive error at most $\eps$ with probability at least $1-\delta$ on every allowed input. Section~\ref{sec:C} will instead fix the number of inputs and ask how much statistical information survives on $\rho_f$ at $f=0$.

\begin{theorem}[Communication at the statistical copy budget]\label{thm:main}
Fix a sufficiently large constant $C$. For sufficiently small $\eps>0$ and $d\ge\eps^{-2}$, the infima of the worst-case expected costs for the following tasks satisfy
\begin{equation}\label{eq:law}
 B_{\rm fb}^*=\Theta_C\!\left(\frac{nH}{\eps^2\sqrt M}\right),
 \qquad B_{\to}^*=\Theta_C\!\left(\frac{nH}{\eps^2}\right).
\end{equation}
\begin{enumerate}
\item Distinguish $\rho_0$ from $\rho_{5\eps}$, or, as a separate task, $\sigma_0$ from $\sigma_{5\eps}$.
\item Estimate the expectation of $F$ or of $W$ on arbitrary joint states. The same costs hold under a promise of separability.
\item Given a joint state promised to satisfy either $\tr(F\rho)\ge0$ or $\tr(F\rho)\le-\eps$, decide which inequality holds. This task allows entangled inputs.
\end{enumerate}
Each lower bound holds already for $\mathbb E_0 B$ at the common maximally mixed input. The upper bounds hold on every path and extend to estimating any one prescribed Hermitian contraction. Individual observables may be easier.
\end{theorem}

\smpar{Reductions.}
The two positive tests in item~1 each have a swap gap $5\eps(1-1/d)>2\eps$ for the stated parameters. An estimate accurate to $\eps$ decides either test by thresholding at the midpoint. The $\sigma$ test also has this gap for $W$, giving item~2 even under the separability promise. In item~3 take $\sigma_0$ and $\sigma_{-5\eps}$. Their swap means are $1/d$ and $1/d-5\eps(1-1/d)\le-\eps$. This negative alternative is entangled and needs a separate one-way argument in Sec.~\ref{sec:negative}.

For the upper bounds use Secs.~\ref{sec:budget} and~\ref{sec:confidence-ext} and the same midpoint rule for item~1. For item~3 estimate the swap mean to $\eps/3$ and threshold at $-\eps/2$. The change in precision costs only constant factors, absorbed in the choice of $C$. In the one-way model Alice can simply transmit her registers to Bob, who measures the reflection on each augmented copy and averages the signs.

\smpar{Sample complexity of the binary tests.}
Even a joint measurement needs $\Omega(H/\eps^2)$ copies for each binary test. Indeed, any of the affine families can be prepared by drawing an auxiliary sign $\xi$ with probabilities $(1\pm f)/2$ and preparing the corresponding endpoint state at $f=\pm1$. This sign has mean $f$, whereas the swap mean is $1/d+(1-1/d)f$. Seeing all $N$ auxiliary signs can only help. For $a=5\eps$ the relative entropy per sign from $0$ to either $\pm a$ is $-\frac12\ln(1-a^2)=O(\eps^2)$. The binary decision alone needs at least $(1-2\delta)\ln((1-\delta)/\delta)=\Omega(H)$.

At fixed confidence $H$ can be absorbed into $C$, and $L/M=O_C(1)$ at failure probability $1/3$. At higher confidence Eq.~\eqref{eq:law} distinguishes two ways to use additional copies. Increasing the coherent batch size saves communication up to order $\eps^{-2}$. Beyond that scale, independent repetitions already attain the optimal order.

\smsub{A one-way lower bound from label recovery}\label{sec:oneway}

For either test in item~1 of Theorem~\ref{thm:main}, a reliable binary decision requires Alice's encoding to retain information about individual preparations. Consider a separate decoding experiment for each run $i$. After encoding, the decoder receives Alice's classical record, the basis $b_i$ and the earlier labels $Z_{<i}$. It measures the quantum message to guess $j_i$. At the stated copy budget, the average success probability over runs is bounded below by a positive constant. The measurements for different runs need not be compatible.

The argument works for either ensemble in Sec.~\ref{sec:families}. Write $m\in\{d,d+1\}$ for the number of bases and $a=5\eps$. Put
\[
 u=\frac{(1-2\delta)\ln((1-\delta)/\delta)}{a^2}.
\]
The numerator is the minimum relative entropy in nats between the two decision laws. With $[x]_+=\max(0,x)$ the finite bounds are
\begin{equation}\label{eq:onewaybound}
 N\ge u,\qquad \mathbb E_0 B\ \ge\ u\left[\log_2\frac{du}{2eN}\right]_+ .
\end{equation}
Since $u=\Theta(H/\eps^2)$, the specified copy cap makes the logarithm $\log_2 d-O_C(1)$. We will also show that a strictly one-way test with zero qubits requires $N\ge du$.

\smpar{Conditioning on Alice's record.}
Pad to $N$ copies. Bob can defer every operation because none of his actions can affect Alice. To bound the distinguishability from above, give him her entire classical record $c$, including shared coins, message lengths and any retained classical data. Alice's marginal is the same under both hypotheses, so $c$ has the same law under both, even when the length varies. The concatenated quantum message $Q$ satisfies $\ln\dim Q\le B(c)\ln 2$.

Write $Z_i=(b_i,j_i)$ for the basis and vector index of Alice's input in run $i$. Before conditioning, these labels are independent and uniform. Given all labels and $c$, Bob's input registers under the alternative are independent of $Q$ and of one another, with states $(1-a)\pi_d+aV_{Z_i}$.

Fix $c$ and earlier labels $h=Z_{<i}$. In Alice's instrument insert the known earlier states and average the later inputs to $\pi_d$, leaving the current input free. Divide the resulting branch map by its trace on $\pi_d$ to obtain a completely positive map $\Lambda$ such that $\tau=\Lambda(\pi_d)$ has trace one. For continuous $c$ use the instrument density with respect to the branch law on the maximally mixed input. This normalization is well defined for almost every $(c,h)$. For $v=(b,j)$ put
\[
 X_v=\frac{\Lambda(V_v)}{dm},\qquad
 \sum_j X_{bj}=\frac{\tau}{m},\qquad \sum_v X_v=\tau .
\]
The $X_v$ are subnormalized conditional message states, with label probabilities $\tr X_v$. Summing over $j$ gives the same operator $\tau/m$ for every $b$. Thus even knowing $c,h$ leaves the basis uniform, although the vector within that basis can be biased.

\smpar{Decoding success and relative entropy.}
Fix a run $i$ and denote its conditional guessing probability by $p=p_i(c,h)$. All inverses below are on the support of $\tau$. Put $H_\tau=\tau^{-1/4}$. Given $b$, apply the pretty-good measurement \cite[Eq.~(A11)]{bcw} to $Q$. Its effects and average success probability are
\[
 D_{j|b}=mH_\tau^2X_{bj}H_\tau^2,\qquad
 p=\sum_{b,j}\tr(D_{j|b}X_{bj})=m\sum_v\|H_\tau X_v H_\tau\|_2^2 .
\]
These effects sum to the support projector for each $b$. They can be completed off support. The norm is Hilbert--Schmidt. The null and alternative states of $Q$ and Bob's current register, conditional on $c,h$, are respectively
\[
 Y=\tau\otimes\pi_d,\qquad \zeta=(1-a)Y+aU,\qquad U=\sum_v X_v\otimes V_v .
\]
The link between the decision and the guessing experiment is the bound
\begin{equation}\label{eq:guess}
 D(\zeta\Vert Y)\le
 \|Y^{-1/4}(\zeta-Y)Y^{-1/4}\|_2^2
 =a^2\frac d m\left(p-\frac1d\right).
\end{equation}
A larger divergence therefore requires more success above the uniform guessing probability $1/d$. For the inequality, the $Q$ marginal of $\zeta$ is $\tau$, so $\operatorname{supp}\zeta\subseteq\operatorname{supp}Y$. Put $\Delta=\zeta-Y$ and $G=Y^{-1/4}\Delta Y^{-1/4}$ on that support. In the Hilbert--Schmidt expansion the cross term vanishes by cyclicity,
\[
 \tr(\sqrt Y\,G)=\tr\Delta=0,\qquad
 \|Y^{-1/4}\zeta Y^{-1/4}\|_2^2
 =\|\sqrt Y+G\|_2^2=1+\|G\|_2^2.
\]
Monotonicity of the sandwiched R\'enyi divergence in its order \cite{renyi} now gives
$D(\zeta\Vert Y)\le\ln(1+\|G\|_2^2)\le\|G\|_2^2$.
A direct proof also appears in Lemma~\ref{lem:frame}.

For the equality set $A_v=H_\tau X_v H_\tau$. The squared norm of $Y^{-1/4} U Y^{-1/4}$ is
\[
 d\sum_{v,w}\tr(A_vA_w)\tr(V_vV_w)
 =\frac{d}{m}p+\frac{m-1}{m}.
\]
Terms within one basis have $\tr(V_vV_w)=\mathbf1_{v=w}$. For any two distinct bases the squared overlap is $1/d$ and $\sum_j A_{bj}=\tau^{1/2}/m$, giving $1/m^2$ per ordered pair of bases including the prefactor. Subtracting one proves Eq.~\eqref{eq:guess}.

\smpar{A collective encoder.}
To use this identity for a collective message, we must add the contributions of the $N$ runs without assuming that their conditional states factor. Let $\omega_a^c$ be Bob's state on $QB^N$ before decoding. Under the null $\omega_0^c=\omega_Q^c\otimes\pi_d^{\otimes N}$. Write $\Omega_f$ for the joint state including the classical record. The chain rule yields
\begin{align}
 D(\Omega_a\Vert\Omega_0)
 &=\mathbb E_c\sum_i[\ln d-S(B_i\mid QB_{<i})_{\omega_a^c}]\nonumber\\
 &\le\sum_i\mathbb E_{c,h}D(\zeta^{c,h}\Vert Y^{c,h})
 \le a^2\sum_i\mathbb E_{c,h}(p_i-1/d).\label{eq:chainpgm}
\end{align}
Here $S$ is the von Neumann entropy in nats. The equality uses the common law of $c$ and the common message marginal. For continuous records we integrate the branch relative entropies. For the first inequality, replace $B_{<i}$ by $Z_{<i}$ in the alternative. Given the earlier labels, a channel can prepare the earlier Bob registers. By data processing, $S(B_i\mid QB_{<i})\ge S(B_i\mid QZ_{<i})$ at fixed $c$. The latter entropy is the conditional average over $h$ of $\ln d-D(\zeta^{c,h}\Vert Y^{c,h})$. The labels enter only in the bound. The last step uses $d/m\le1$.

\smpar{Charging only for quantum information.}
To isolate the contribution of the quantum message, we fix $c,h$ and remove the correlation between $Q$ and $Z_i$ while preserving the label bias. Run the same test on the product of their conditional marginals. Its success is
\begin{equation}
 p_0=m\sum_v(\tr X_v)^2=\frac1m\sum_v(\tr\eta V_v)^2\le\frac2d,\qquad
 \eta=\Lambda^\dagger(I)/d .
\end{equation}
Here $\eta$ is a density operator. Indeed $\tr X_v=\tr(\eta V_v)/m$ and $\tr(D_{j|b}\tau)=m\tr X_{bj}$, which gives the product success probability. The second moment in Sec.~\ref{sec:families} gives $1+\tr\eta^2$ for the sum over all bases. Omitting one basis can only decrease it. Consequently, at each fixed $c,h$,
\[
 I(Q:Z_i)_{c,h}\ge D_{\rm bin}(p\Vert p_0)
 \ge\varphi(p),\qquad \varphi(x)=x[\ln(dx/(2e))]_+ .
\]
The first inequality is data processing. For both the joint state and the product of marginals, use the given basis to guess the vector and check the guess against its label. The second inequality follows from $D_{\rm bin}(p\Vert p_0)\ge p\ln(p/p_0)-p$ and nonnegativity. The function $\varphi$ is convex and nondecreasing, with $\varphi(0)=0$.

The critical point is that all these tests concern the same joint state of $QZ^N$ at fixed $c$. Each may use a different measurement, yet the information bounds are terms of a single chain rule. Thus
\[
 \sum_i\mathbb E_{c,h}\varphi(p_i)
 \le\mathbb E_c I(Q:Z^N)_{c}
 \le\mathbb E_c S(Q)_{c}
 \le(\ln 2)\mathbb E_0 B .
\]
The middle inequality holds because $Z^N$ is classical. Processing Eq.~\eqref{eq:chainpgm} down to the binary decision requires $\sum_i\mathbb E_{c,h}(p_i-1/d)\ge u$. Since $p_i\le1$, this requires $N\ge u$. The average success is at least $u/N$, a constant at the stated budget. Jensen's inequality gives the lower bound $N\varphi(u/N)$ on the left, yielding Eq.~\eqref{eq:onewaybound}. The message must retain order $\ln d$ nats per run on average.

When $B=0$, $Q$ is trivial and $p_i=p_0\le2/d$ on every branch. Retaining the subtraction $1/d$ gives $N\ge du$. This last argument depends on one-way communication. Section~\ref{sec:free} discusses what can be concluded with two-way classical communication.

\smsub{How far feedback can reduce communication}\label{sec:cut-converse}\label{sec:twoconstraints}\label{sec:fisher}

A reply can change what Alice sends next. There is then no single message that she prepares independently of Bob's actions. What survives is the linearity of the experiment in its input state. Each copy is affine in $f$, so any event on $t$ copies has probability polynomial in $f$ of degree at most $t$. If little communication is used, the high powers have very small coefficients. This is the constraint that replaces the one-way argument.

The key property of the sources is easiest to see after a partial transpose $\Gamma$ on Bob's side. Let $\Phi$ project onto $d^{-1/2}\sum_i |ii\rangle$. Then $F^\Gamma=d\Phi$ and $P^\Gamma=P$, so
\[
 V_*^\Gamma=(d^2\Phi-I)/(d+1),\qquad W^\Gamma=d\Phi-P,\qquad
 \|V_*^\Gamma\|_1=\|W^\Gamma\|_1=2(d-1).
\]
In each term of the expansion, a normalized perturbation therefore contributes at most $2/d$ in trace norm after partial transposition. Each Bell pair can compensate by a factor of two. We state the resulting bound for a general cut. Here and in the converse in Sec.~\ref{sec:confidence-ext}, $h=\log_2 r$ measures dimension and is unrelated to the tag width in Sec.~\ref{sec:remote}.

\begin{theorem}[Two-point testing bound]\label{thm:cut-test}
Let $V$ be a traceless Hermitian contraction on a space of dimension
$D^2$. For a fixed cut let $\Gamma$ denote partial transposition on
one side. Suppose
\[
  \nu_f=\frac{I+fV}{D^2},\qquad
  \frac{\|V^\Gamma\|_1}{D^2}\le\frac{C_{\Gamma}}{r},\qquad
  r=2^h,\qquad -1\le f\le1 .
\]
Fix $C,C_{\Gamma},c,\kappa>0$. Put $H=\ln(1/\delta)$,
$0<\delta\le1/3$, $N=\lceil CH/\eps^2\rceil$, and
$M=\min\{L,\eps^{-2}\}$, with $1\le L\le N$.
Consider a protocol with at most $N$ independent copies and only
classical memory between batches of at most $L$ touched copies.
Within a batch it may use arbitrary local operations, interactive classical
communication, and fresh Bell pairs drawn on demand across the cut.
Let $B$ count these draws, including draws on failed runs.
Suppose that an event $E$ of the protocol satisfies
\begin{equation}\label{eq:one-sided-test}
 \Pr_0(E)\ge 1-\delta,\qquad
 \Pr_{c\eps}(E)\le\delta .
\end{equation}
There are constants $r_0,\eps_0,b_0>0$, depending only on
$C,C_{\Gamma},c,\kappa$, such that for $0<\eps\le\eps_0$ and
$r\ge\max\{r_0,M^{(1+\kappa)/2}\}$,
\begin{equation}\label{eq:binary-converse}
 \mathbb E_0 B\ \ge\ b_0\,\frac{hH}{\eps^2\sqrt M}.
\end{equation}
Replacing $V$ by $-V$ gives the negative-direction version.
\end{theorem}
For Theorem~\ref{thm:main} take $D=r=d$, $h=n$, $C_\Gamma=2$, $c=5$, $\kappa=1$ and $V=V_*,W$ or $-W$. The event $E$ is acceptance of the null. In particular $d\ge\eps^{-2}$ suffices for all allowed $L$.

For example, suppose a fixed observable $O$ has
$|\operatorname{Tr}(OV)|/D^2\ge a>0$.
An $\eps$-accurate estimate with failure probability at most $\delta$
on the promised inputs gives \eqref{eq:one-sided-test} with $c=3/a$.
Use the event that the estimate lies within $\eps$ of
$\operatorname{Tr}(O)/D^2$. The test only needs accuracy at the two promised
points. All $\nu_f$ for $|f|\le1$ are physical states,
which bounds event probabilities even off the promise.

\smpar{Proof strategy.}

Lemma~\ref{lem:coeff} bounds the high-degree coefficients on paths that stay within a budget. Lemma~\ref{lem:slope} converts this into a limit on the response to a small change in $f$. Rare expensive paths require separate control. We first prove the fixed-confidence bound of the Letter. The proof for arbitrary confidence continues in Sec.~\ref{sec:confidence-ext}.

Fix the classical history after a full reset, or start with the empty history. Group each side of the cut into one laboratory. At this boundary the unused copies are independent of the history. Assign fresh copies to slots in order of first access, preserving the pairing. If a coherent operation can touch several new copies, assign slots to all of them.

\begin{lemma}[Communication bounds the high-degree coefficients]\label{lem:coeff}
For the family and communication model in Theorem~\ref{thm:cut-test}, consider a stage beginning at such a boundary and using at most $t$ fresh copies of $\nu_f$. Let $p_f$ be its conditional transcript law including the cost $B_{\rm loc}$. Then $p_f=\sum_{j=0}^t c_j f^j$ for signed measures $c_j$. For any integer $b\ge0$, let $A=\{B_{\rm loc}\le b\}$ and denote restrictions to $A$ by a superscript $A$. For $0\le j\le t$,
\begin{equation}\label{eq:low-cost-coeff}
   \|c_j^A\|_1\le 2^b \binom{t}{j}(C_{\Gamma}/r)^j ,
\end{equation}
where $\|\cdot\|_1$ is total absolute mass. The restriction retains the original weights of the outcomes in $A$.
\end{lemma}
\begin{proof}
Pad to $t$ slots by discarding any unused inputs. Expanding $\nu_f^{\otimes t}$ gives a polynomial with one term for each subset of slots. A term has degree $j$ when $j$ slots contain $V/D^2$ and the others contain $I/D^2$.

To bound the part supported on $A$, abort immediately
before pair $b+1$ would be drawn. Every original outcome in $A$ retains
its full probability. Supply all $b$
pairs to the capped experiment at the start. Its local measurement
effects on the inputs and resource registers are positive under
transposition of one entire lab, since each branch of a local protocol
has product effects before coarse graining. At any finite round cutoff include a timeout outcome, so the full transposed effects sum to identity. Restrict to the completed events of interest. In the limit their transposed effects sum to at most identity. This argument uses only finite-dimensional effects on the input and the capped resource space. The effect of a completed event increases to its full effect as the cutoff grows, and the positive partial transpose cone is closed.

For a finite partition of $A$ with effects $E_i$ and any Hermitian input term $X$ including the resource, this gives
\[
 \sum_i|\tr(E_iX)|=\sum_i|\tr(E_i^\Gamma X^\Gamma)|
 \le \sum_i\tr(E_i^\Gamma |X^\Gamma|)\le \|X^\Gamma\|_1 .
\]
The transposed resource has trace norm $2^b$, since each
transposed Bell projector equals half a qubit swap. In a term of order
$j$, each transposed perturbation contributes at most $C_{\Gamma}/r$ and every
unperturbed factor has trace norm one. Summing over subsets proves
\eqref{eq:low-cost-coeff}. Finite partitions followed by a supremum give
the measure version.
\end{proof}

\smpar{From small coefficients to small slopes.}

The same experiment also admits a description in terms of the auxiliary signs from Sec.~\ref{sec:confidence}. Since
$\nu_f=(1+f)\nu_1/2+(1-f)\nu_{-1}/2$, draw $t$ independent signs of mean $f$ and prepare their endpoint states. For a fixed history, let $K_{\xi}$ denote the transcript law conditional on the sign string $\xi$. It includes any stopping or abort outcome. The kernel $K_{\xi}$ is independent of $f$, even when later operations depend on earlier outcomes. Thus
\[
 p_f=2^{-t}\sum_{\xi\in\{-1,1\}^t}\Big[\prod_i(1+f \xi_i)\Big]K_{\xi},\qquad
 (1-|f|)^t\le\frac{dp_f}{dp_0}\le(1+|f|)^t.
\]
For $|f|<1$ these laws are equivalent. The finite sum gives densities polynomial in $f$ on one common set of full $p_0$ measure. Applying the same argument to the preceding history allows a common choice of conditional kernels. This justifies differentiation at fixed history for continuous records as well.

\smpar{A derivative bound.}
For a perturbation of size $1/\sqrt t$, a change of order one in an event probability requires a slope of order $\sqrt t$. We will show that paths costing much less than $h\sqrt t$ contribute too little to produce such a slope. The bound applies to their original probability mass, including the change in the probability of staying within budget.

\begin{lemma}[Sensitivity at low communication cost]\label{lem:slope}
In the setting of Lemma~\ref{lem:coeff}, let $t\ge1$, $0<\gamma<1$, $D_0>0$, and $\sqrt t\le D_0 r^{1-\gamma}$. Fix $0<\eta\le1$. Write
\[
 m=\lfloor\eta\sqrt t\rfloor,\quad
 w=\gamma\eta h\sqrt t/4,\quad b=\lfloor w\rfloor,\quad A=\{B_{\rm loc}\le b\}.
\]
For all sufficiently large $r$ depending only on $C_{\Gamma},D_0,\gamma,\eta$, uniformly in the history,
\[
 \sup_{|f|\le 1/2}\big\|\partial_f p_f^A\big\|_1
 \le 16\eta\sqrt t.
\]
In particular, for $0\le u\le1/2$,
\begin{equation}\label{eq:small-shift}
 \|p_u^A-p_0^A\|_1\le 16\eta u\sqrt t .
\end{equation}
\end{lemma}
\begin{proof}
Since costs are integers, $A^c$ costs strictly more than $w$. For every $j>m$, $j>\eta\sqrt t$ and $2^b\le r^{\gamma j/4}$. Choose $r$ large enough that $eC_{\Gamma}D_0/\eta\le r^{\gamma/2}$ and $z=r^{-\gamma/4}\le \eta/4$. Then
\[
 \frac{eC_{\Gamma}t}{rj}\le \frac{eC_{\Gamma}D_0}{\eta}r^{-\gamma}\le r^{-\gamma/2},
 \qquad
 \|c_j^A\|_1\le 2^b\left(\frac{eC_{\Gamma}t}{rj}\right)^j\le z^j .
\]
For a real function $g$ with $|g|\le1$, truncate $\int_A g\,dp_f$ after degree $m$ and denote the result by $q(f)$. On $[-1,1]$ the tail is bounded by $z/(1-z)$ and its derivative by $z/(1-z)^2\le\eta$. Thus $\|q\|_{\infty,[-1,1]}\le2$.

We use an elementary form of the interior Bernstein bound. When $m=0$ the derivative of $q$ vanishes. Otherwise
$P(v)=v^m q((v+v^{-1})/2)$ is a polynomial of degree at most $2m$. On $|v|=1$, $|P(v)|=|q(\operatorname{Re}v)|\le2$. Applying the maximum principle to $P$ and its reversed polynomial gives $|P(v)|\le2\max(1,|v|^{2m})$. On a disk of radius $1/(2m)$ about a unit-circle point the bound is $2e$, so Cauchy's estimate gives $|P'(e^{i\theta})|\le4em$. Differentiating $P(e^{i\theta})=e^{im\theta}q(\cos\theta)$ yields
\[
 |q'(\cos\theta)|\le \frac{(4e+2)m}{|\sin\theta|}\le15m
 \qquad (|\cos\theta|\le1/2).
\]
Adding the tail derivative gives $15m+\eta\le16\eta\sqrt t$. Taking the supremum over $g$ proves the first inequality. Integration then gives Eq.~\eqref{eq:small-shift}.
\end{proof}

\smpar{Adaptive group lengths.}
A protocol can choose when to reset as it proceeds. To use the same derivative bound at every step, collect consecutive complete batches into groups. The physical resets still occur as prescribed by the protocol.
Set $J=\lceil N/L\rceil$. For each of the first $J-1$ groups, take successive complete batches until the first reset at which at least $L$ new copies have been touched in this group, or until termination. If already terminated, use empty groups. In group $J$ run to termination. This last group, if reached, has at most $N-(J-1)L\le L$ untouched slots left. A group starts after a full reset or at the beginning of the protocol. The last batch added to any unfinished group contributes at most $L$ further copies. Each group thus uses at most $2L$ copies. Pad each analytically to $t=2L$ inputs.
Write $T_0=Jt\le2(N+L)$. Padding simply discards dummy copies.
This grouping permits adaptive batch lengths, since at each group
boundary the surviving history is classical and the untouched inputs
are fresh.

\smpar{Fixed confidence with and without resets.}

Return first to the tests in Theorem~\ref{thm:main} at failure probability $1/3$. Take $a=5\eps\le1/2$, $N=\lceil C/\eps^2\rceil$, $d\ge\eps^{-2}$ and write $\beta=\mathbb E_0 B$, which we may assume finite. Use $V=V_*,W$ or $-W$ as appropriate. Call the null hypothesis accepted when the test selects the maximally mixed input. Abort before spending more than $b=\lfloor12\beta\rfloor$ Bell pairs and record aborts separately. Let $E_b$ mean acceptance without abort and $p(f)=\Pr_f(E_b)$. The cap removes at most $1/12$ of the probability at zero, by Markov's inequality, and can only lower the probability of acceptance at $a$. Thus
\[
 p(0)-p(a)\ge(2/3-1/12)-1/3=1/4 .
\]
If $\beta=0$, the cap removes no null probability. In all cases $|p'(f)|\ge1/(4a)$ somewhere in $(0,a)$. We impose the cap \emph{before} locating this point, since the expected cost is controlled only at zero.

\smpar{Full coherent access.}
For $L=N$ apply Lemma~\ref{lem:slope} to the original protocol on $t=N$ inputs with $\gamma=1/3$, $D_0=\sqrt{C+1}$ and $r=d$. If $b\le\eta n\sqrt N/12$, integrate the restricted derivative against the indicator of acceptance at cost at most $b$. This gives $|p'(f)|\le16\eta\sqrt N$ for $0\le f\le a$. Since $a\sqrt N\le5\sqrt{C+1}$, a sufficiently small fixed $\eta$ contradicts the required slope for all sufficiently large $d$. Thus $\beta=\Omega_C(n\sqrt N)$.

\smpar{A score for each group.}
With resets we need a stronger bound. Simply adding absolute slopes would allow the responses of all groups to align. A score measures the fractional change in an outcome probability per unit change in $f$. Its mean square is the Fisher information. Each group score has mean zero given the past, so the \emph{variances} add.

Use the grouping defined above on the capped protocol with $J=\lceil N/L\rceil$ and $t=2L$. At a fixed preceding history, let $P_f$ be the law of the next group record including its cost $B_{\rm loc}$. Differentiating the finite sign mixture at that history gives the score
\[
 s=\partial_f\ln(dP_f/dP_0)
 =\mathbb E_f\left[\left.\sum_{i=1}^{t}\frac{\xi_i-f}{1-f^2}\right|\text{record, history}\right].
\]
Here the $\xi_i$ are auxiliary signs of mean $f$ and $P_0$ is the conditional law at the same history. For $0\le f\le a$ the summands before conditioning are centered, independent and bounded by two in magnitude. Expanding the fourth power leaves only single-index and paired terms. Conditional Jensen therefore gives $\mathbb E_f s^4=O(t^2)$.

Take $\gamma=1/3$ and $D_0=\sqrt{2(C+1)}$ in Lemma~\ref{lem:slope}. Here $r=d$, $h=n$, $C_{\Gamma}=2$, and $t\le2N\le 2(C+1)d$, so $\sqrt t\le D_0d^{2/3}$. The resulting threshold is $w=\eta n\sqrt t/12$. For $A=\{B_{\rm loc}\le\lfloor w\rfloor\}$ the identity $\partial_fP_f=sP_f$ gives
\[
 \mathbb E_f\mathbf1_A |s|=\|\partial_f P_f^A\|_1\le16\eta\sqrt t .
\]

To pass from the first moment to the second, use H\"older's inequality on $A$ and Cauchy--Schwarz on its complement. With $p_{\rm hi}=P_f(A^c)$,
\begin{equation}\label{eq:group-score}
 \mathbb E_f s^2\le
 (\mathbb E_f{\bf1}_A|s|)^{2/3}(\mathbb E_f s^4)^{1/3}
 +\sqrt{p_{\rm hi}\,\mathbb E_f s^4}
 \le C_2t(\eta^{2/3}+\sqrt{p_{\rm hi}}).
\end{equation}
The constant $C_2$ is independent of $\eta$ once the dimension threshold has been increased. This conditional inequality holds without a global cost cap as well, a fact we will use in Sec.~\ref{sec:C}.

\smpar{What survives adaptation.}
The full score is the sum of the conditional scores. Given the history, the integral of the next conditional derivative is zero, because the law has unit mass including aborts. Thus the scores from different groups have zero cross moments. On every capped path at most $b/w$ groups can cost more than $w$. Consequently the sum of their conditional probabilities $p_{\rm hi}$, averaged under any $f$ in this interval, is at most $b/w$. Adding Eq.~\eqref{eq:group-score} over groups and using concavity gives
\[
 \mathcal I(f)\le C_2Jt\left(\eta^{2/3}+\sqrt{b/(Jw)}\right).
\]
The derivative $p'(f)$ is the expectation of the full score times $\mathbf1_{E_b}$. By Cauchy--Schwarz, $|p'(f)|\le\sqrt{\mathcal I(f)}$. At the point found above, $\mathcal I(f)\ge1/(16a^2)$. Since $Jt\le4N=O_C(\eps^{-2})$, first choose $\eta$ small enough to absorb the first term, then take $\eps$ sufficiently small for Lemma~\ref{lem:slope}. This forces $b=\Omega_C(Jn\sqrt t)$ and
\[
 \mathbb E_0 B=\Omega_C(nN/\sqrt L).
\]

This proves the fixed-confidence lower bound for all $L$. We now complete Theorem~\ref{thm:cut-test} by allowing the failure probability to decrease.

\smsub{Extension to arbitrary confidence}\label{sec:confidence-ext}\label{sec:smallbatch}\label{sec:collective}
Here $H=\ln(1/\delta)$ can grow. The useful batch size for the fixed-error task saturates at order $\eps^{-2}$. Once a single batch reaches the target precision, additional copies can reduce the failure probability through repetition. We give the protocol, then prove that even fully coherent access cannot improve the order in the large-batch regime.

\smpar{Upper bound by independent groups.}

We use the largest available batch up to order $\varepsilon^{-2}$, where one batch already reaches the target scale of sampling noise. Put $M=\min\{L,\varepsilon^{-2}\}$,
$t=\min\{L,\lceil\varepsilon^{-2}\rceil\}$, and choose the smallest
$q\geq1$ satisfying $(t-1)\lambda_q\leq 1$.
Then $\operatorname{Var}(Z)\leq 2/t$ and $q=O(\sqrt t)$.
For instance $\lambda_q\leq\pi^2/(4q^2)$ follows from
$\cos\alpha\geq 1-2\alpha/\pi$ and $\sin\alpha\leq\alpha$.
Average $g=\lceil 12/(t\varepsilon^2)\rceil$ independent batches.
Chebyshev's inequality bounds the failure probability by $1/6$.
Take the median of the least odd number $s\geq(9/2)H$ of independent
such averages, where $H=\ln(1/\delta)$.
Hoeffding's inequality bounds the probability of a bad median by
$\exp(-2s/9)\leq\delta$. For $0<\varepsilon\leq1$ and $\delta\leq 1/3$,
this gives
\begin{align*}
 N_{\rm used}&=sgt=O(H/\varepsilon^2),\\
 B&\leq sgq(2n+\lceil\log_2 t\rceil+1)
   =O\!\left(\frac{(n+\log_2(2M))H}{\varepsilon^2\sqrt M}\right).
\end{align*}
Indeed $M\leq t\leq 2M$ and $t\varepsilon^2\leq 2$.
For $d=2^n\geq M^{(1+\kappa)/2}$ with $\kappa>0$ the address term is
$O(n)$. Each site stores $nt$ data qubits plus local workspace.
The protocol requires coherent addressing of these registers.
A serial scan of controlled swaps suffices, although its gate cost can
be large. Neither local circuit depth nor the time required to distribute
high-quality Bell pairs is included in $B$.

The median protocol uses $sgq$ replies. The return bits equal the forward qubit count in this implementation. Alice can send a final decision bit for a test, or the $sg$ clock outcomes to let Bob form the estimate. Neither the return traffic nor the number of rounds is claimed optimal. Section~\ref{sec:worked} compares explicit costs at fixed error. We next ask why even arbitrary encodings must pay the same order of quantum communication.

\smpar{Converse for batches up to the sampling scale.}
We resume Theorem~\ref{thm:cut-test} with its notation, including $h=\log_2 r$. Unlike a fixed acceptance gap, a small failure probability requires control of rare events.

Assume $L\le\eps^{-2}$. We now prove Theorem~\ref{thm:cut-test} with $u=c\eps\le1/2$ and $N=\lceil CH/\eps^2\rceil$. Use the original protocol and the groups from Sec.~\ref{sec:twoconstraints}, with $t=2L$ and $T_0=Jt$. Taking the null law first in the relative entropy makes the chain rule average the conditional costs at zero.

Take $\gamma=\kappa/(1+\kappa)$ and $D_0=\sqrt2$. Indeed $t=2L$ and $r\ge L^{(1+\kappa)/2}$. In what follows $A,b,w$ have the values in Lemma~\ref{lem:slope}.

\smpar{Rare outcomes.}
Equation~\eqref{eq:small-shift} bounds a change in absolute mass, whereas the chain rule below requires a relative entropy. A transcript with a very small likelihood ratio can contribute disproportionately to that entropy. We control both tails by returning to the latent signs.

At fixed history, put $R=dp_u/dp_0$ for the likelihood ratio of the next group record. Under $p_0$ this is the conditional expectation
of $Z=\prod_{i=1}^t(1+u \xi_i)$ given the transcript, with $\xi_i$
independent fair signs. The laws have the same support. Jensen's
inequality and expansion give
\begin{align*}
 \mathbb E_0(R-1)^4
 &\le (1+6u^2+u^4)^t-4(1+3u^2)^t+6(1+u^2)^t-3
 \le C_3(tu^2)^2,\\
 \mathbb E_0 R^{-8}
 &\le \left(\frac{(1+u)^{-8}+(1-u)^{-8}}{2}\right)^t
 \le \exp(C_3tu^2).
\end{align*}
In the first bound the constant and linear terms in $u^2$ cancel.
The second derivative in $u^2$ is $O_c(t^2)$ since $tu^2\le2c^2$.
The second bound uses the even Taylor expansion for $|u|\le1/2$.
One $C_3$ suffices for both bounds uniformly over histories and protocols.

Put $p=p_0(A^c)$. From $-\ln R\le R^{-1}-1$ and
$\mathbb E_0 R=1$ we obtain
\[
 D_{\rm KL}(p_0\Vert p_u)\le\mathbb E_0[(R-1)^2/R].
\]
On $A$, H\"older's inequality with exponents $2,8/3,8$ gives
\begin{align*}
 \mathbb E_0[\mathbf 1_A(R-1)^2/R]
 &\le (\mathbb E_0\mathbf 1_A|R-1|)^{1/2}
       (\mathbb E_0(R-1)^4)^{3/8}
       (\mathbb E_0 R^{-8})^{1/8}
 \le C_4\sqrt\eta\,tu^2,
\end{align*}
since $\mathbb E_0\mathbf1_A|R-1|=\|p_u^A-p_0^A\|_1\le16\eta u\sqrt t$ by Eq.~\eqref{eq:small-shift}. On $A^c$, applying exponents $4,2,4$
to the indicator, the squared deviation, and $1/R$ bounds the
contribution by $C_5 p^{1/4}tu^2$.

\smpar{Composition.}
For each history, the conditional divergence is now at most a constant times $tu^2(\sqrt\eta+p^{1/4})$. Its first term is small by choice of $\eta$. A large contribution from the second term requires many groups to incur a charge in expectation.
Let $p_k$ denote the conditional probability of a costly group given
the actual history under the null. Such a group costs strictly more than
$\gamma\eta h\sqrt t/4$, so
\[
 \sum_{k=1}^J t\,\mathbb E_0 p_k
  \le \frac{4\sqrt t}{\gamma\eta h}\mathbb E_0 B .
\]
For the full transcript laws $Q_0,Q_u$, the relative entropy chain
rule averages the conditional bounds under $Q_0$. Concavity of the
fourth root gives
\begin{equation}\label{eq:adaptive-kl}
 D_{\rm KL}(Q_0\Vert Q_u)
 \le C_6u^2\left(\sqrt\eta\,T_0+
 T_0^{3/4}\left[\frac{4\sqrt t}{\gamma\eta h}
                    \mathbb E_0 B\right]^{1/4}\right).
\end{equation}
Here $C_6$ is independent of $\eta$ once $r_0$ has been chosen
sufficiently large. Applying the log-sum inequality to $E,E^c$
lower bounds the left side by
$(1-2\delta)\ln((1-\delta)/\delta)\ge c_0H$
for an absolute $c_0>0$. Since $u^2T_0=O_{C,c}(H)$, first choose
$\eta$ small enough that the first term costs at most $c_0H/2$,
then take $r_0$ large enough for the coefficient estimates.
Since $T_0=\Theta_C(H/\eps^2)$ and $t=2L$, the remaining term requires
$\mathbb E_0B=\Omega_{C,C_\Gamma,c,\kappa}(hH/(\eps^2\sqrt{L}))$, proving Eq.~\eqref{eq:binary-converse} for $M=L$.

\smpar{Converse with full coherent access.}

Suppose $L>\eps^{-2}$. The moment bound for small batches would now carry a factor exponential in $tu^2$. We relax the reset restriction and consider one experiment on
all $N$ copies. A bound in this larger class also holds at every $L>\eps^{-2}$. We show that suppressing the error to $e^{-H}$ requires effective degree at least of order $H/\eps$. Write $\beta=\mathbb E_0 B$, assumed finite, and
abort before exceeding $b=\lfloor24\beta\rfloor$ pairs. Let $p(f)$
be the probability of $E$ and completion without abort. Markov's
inequality gives
\[
 p(0)\ge1-\delta-1/24\ge5/8,\qquad
 p(u)\le\delta,\qquad u=c\eps\le1/2.
\]
When $\beta=0$ no null probability is lost. This event remains rare under the alternative because we remove costly branches without conditioning.

Fix a sufficiently small constant $\lambda>0$ and let
$m=\lfloor\lambda H/\eps\rfloor$. Suppose
$b\le\gamma h(m+1)/4$ where $\gamma=\kappa/(1+\kappa)$.
For $j>m$,
\[
 \frac{eC_{\Gamma}N}{rj}=O_{C,C_{\Gamma},\lambda}\!\left(\frac{1}{r\eps}\right)
 = O_{C,C_{\Gamma},\lambda}(r^{-\gamma}),
\]
since $M=\eps^{-2}$ gives $r\ge\eps^{-(1+\kappa)}$.
Applying Lemma~\ref{lem:coeff} with the displayed bound now gives
$|[f^j]p|\le r^{-\gamma j/4}$. The degree-$m$ truncation $q$ has
uniform error at most
$\tau=2r^{-\gamma(m+1)/4}\le\delta/100$ on $[-1,1]$
for all sufficiently small $\eps$, uniformly in $H\ge\ln3$. Indeed,
$-\ln(\tau/2)\ge\gamma\lambda H\ln r/(4\eps)$, so the tail is small even on the scale of the target error.

\smpar{From one alternative to an interval.}
Even a low-degree polynomial can vanish at a prescribed point. The sign representation rules out such an isolated dip by forcing small values throughout a neighborhood of the alternative. This step needs no performance guarantee at a third input. Set
$a=\min\{c/2,1/(4\sqrt{C+1})\}$. For $|f-u|\le a\eps$,
take $\eps$ small enough that $|f|<1$. The sign representation gives a likelihood ratio $Z_{f,u}$
on the $N$ latent signs with
\[
 \mathbb E_u Z_{f,u}^2
 =\left(1+\frac{(f-u)^2}{1-u^2}\right)^N
 \le e^{H/12}.
\]
Indeed the one-sign ratio at $s=\pm1$ is $(1+fs)/(1+us)$,
and $N\le (C+1)H/\eps^2$ for $\eps\le1$.
Cauchy--Schwarz on the signs and the conditional experiment gives
$p(f)\le(\mathbb E_u Z_{f,u}^2\,p(u))^{1/2}\le e^{-11H/24}$.
Thus an exponentially small error at a single alternative forces
an exponentially small polynomial on an interval of width $2a\eps$.

\smpar{Polynomial growth bound.}
We now have a polynomial of constant size at zero and exponentially small size throughout a nearby interval. We map the inner circle of an annulus onto that interval. The point $0$ then has a preimage halfway between the two circles on a logarithmic scale. This lets us interpolate the two bounds.

On the real interval $[-1,1]$ we have $|q|\le1+\tau\le2$. At any
complex $z$, take a root $w$ of $w+w^{-1}=2z$ with $|w|\ge1$.
The unit-circle argument in the proof of Lemma~\ref{lem:slope} gives
\[
 |q(z)|\le2|w|^m\le2\exp(m|z|),
\]
since $|w|\le|z|+\sqrt{1+|z|^2}\le\exp(|z|)$.
Now put
\[
 \rho=\frac ca+\sqrt{(c/a)^2-1}>1,\qquad
 g(w)=q\!\left(u+\frac{a\eps}{2}(w+w^{-1})\right),\qquad
 A_*=c+\frac a2(\rho^2+\rho^{-2}).
\]
Then $g(-\rho)=q(0)$. The inner circle $|w|=1$ maps into
$[u-a\eps,u+a\eps]$, giving $|g|\le2e^{-11H/24}$. On the outer
circle $|w|=\rho^2$, the complex bound gives
$|g|\le 2\exp(A_*m\eps)$.
By the three-circles inequality on this annulus,
\[
 0.38\le(5/8-\tau)^2\le |q(0)|^2
 \le 4\exp(-11H/24+A_*m\eps).
\]
For completeness, the logarithm of the maximum modulus is convex in
the log radius. Subtract from $\ln|g(w)|$ the affine function of
$\ln|w|$ interpolating the two boundary log bounds and apply the
maximum principle. Zeros give value $-\infty$ and cause no difficulty.
For $H\ge10$, taking $A_*\lambda\le1/12$ makes the right side at most
$4e^{-3H/8}<0.38$. For $\ln3\le H<10$,
$q(0)-q(u)\ge 5/8-\delta-2\tau>1/4$, while the interior derivative
bound in the proof of Lemma~\ref{lem:slope} gives $|q(0)-q(u)|=O(mu)=O(c\lambda H)$.
A sufficiently small fixed $\lambda$ therefore gives a contradiction
in both ranges. Thus $24\beta\ge b>\gamma h(m+1)/4$, proving
\eqref{eq:binary-converse} for $M=\eps^{-2}$.\hfill$\square$

\smhead{Statistical Information and the Cost of Precision}\label{sec:C}
A fixed error tolerance can hide a loss of sensitivity. Measuring a fixed fraction of the pairs exactly preserves the order of the standard deviation, but also discards the information in every unused pair. The clock instead reads every pair to finite resolution. We compare these choices on $\rho_f$ at independence.

\smsub{The information in a count}\label{sec:localinfo}

The test in Sec.~\ref{sec:confidence} compares two source settings. For a small change in $f$, the information in the count $K$ sets the benchmark. Sections~\ref{sec:budgetfi} and \ref{sec:sharp} fix the communication budget. Sections~\ref{sec:precision}--\ref{sec:near} fix the allowed loss. Sections~\ref{sec:blocksfi} and \ref{sec:adaptivefi} extend the budget bounds to resets and adaptive spending.

Write $u=1/d$ and $\mu_f=u+(1-u)f$. For $x=\pm1$ let $\Pi_x=(I+xF)/2$. The spectral decomposition is
\begin{equation}\label{eq:sectorsC}
 \rho_f=\sum_{x=\pm1} p_f(x)\frac{\Pi_x}{\tr\Pi_x},
 \qquad p_f(x)=\frac{1+x\mu_f}{2},\qquad \tr\Pi_x=\frac{d(d+x)}2 .
\end{equation}
Only the weights vary with $f$. One can therefore draw independent swap signs $X_1,\ldots,X_N$ and give the protocol the corresponding normalized projectors. These signs have mean $\mu_f$, unlike the auxiliary labels of mean $f$ in Sec.~\ref{sec:twoconstraints}. Given $K$, the positions of the $K$ positive signs are uniform for every $f$. Thus the output of \emph{any} joint measurement can be simulated from $K$ by a classical channel independent of $f$. This argument includes protocols that leave some pairs untouched. The count is itself measurable by a joint experiment.

Fix a protocol independent of $f$ and let $Y$ be Bob's classical output, including any failure or abort. Write $P_f$ for its law. Its score $s_Y(f)$ is the fractional rate of change of the probability density of the observed result. The Fisher information is its mean square,
\[
 s_Y(f)=\partial_f\ln\frac{dP_f}{dP_0}(Y),\qquad
 \mathcal I_Y(f)=\mathbb E_f s_Y(f)^2 .
\]
Here and below $|f|<1$. The physical extension in Eq.~\eqref{eq:mub} permits a two-sided derivative at independence. All sign strings have positive weight, so the output laws have common support. Differentiating their finite mixture gives
\[
 s_Y(f)=\mathbb E_f[s_X(f)\mid Y],\qquad
 s_X(f)=\sum_{i=1}^N\frac{(1-u)(X_i-\mu_f)}{1-\mu_f^2}
       =\frac{(1-u)(2K-N-N\mu_f)}{1-\mu_f^2}.
\]
Both scores have mean zero. Conditional averaging can only decrease their variance. Since $K$ determines $s_X(f)$, counting attains the maximum Fisher information over all measurements, the quantum Fisher information~\cite{bcfi},
\begin{equation}\label{eq:qfiC}
 \mathcal J_N(f)=\frac{N(1-u)^2}{1-\mu_f^2},\qquad
 \mathcal J_N(0)=N\frac{d-1}{d+1}.
\end{equation}

\begin{samepage}
At $f=0$ we have $s_X(0)=(R-Nu)/(1+u)$ for $R=\sum_i X_i=2K-N$. By total variance,
\begin{align}
 1-\frac{\mathcal I_Y(0)}{\mathcal J_N(0)}
 &=\frac{\mathbb E_0\operatorname{Var}_0(K\mid Y)}
         {\operatorname{Var}_0 K},
 &\operatorname{Var}_0 K&=\frac{N(1-u^2)}4 ,\label{eq:countloss}\\
 V_{\rm res}:=\mathbb E_0\operatorname{Var}_0(R\mid Y)
 &=(1+u)^2[\mathcal J_N(0)-\mathcal I_Y(0)] .
 \label{eq:loss}
\end{align}
\par\end{samepage}
The numerator in Eq.~\eqref{eq:countloss} is the mean square error of the best predictor $\mathbb E_0[K\mid Y]$. A loss of at most $\ell$ allows an rms uncertainty of at most $\sqrt{\ell}$ times the original standard deviation. Equivalently $V_{\rm res}\le\ell N(1-u^2)$. These identities concern statistical sensitivity, irrespective of how the measurement disturbs the quantum state. They also apply to the full classical transcript, including private records. Giving the analyst this additional record can only reduce the mean residual variance.

Two varying weights alone do not imply a communication cost. Local operations and classical communication suffice for a mixture of two fixed orthogonal pure states~\cite{zhou}. Here the weights multiply the symmetric and antisymmetric states familiar from quantum data hiding and restricted discrimination~\cite{egg,mw,cwy}. For example, when both sites measure in the same basis, the probability of a match is $a_f=(1-f)/d+2f/(d+1)$. The binary record has information $(a'_0)^2/[a_0(1-a_0)]=\mathcal J_1(0)/(d+1)$ per pair. This comparison concerns one measurement. The bounds below allow collective processing.

\smpar{From variance to information.}
For a fixed statistic $T=T(Y)$ with finite, nonzero variance, differentiating its mean gives
$\partial_f\mathbb E_f T=\mathbb E_f[(T-\mathbb E_f T)s_T(f)]$.
Since $s_T(f)=\mathbb E_f[s_Y(f)\mid T]$, conditional Jensen and Cauchy--Schwarz give
\[
 \mathcal I_Y(f)\ge\mathcal I_T(f)
 \ge\frac{(\partial_f\mathbb E_f T)^2}{\operatorname{Var}_f T}.
\]
We use this bound first for a single clock reading and then for a weighted average over batches.

\smsub{Fisher information under a hard cap}\label{sec:budgetfi}
This section and Sec.~\ref{sec:sharp} prove Theorem~2 of the Letter. We write $I_Y=\mathcal I_Y(0)$ and $J=\mathcal J_N(0)$. The budget $b$ is deterministic, whereas $B$ is the actual expenditure. First assume $B\le b$ on every path. We may take finite partitions of the record in any upper bound. Indeed the resulting scores are conditional means of the full score, and their squared norms approach its squared norm by simple-function approximation. Null outcomes can be dropped by common support.

\smpar{A degree bound that includes rare outcomes.}
Let $p_y(f)$ be the probabilities of the cells of a partition and choose $1\le k\le N$. Define
\[
 c_j(y)=[f^j]p_y(f),\quad
 \tau_y=\sum_{j>k}|c_j(y)|,\quad \tau=\sum_y\tau_y,\qquad
 Q_y(f)=\tau_y+\sum_{j=0}^k c_j(y)f^j .
\]
For $-1\le f\le1$ we have $p_y\le Q_y\le p_y+2\tau_y$. At zero the slopes agree and $Q_y(0)=p_y(0)+\tau_y$. The Fej\'er--Riesz theorem \cite{fejer} factors the nonnegative trigonometric polynomial $Q_y(\sin\theta)$ as $|h_y(e^{i\theta})|^2$ with $\deg h_y\le k$. Set $g_y(z)=e^{-ikz}h_y(e^{2iz})$. Its frequencies lie in $[-k,k]$ and $|g_y(z)|^2=Q_y(\sin 2z)$ for real $z$. Differentiating at zero gives $|Q_y'(0)|\le |g_y(0)|\,|g_y'(0)|$. Applying the scalar trigonometric Bernstein inequality \cite{bernstein} to every unit projection of $g=(g_y)_y$ yields
\[
 \sum_y\frac{Q_y'(0)^2}{Q_y(0)}\le\|g'(0)\|_2^2
 \le k^2\sup_{z\in\mathbb R}\|g(z)\|_2^2\le k^2(1+2\tau).
\]
The score in each cell has magnitude at most $N$ by Sec.~\ref{sec:localinfo}. Consequently the difference made by restoring its denominator is at most $N^2\tau_y$, however small $p_y(0)$ may be. We obtain
\begin{equation}\label{eq:degreeFI}
 I_Y\le k^2(1+2\tau)+N^2\tau
 \quad\text{for the partition,}\qquad
 \tau\le 2^b\sum_{j>k}\binom Nj(2/d)^j .
\end{equation}
The second bound is Lemma~\ref{lem:coeff}, applied once to the entire experiment. It is independent of the partition.

\smpar{Application to a link with a hard cap.}
For $N\le d^{1-\gamma}$ and $b\ge4n$ take $k=\min\{N,\lceil16b/(\gamma n)\rceil\}$. For sufficiently large $d$, $2eN/d\le d^{-\gamma/2}$, so the tail is at most $2^{1-7b}$ by geometric summation. Together with $I_Y\le J$ this gives $O_\gamma(\min\{N,(b/n)^2\})$. For the other direction, take $t=N$ and $q=\lfloor b/(2n+1+\lceil\log_2 N\rceil)\rfloor$ in Lemma~\ref{lem:batch}. Then $q\asymp b/n$ and
\[
 I_Z\ \ge\ \frac{(\partial_f\mathbb E_f Z|_{f=0})^2}{\mathrm{Var}_0 Z}
       =\frac{J}{1+(N-1)\lambda_q}
       =\Omega(\min\{N,(b/n)^2\}).
\]
The first inequality applies the covariance bound of Sec.~\ref{sec:localinfo} to $T=Z$. One-way transmission of $\min\{N,\lfloor b/n\rfloor\}$ registers gives the linear lower bound. Section~\ref{sec:sharp} proves its converse, including the leading coefficient.

\smsub{What a collective one-way encoding can retain}\label{sec:sharp}
We give a finite bound for every $n,N\ge1$, allowing variable message lengths. In this subsection entropies are in bits. Define
\[
 a_d=\begin{cases}
 2/\ln 2,&d=2,\\
 d\log_2(d-1)/(d-2),&d>2 .
 \end{cases}
\]
Then
\begin{equation}\label{eq:sharpone}
 \mathbb E_0 B\ge nN-a_dN(1-d^{-2})(1-I_Y/J).
\end{equation}
In particular $I_Y/J\le \mathbb E_0 B/(nN)+O(1/d)$, since $a_d=n+O(n/d)$ and $0\le I_Y/J\le1$. Sending a fixed subset of the registers saturates the leading term.

\smpar{Reduction to one operator.}
In the absence of replies Bob can postpone his operations. Give him a refinement $c$ of Alice's classical record down to a single Kraus operator $K_c$ from her input to the message register $Q$. This can only improve his information. The branch probabilities are independent of $f$ because Alice's marginal is fixed. With a general record, take densities of the instrument with respect to its null law on each length class, then decompose the positive Choi matrix into columns of its square root. On each nonzero branch rescale $K=K_c$ so $\tr K^\dagger K=1$ and put
\[
 \tau=KK^\dagger,\quad M=\sqrt{K^\dagger K},\quad
 w_i=d^{-1}\|\tr_i M\|_2^2,\qquad \pi=I/d .
\]
Let $C_i$ be the marginal on $Q$ and reference $i$ of the unit vector $|K\rangle\!\rangle=\sum_z K|z\rangle\otimes|z\rangle$. Conditioned on this branch, Bob has state $\omega_f=d^N(K\otimes I)\rho_f^{\otimes N}(K^\dagger\otimes I)$, with all Alice registers ordered first. At zero, expanding the swap in matrix units gives
\[
 \omega_0=\tau\otimes\pi^{\otimes N},\qquad
 \omega'_0=\sum_i \frac{d C_i^{T_i}-\tau\otimes I_i}{d(d+1)}
                          \otimes\pi^{\otimes(N-1)}_{\ne i}.
\]
The transpose $T_i$ acts on the reference identified with Bob's $i$th input.

\smpar{Sensitivity of a branch.}
Work on the support of $\omega_0$, which contains all the $\omega_f$. For eigenvalues $\eta_a$ of $\omega_0$ the symmetric logarithmic derivative formula \cite{bcfi} and the arithmetic--geometric mean inequality bound the conditional information $I_c$ by
\[
 I_c\le\sum_{a,b}\frac{2|(\omega'_0)_{ab}|^2}{\eta_a+\eta_b}
 \le\|\omega_0^{-1/4}\omega'_0\omega_0^{-1/4}\|_2^2 .
\]
The site terms in this norm are orthogonal, since the numerator at $i$ traces to zero on $i$ and every other term is scalar there. Write $H=\tau^{-1/4}$. The two complementary reductions of $(H\otimes I)|K\rangle\!\rangle$ have the same nonzero spectrum. Since $K^\dagger\tau^{-1/2}K=M$, the reduction on the remaining references is $(\tr_i M)^T$. Thus
\[
 \|(H\otimes I)C_i(H\otimes I)\|_2^2=\|\tr_i M\|_2^2=d w_i .
\]
Partial transpose on $i$ preserves this norm. Expanding the square, using $\tr_i C_i=\tau$ for the cross term, gives
\begin{equation}\label{eq:branchFI}
 I_c\le\sum_i\frac{d^2 w_i-1}{(d+1)^2},
 \qquad
 \sum_i(1-w_i)\le N(1-d^{-2})(1-I_c/J).
\end{equation}

\smpar{Entropy needed for these overlaps.}
We use the entropy tensorization of Fang \cite{fang} (Eqs.~(49), (51), (55), (56) and Appendix A of version 2), in its linear form for a positive Hilbert--Schmidt unit vector $M$ on $(\mathbb C^d)^{\otimes N}$. The orthogonal projection onto matrices scalar on site $i$ is $M\mapsto (I_i/d)\otimes\tr_i M$, whose squared norm is $w_i$. In bits the inequality gives
\[
 B(c)\ \ge\ \log_2\operatorname{rank}M^2\ \ge\ S(M^2)
 \ \ge\ nN-a_d\sum_i(1-w_i).
\]
The first inequality holds because $\dim Q\le 2^{B(c)}$. Apply Eq.~\eqref{eq:branchFI} and average over $c$. The refined record has information $\mathbb E_c I_c\ge I_Y$, proving Eq.~\eqref{eq:sharpone}.

For $b\ge n$ and arbitrary $N$, either a hard cap or a constraint $\mathbb E_0B\le b$ therefore gives one-way optimum of order $\min\{N,N/d+b/n\}$. Indeed measuring both registers in the same basis and recording equality already gives $J/(d+1)$ information for free, and one may take the better of this procedure and direct transmission. For $N\le d^{1-\gamma}$ the free contribution is negligible at the budgets of Theorem~2. For a second proof of the one-way scaling using the guessing bound, see Sec.~\ref{sec:fraccost}.

\smsub{The precision theorem and an attaining protocol}\label{sec:precision}
The orders in Theorem~2 of the Letter cannot distinguish a fixed fraction of $J$ from all of it. For Theorem~3 we therefore fix the allowed loss and minimize the expected cost at independence.

\begin{theorem}[Precision dependence]\label{thm:precision}
For $\rho_f$, let $B^*_{\rm fb}(L,\ell)$ and $B^*_{\to}(\ell)$ be the infima of $\mathbb E_0 B$ with feedback and one way, respectively, over protocols using at most $N$ pairs and satisfying $\mathcal I_Y(0)\ge(1-\ell)\mathcal J_N(0)$. Fix $C'>0$ and $0<\alpha_0<1$. As $N\to\infty$ with $N\le C'd$, uniformly in $1\le L\le N$ and $0\le\ell\le1-\alpha_0$,
\begin{equation}\label{eq:precisionsm}
 B^*_{\rm fb}(L,\ell)=\Theta_{\alpha_0,C'}\!\left(\frac{nN}{\sqrt{1+\ell L}}\right),
 \qquad B^*_{\to}(\ell)=\Theta_{\alpha_0,C'}(nN).
\end{equation}
At $\ell=0$ both optima equal $nN$ for every $N,n\ge1$, without the dimension condition.
\end{theorem}

We first construct a measurement. The converse for a fixed fraction follows from the bounds in Sec.~\ref{sec:B}. Exact recovery of the count then identifies the finest resolution the readout could need. To interpolate between the two regimes we will track how well the readout predicts a phase that advances by a chosen amount per count.

\smpar{Batch size and call count.}
Put $\alpha=1-\ell$. Split the $N$ pairs into independent batches of size $L$ with a possibly shorter final batch. In a batch of size $t$ transmit Alice's $t$ registers and take the mean of the swap signs if $\ell t\le1$. Otherwise choose the least $q\ge1$ satisfying
\begin{equation}\label{eq:qcriterion}
 (t-1)\lambda_q\le\alpha^{-1}-1=\frac{\ell}{1-\ell}.
\end{equation}
Alice sends Bob the clock outcome index for that batch. By Lemma~\ref{lem:batch}, the score $Z_b$ for batch $b$ of size $t_b$ has mean $\mu_f$ and variance at most $(1-\mu_f^2)/(\alpha t_b)$ in either case. Indeed the clock multiplies the variance of the sign mean by $1+(t_b-1)\lambda_q$. Thus Bob can retain just the weighted average
\[
 \widehat\mu=\frac1N\sum_b t_b Z_b,\qquad
 \mathbb E_f\widehat\mu=\mu_f,\qquad
 \operatorname{Var}_f\widehat\mu
 \le\frac{1-\mu_f^2}{\alpha N^2}\sum_b t_b
 =\frac{1-\mu_f^2}{\alpha N}.
\]
Take $Y$ to contain the batch results. Apply the covariance bound in Sec.~\ref{sec:localinfo} to $T=\widehat\mu$. Since $\partial_f\mathbb E_f\widehat\mu=1-u$, we obtain
\begin{equation}\label{eq:scalarinfo}
 \mathcal I_Y(f)\ge\mathcal I_{\widehat\mu}(f)
 \ge\frac{(1-u)^2}{\operatorname{Var}_f\widehat\mu}
 \ge\alpha\mathcal J_N(f).
\end{equation}
In particular, Eq.~\eqref{eq:qcriterion} is sufficient. The actual information can exceed this variance-based guarantee.

Since $\lambda_q=O(q^{-2})$, the clock requires $O(\sqrt{t/\ell})$ calls when $\ell t>1$. Each batch costs $O_{C'}(nt/\sqrt{1+\ell t})$ qubits under either rule. Even counting the correction bits and the final clock report at unit cost preserves this order, since $\log_2 L=O_{C'}(n)$. The function $t/\sqrt{1+\ell t}$ increases with $t$ and there are at most $2N/L$ batches. This proves the upper bound including the remainder. Sending all registers attains $\mathcal J_N$ one way.

\smpar{A finite output alphabet.}
An exact scalar may require many classical bits. For fixed $0<\alpha<1$, Bob can store a result in $\tfrac12\log_2 N+O_\alpha(1)$ bits. First use the protocol at fraction $\alpha'=(1+\alpha)/2$. Round $\widehat\mu\in[-1,1]$ to one of its two neighboring grid points with probabilities that preserve its conditional mean. For
\[
 K_{\rm bin}=\left\lceil 2\sqrt{\frac{N}{3(\alpha^{-1}-(\alpha')^{-1})}}\right\rceil
\]
equal intervals, the additional variance is at most $1/K_{\rm bin}^2\le(1-u^2)(\alpha^{-1}-(\alpha')^{-1})/N$, as $d\ge2$. The derivative of the mean is unchanged. The covariance argument in Eq.~\eqref{eq:scalarinfo} therefore gives at least $\alpha\mathcal J_N(0)$ for this rounded result. The bit count excludes working memory and messages.

\smpar{Fixed sample size.}
For fixed $0<\ell<1$, the least $q$ in Eq.~\eqref{eq:qcriterion} is asymptotic to $(\pi/2)\sqrt{(1-\ell)t/\ell}$. At $n=20$ and $t=10{,}000$, the fractions $50\%$, $90\%$ and $99\%$ require $156$, $470$ and $1562$ calls, respectively, under this criterion. The corresponding costs are $8{,}580$, $25{,}850$ and $85{,}910$ qubits. Section~\ref{sec:worked} bounds the probability of exceeding a specified error, a different target.

For $n=20$ and $N=L=65{,}536$, a loss allowance of $1\%$ permits about $12.8$ counts of rms uncertainty. The lower bound $[1+(N-1)\lambda_q]^{-1}$ on the retained fraction passes from $0.989997$ at $q=3999$ to $0.990002$ at $q=4000$. Each call uses 17 tag qubits. In 4000 rounds the protocol sends $4000(2n+17)=228{,}000$ qubits and returns as many classical bits. One of $8001$ clock outcomes takes 13 additional bits to report. Each site holds $1{,}310{,}720$ data qubits coherently. Direct transmission of $\lceil 0.99N\rceil$ registers also reaches $99\%$ and costs $1{,}297{,}620$ qubits. Exact retention costs $1{,}310{,}720$ qubits. Charging each classical bit as one qubit raises the clock cost to $456{,}013$ units. At $99.9\%$ the same criterion gives $q=12{,}709$ and $1{,}448{,}841$ units, more than direct transmission of all registers. These comparisons concern the specified implementations.

\smsub{Two limits of resolution: a fixed fraction and exact retention}\label{sec:fraccost}\label{sec:exact}
We first reuse the two converse arguments of Sec.~\ref{sec:B} to bound the cost of a fixed fraction. Requiring all the information changes the task. The right side of Eq.~\eqref{eq:countloss} must vanish, so neighboring counts have to be distinguished perfectly.

\begin{corollary}\label{cor:localinfo}
Fix $0<\alpha<1$ and $C'>0$. To retain at least $\alpha\mathcal J_N(0)$, the minimum expected communication at zero is $\Theta(nN)$ one way and $\Theta(nN/\sqrt L)$ with feedback, as $N\to\infty$ with $N\le C'd$. The bounds hold uniformly for $1\le L\le N$. Constants can depend on $C'$ and $\alpha$.
\end{corollary}
\begin{proof}
Section~\ref{sec:precision} supplies the upper bounds. We prove both lower bounds directly, without assuming Theorem~\ref{thm:precision}.

\emph{One way.}
At fixed $N$ the likelihood ratio $r_f=dP_f/dP_0$ is a conditional mean of $\prod_i(1+f\xi_i)$ given $Y$ under the null, using the independent fair auxiliary signs $\xi_i$ of Sec.~\ref{sec:twoconstraints}. This polynomial lies between $(1-|f|)^N$ and $(1+|f|)^N$, and its derivatives are locally bounded uniformly in $Y$. Expanding $r_f\ln r_f$ at zero and using $\mathbb E_0 r_f=1$ thus yields
\[
 D(P_f\Vert P_0)=\tfrac12 f^2\mathcal I_Y(0)+o(f^2).
\]
Use $a=f>0$ in Eq.~\eqref{eq:chainpgm}, apply data processing to Bob's record and take $f\downarrow0$. The guessing probabilities $p_i$ are fixed by Alice's instrument and the label law. Hence
\[
 \sum_i\mathbb E(p_i-1/d)\ge\tfrac12\mathcal I_Y(0)
 \ge\frac{\alpha N(d-1)}{2(d+1)} .
\]
The average guessing probability stays bounded away from zero. The chain rule in Sec.~\ref{sec:oneway} gives $\mathbb E_0 B=\Omega_\alpha(nN)$. Taking $\alpha=\alpha_0$ proves the one-way lower bound throughout Eq.~\eqref{eq:precisionsm}.

\emph{With feedback.}
Apply Eq.~\eqref{eq:group-score} of Sec.~\ref{sec:fisher} directly at zero. Here the information and the expected cost are evaluated at the same parameter, so we can dispense with the global cap. Group complete batches as in that proof, with $J=\lceil N/L\rceil$, $t=2L$ padded slots and threshold $w=\eta n\sqrt t/12$. Lemma~\ref{lem:slope} applies with $\gamma=1/3$ and $D_0=\sqrt{2C'}$, since $t\le2C'd$. Let $p_g$ denote the probability of exceeding $w$ in group $g$ conditional on its history. Then $\sum_g\mathbb E_0 p_g\le\mathbb E_0 B/w$. Summing the conditional information bounds, using concavity of the square root and reducing the full transcript to $Y$ gives
\[
 \mathcal I_Y(0)\le C_2Jt\left(\eta^{2/3}+\sqrt{\frac{\mathbb E_0 B}{Jw}}\right).
\]
Here $Jt\le4N$ and $\mathcal J_N(0)\ge N/3$. Choose $\eta>0$ sufficiently small depending on $\alpha$, then take $d$ sufficiently large. The target forces $\mathbb E_0B=\Omega(Jw)=\Omega_{\alpha,C'}(nN/\sqrt L)$.
\end{proof}

\smpar{A second proof of the one-way scaling in Theorem 2 of the Letter.}
The same guessing argument also gives the order of the one-way bound in Sec.~\ref{sec:sharp} without entropy tensorization. Suppose $B\le b$ on every path and put $S=\sum_i\mathbb E p_i$. The bound $\sum_i\mathbb E(p_i-1/d)\ge I_Y/2$ above holds before imposing a target fraction. Combining it with Jensen's inequality for the information cost in Sec.~\ref{sec:oneway} gives
\[
 I_Y\le 2(S-N/d),\qquad
 S[\ln(dS/(2eN))]_+\le b\ln 2 .
\]
If $S\ge1$ and $N\le d^{1-\gamma}$, the logarithm is at least $\gamma\ln d-\ln(2e)$. If $S<1$, $I_Y<2$. Thus $I_Y=O_\gamma(b/n)$ for $b\ge4n$.

\smpar{Exact sensitivity requires the parity of all swaps.}

Zero loss in Eq.~\eqref{eq:countloss} forces Bob to recover $K$ almost surely at zero, so he also knows
\[
 (-1)^{N-K}=\prod_i X_i .
\]
This one bit is the sign of $F_N=F^{\otimes N}$, the swap of two entire registers of dimension $s=d^N$ each. At zero the input is $I/s^2$. Conditional on parity, it is the normalized projector onto the corresponding eigenspace of $F_N$. Thus correctness almost surely under the null implies perfect discrimination on both full eigenspaces. We require only a classical answer. Nondestructive discrimination would impose an additional constraint on the final state~\cite{lhk}.

To quantify the information in this bit alone, put $P=(-1)^{N-K}$. Independence gives $\mathbb E_f P=\mu_f^N$, where $\mu_f=1/d+(1-1/d)f$. From $\Pr_f(P=\pm1)=(1\pm\mu_f^N)/2$ we obtain
\[
 \frac{\mathcal I_P(0)}{J}
 =\left.\frac{(\partial_f\mu_f^N)^2}{J(1-\mu_f^{2N})}\right|_{f=0}
 =\frac{N(d^2-1)}{d^{2N}-1}.
\]

\smpar{Fixed supply.}
Let $\Phi_r$ be a normalized maximally entangled projector of Schmidt rank $r$. With this fixed resource, measurements positive under partial transpose give a relaxation of local discrimination~\cite{zhu}. See also Ref.~\cite[Prop.~5.12]{whcost} for the related fixed-resource discrimination problem for Werner--Holevo channels. Here we need a bound on the mean cost for a measurement on states. Let $J_0$ be the difference of the two effects of a perfect test on inputs and resource. Then $\|J_0^\Gamma\|_\infty\le1$, where $\Gamma$ transposes Bob's entire laboratory. Since $F_N^\Gamma=s\Phi_s$,
\[
 s^2=\tr[J_0(F_N\otimes\Phi_r)]
 \le\|F_N^\Gamma\|_1\|\Phi_r^\Gamma\|_1=sr.
\]
The equality adds the dimensions of the two eigenspaces, so $r\ge s$. This rules out a smaller fixed supply. A bound on the mean must also account for protocols that spend more on rare branches.

\smpar{Variable cost.}
Simulate each transmitted qubit by teleportation, drawing Bell pairs in order from a common stack. Cap the supply at $b$ pairs, aborting immediately before pair $b+1$ would be drawn. For $k\le b$, let $E_{k,\pm}$ be the effects on the data and the first $k$ pairs for completed paths of cost $k$ and decoded parity $\pm1$. On the full stack each such effect carries an identity on the unused pairs. Their partial transposes together form a submeasurement by the finite-round limit in Lemma~\ref{lem:coeff}.

Weighting the null data state by the true parity gives $F_N/s^2$. On every completed cost class, the decoded sign agrees with that parity almost surely. With $\pi_4=I_4/4$ it follows that
\begin{align}
 p_k:=\Pr_0(B=k)
 &=\tr[(E_{k,+}-E_{k,-})(F_N/s^2\otimes\Phi_2^{\otimes k})]
 \le\frac{2^k}{s}\,q_k,\label{eq:parity}\\
 q_k&=\tr[(E_{k,+}+E_{k,-})^\Gamma(\Phi_s\otimes\pi_4^{\otimes k})].\nonumber
\end{align}
Indeed, after partial transposition the data factor becomes $\Phi_s/s$ and $|\Phi_2^\Gamma|=2\pi_4$. For each positive transposed effect use $-|A|\preceq A\preceq |A|$ on the transposed state factor $A$. Crucially, all $q_k$ can be evaluated on the \emph{same} state $\Phi_s\otimes\pi_4^{\otimes b}$. Therefore $\sum_{k=0}^b q_k\le1$ and $\sum_{k=0}^b2^{-k}p_k\le1/s$. Letting $b$ tend to infinity gives
\[
 2^{-\mathbb E_0 B}\le\mathbb E_0 2^{-B}\le d^{-N}.
\]
Thus $\mathbb E_0 B\ge nN$ even without a batch restriction. Direct transmission attains equality, which by strict convexity requires $B=nN$ almost surely at zero.

\smsub{From parity to a phase at variable resolution}\label{sec:near}

A change of one count changes $R$ by two. The phase $e^{i\theta R}$ therefore reverses sign at each step if $\theta=\pi/2$, giving parity up to a fixed factor. A smaller angle probes a coarser resolution. We choose it so that the error allowed by Eq.~\eqref{eq:loss} leaves the predicted and actual phases correlated. This correlation will force the response polynomial of a low-cost measurement to grow too quickly away from the real interval.

\smpar{Grouping adaptive measurements.}
Suppose $\beta=\mathbb E_0 B<\infty$. After early termination append a reset and discard any remaining inputs in batches of at most $L$ at zero cost. Every path now accounts for exactly $N$ signs. We need groups with a \emph{lower} as well as an upper bound on their size. For $L\le N/2$ take the first $J=\lfloor N/(2L)\rfloor$ groups, ending each at the first reset after at least $L$ new pairs have been touched in that group. Each uses $L\le T\le2L$ real pairs, since preceding groups use at most $2L(J-1)$ pairs. Keep any remaining batches as a separate tail. For $L>N/2$ take all $N$ pairs as one group and set $J=1$. In both cases $N/(4L)\le J\le N/L$.

Reveal the full classical transcript $c$, including private outcomes, random seeds, costs, accessed sets, stopping decisions and group lengths. Order pairs by first access with a fixed rule for ties. At a reset only classical history survives and the unused pairs are fresh. Write $c_g$ for the group record and $x_g$ for its sign string. Including the tail as one more factor when present, the joint weight of the signs and transcript at zero is
\[
 \Pr_0(x,c)=\prod_g\left[
    Q_g(c_g\mid c_{<g},x_g)\prod_{i\in g}p_0(x_i)\right].
\]
Here $Q_g$ includes the decision to stop the group. For continuous records use densities relative to the corresponding mixture kernels. Fixing $c$ fixes the sets in this product even when their sizes were random. Each factor now depends on just one string and can be normalized separately. The group sums are therefore conditionally independent. Later records leave the posterior of each earlier group unchanged given its history and own record. Conditioning on the lengths alone would not justify this factorization.

Choose $g$ uniformly among the first $J$ groups and draw its preceding history from the null law. In this experiment let $R_g$ be the sum of its $T$ signs, $B_g$ its cost and $m=\mathbb E_0[R_g\mid g,c_{<g},c_g]$. The conditional variances add. Revealing the full transcript can only reduce their total on average, and any tail contributes a nonnegative term. Consequently
\begin{equation}\label{eq:groupC}
 \mathbb E_0(R_g-m)^2\le V_{\rm res}/J,\qquad
 \mathbb E_0 B_g\le\beta/J .
\end{equation}
We now vary $f$ only in the selected group, keeping the law of the index and preceding history fixed. We also keep $m$ fixed as a function of the record.

\smpar{From count resolution to polynomial growth.}
Set
\[
 \theta=\frac{1}{4\sqrt{1+V_{\rm res}/J}},\qquad
 h=\cos\theta+iu\sin\theta,\qquad z=\frac{(1+u)i\sin\theta}{h}.
\]
These choices turn the phase of one sign into a change of parameter,
\[
 \frac{p_z(x)}{p_0(x)}=\frac{1+x\mu_z}{1+xu}=\frac{e^{i\theta x}}{h}.
\]
Only the polynomials are evaluated at $z$. No source at a complex parameter is required. Let $b=\lfloor4\beta/J\rfloor$, $A=\{B_g\le b\}$ and form the polynomial
\begin{equation}\label{eq:complexread}
 p(f)=\mathbb E_f\!\left[\mathbf1_A h^{T-L}e^{-i\theta m}\right].
\end{equation}
Its statistic has modulus at most one because $T\ge L$ and $|h|\le1$. The factor $h^{T-L}$ compensates for the random length.

Indeed, at a fixed preceding history $H$ a stopped record of length $T=T(c_g)$ has weight
\[
 \sum_{x\in\{\pm1\}^T}Q_g(c_g\mid H,x)\prod_{i=1}^T p_f(x_i).
\]
All continuation and stopping decisions are in the kernel, independent of $f$ at fixed signs. We never divide by the probability of reaching length $T$ or by the probability of $A$. Padding to $2L$ slots multiplies this weight by $(p_f(+1)+p_f(-1))^{2L-T}=1$, even at $z$. The $T$ actual signs contribute $h^{-T}e^{i\theta R_g}$ at $z$ relative to zero. Multiplying by the statistic in Eq.~\eqref{eq:complexread} leaves the same prefactor $h^{-L}$ on every retained path. Thus
\begin{align}
 p(z)&=h^{-L}\mathbb E_0[\mathbf1_A e^{i\theta(R_g-m)}],\nonumber\\
 |p(z)|&\ge |h|^{-L}\left(\frac34-\frac{\theta^2 V_{\rm res}}{2J}\right)
 \ge 0.7\exp(L\theta^2/4).\label{eq:growthlower}
\end{align}
The first bound takes the real part inside the modulus of the expectation. It uses $\Pr_0(A)\ge3/4$ by Markov's inequality and integrality of the cost, $\cos v\ge1-v^2/2$, and Eq.~\eqref{eq:groupC}. For the second, $\theta^2 V_{\rm res}/J\le1/16$ and $-\ln|h|\ge(1-u^2)\sin^2\theta/2\ge\theta^2/4$ for $u\le1/2$, $\theta\le1/4$.

\smpar{The degree paid for by communication.}
Set $k=\lfloor L\theta/32\rfloor$ and suppose $b\le n(k+1)/12$. Lemma~\ref{lem:coeff} bounds total absolute mass and so applies to the complex statistic in Eq.~\eqref{eq:complexread}. Padding and averaging over the fixed history law preserve its bound. For $j>k$,
\[
 |[f^j]p(f)|\le 2^b\left(\frac{4eL}{dj}\right)^j\le d^{-j/4}.
\]
Indeed, $2^b\le d^{j/12}$ and $4eL/(dj)\le128e/(d\theta)=O_{C'}(d^{-1/2})\le d^{-1/3}$ uniformly for large $d$, since $V_{\rm res}/J\le4\ell L\le4C'd$. The degree-$k$ truncation $p_{\le k}$ has error at most $d^{-1/4}/(1-d^{-1/4})=o(1)$ on the closed unit disk. It has modulus at most two on $[-1,1]$ because the full polynomial is bounded by one on this physical interval.

On $|w|=1$ the polynomial $w^k p_{\le k}((w+w^{-1})/2)$ is therefore bounded by two. The maximum modulus principle extends the bound to the disk. Choose a root of $w+w^{-1}=2z$ with $|w|\le1$. Then $|w|^{-1}\le |z|+\sqrt{1+|z|^2}\le e^{|z|}$. As $|z|\le2\theta\le1/2$,
\[
 |p(z)|\le 2e^{k|z|}+o(1)\le 2\exp(L\theta^2/16)+o(1).
\]
For $L\theta^2\ge8$ this contradicts Eq.~\eqref{eq:growthlower}. Hence $4\beta/J\ge b>n(k+1)/12$ in this range, and
\[
 \beta=\Omega(nJL\theta)=\Omega\!\left(\frac{nN}{\sqrt{1+\ell L}}\right).
\]
If $L\theta^2<8$, then $L<128(1+V_{\rm res}/J)\le512(1+\ell L)$. The fixed-fraction bound of Corollary~\ref{cor:localinfo} at $\alpha_0$ suffices. This completes the proof of Theorem~\ref{thm:precision}.\hfill$\square$

The cost changes scale around $\ell L=1$, when the allowed residual variance per group is of order one. For a fixed positive loss, increasing $L$ saves a factor of order $\sqrt L$. For $L=N$ and $\ell=N^{-1/2}$ the allowed rms error in $K$ is still of order $N^{1/4}$, even as the retained fraction tends to one. In that regime the cost is of order $nN^{3/4}$. At zero loss Bob must resolve even adjacent counts, which have opposite parities.

\smpar{Reading the deficit at large budgets.}
For $L=N$ and $b\gtrsim n\sqrt N$, let $I^*(b,N)$ denote the optimal Fisher information with feedback under a hard cap $B\le b$ or an expected cost constraint $\mathbb E_0B\le b$. For either convention, Theorem~\ref{thm:precision} gives
\[
 1+J-I^*(b,N)\asymp 1+(nN/b)^2.
\]
Indeed if the lost fraction exceeds $1/2$ the lower bound on the deficit is immediate. Otherwise invert the lower bound in Eq.~\eqref{eq:precisionsm}, using $J\asymp N$. For the upper bound take $\ell$ a sufficiently large constant times $n^2N/b^2$ and use the pathwise construction in Sec.~\ref{sec:precision} when $\ell\le1/2$. For larger $\ell$ the trivial deficit bound $J$ suffices. One can omit the additive ones if $b=o(nN)$. At $b=nN$ the deficit vanishes exactly. This explains the regularization in Fig.~2(b) of the Letter.

\smsub{Communication budgets near the dimension scale}\label{sec:blocksfi}
We now extend the feedback bound of Theorem~2 of the Letter to a reset limit $L$ and to adaptive spending. When $N$ approaches $d$, comparing coarse labels before sending anything can improve the information per qubit. We use the model of Sec.~\ref{sec:access}. Write $I^*_{\rm hard}(b,L)$ and $I^*_{\rm mean}(b,L)$ for the suprema with feedback under $B\le b$ on every path and under $\mathbb E_0B\le b$, respectively. For $s\in\{L,N\}$ put
\[
 H_s=\log_2(2+bd/s),\qquad m_s=b/H_s.
\]
\begin{theorem}[Feedback with a reset limit]\label{thm:allbudgets}
Fix $C'>0$. Uniformly for $N\le C'd$, $1\le L\le N$ and $b\ge4n$, up to constants depending only on $C'$,
\begin{align}
 I^*_{\rm hard}(b,L)&\asymp
   \min\{N,\,m_N+\min\{m_L^2,b\sqrt L/n\}\},\label{eq:hardall}\\
 I^*_{\rm mean}(b,L)&\asymp
   \min\{N,\,m_N+b\sqrt L/n\}.\label{eq:meanall}
\end{align}
For $L=N$ the first expression is of order $\min\{N,m_N^2\}$.
\end{theorem}
In particular, for $N\le d^{1-\gamma}$ and $4n\le b\le nN$, $H_s\asymp_\gamma n$. Writing $r=b/n$, the two orders reduce to $\min\{N,r^2,r\sqrt L\}$ and $\min\{N,r\sqrt L\}$. At $b\ge nN$ direct transmission is exact. With $N=L=d$ and $b=4n$, by contrast, the optimum under a hard cap is of order $(n/\log n)^2$.

\smpar{Full access under a hard cap.}
A short proof of the upper bound in this case follows from Eq.~\eqref{eq:degreeFI}. Take $k=\min\{N,\lceil16m_N\rceil\}$ and write $x=bd/N\ge b/C'$. For $j>k$ and $x$ large,
\[
 jd/(2eN)\ge 8x/[e\log_2(2+x)]\ge \sqrt{2+x}.
\]
The same geometric sum gives $\tau\le 2^{1-7b}$. This proves the claimed upper bound, with bounded dimensions covered by increasing the constant. The general converse is in Sec.~\ref{sec:adaptivefi}.

\smpar{Communication after comparing labels.}
Partition each register into subspaces of equal dimension $D$, a power of two. Measure the subspace label at each laboratory and compare the labels classically as in Sec.~\ref{sec:screen}. At zero they agree with probability $D/d$. In a matching subspace the normalized state is the same family in dimension $D$, with parameter
\[
 g(f)=\frac{fd(D+1)}{D(d+1)+f(d-D)},\qquad g'(0)\ge1 .
\]
This follows by restricting the identity and swap to the common block. Given the label record, the matching inputs remain independent. We may keep only the information conditional on the labels, averaged over their null law, since the labels contribute nonnegative information of their own.

Take $s=L$ and target $a=\lfloor c\min\{s,m_s^2\}\rfloor$ matches for a small fixed $c>0$. If this rounds to zero, sending a single register suffices up to constants. Otherwise take the smallest power of two $D\ge\max\{2,2ad/s\}$. It is at most $d$ for $c\le1/2$. The mean number of matches is at least $2a$, so the chance of obtaining $a$ of them is at least $1-e^{-a/4}$. Record failure if there are too few. On success apply the clock to the first $a$ matches with $q=\lceil\sqrt a\rceil$. It gives $\Omega(a)$ information by Sec.~\ref{sec:budgetfi} and the chain rule for $g$. The cost on every path is
\[
 O\big(\sqrt a\,(\log_2 D+\log_2(2a))\big)=O_{C'}(\sqrt a\,H_s)\le b .
\]
Indeed $a\le b^2$, $d/s\ge1/C'$ and $D\le4+4ad/s$, so both logarithms are $O_{C'}(H_s)$. Choose $c$ after fixing these constants. This proves the lower bound for full access under a hard cap.

Alternatively take $s=N$ and $a=\lfloor c\min\{N,m_N\}\rfloor$. Compare labels one pair at a time and directly send the reduced register on each of the first $a$ matches. Bob measures the swap immediately. The cost is $a\log_2 D\le b$ and the information is $\Omega(a)$. This procedure works even with $L=1$ and uses replies to decide whether to send.

\smpar{Spending the budget across batches.}
A complete batch of $L$ pairs costs at most $C_1n\sqrt L$ to read with information $\Omega(L)$ by Lemma~\ref{lem:batch}. For $b\ge C_1n\sqrt L$, use as many complete batches as both caps allow, giving $\Omega(\min\{N,b\sqrt L/n\})$ information. For smaller $b$, $\min\{m_L^2,b\sqrt L/n\}\le C_1\min\{m_L^2,L\}$, covered by the first matching procedure. Choosing the better of the applicable protocol and the sequential one proves the lower bound in Eq.~\eqref{eq:hardall}.

Under a mean constraint, reading all batches including a possible final short one costs at most $C_2nN/\sqrt L$ with information $\Omega(N)$. Run this experiment with independent probability $\min\{1,b\sqrt L/(C_2 nN)\}$, retaining the coin in the record. Information and expected cost both scale by that probability. Together with sequential comparison this proves the lower bound in Eq.~\eqref{eq:meanall}.

\smsub{An upper bound for adaptive spending}\label{sec:adaptivefi}
We prove the remaining converses in Theorem~\ref{thm:allbudgets}. Applying a hard cap separately to each batch would charge the same budget many times. Conditioning on a particular realized cost would also change the outcome probabilities. Instead we bound all outcomes in a cost interval at their original weights. Whether the protocol reaches that interval is already constrained by the paths that stopped earlier.

\smpar{A sum of experiments with fixed histories.}
Group complete batches as in Sec.~\ref{sec:twoconstraints}. End a group at the first complete reset at which at least $L$ new pairs have been touched in the group, or at termination. Include all remaining operations in the last group if all $N$ pairs have been used. Pad to $G=\lceil N/L\rceil$ groups with $t=2L$ slots each. Each group starts with fresh inputs and classical history $h$. With $H_g$ the history at its start and $y$ its full local transcript, form the measure
\[
 P_f(g,dh,dy)=P_0^{H_g}(dh)\,P_f^{(g)}(dy\mid h).
\]
Only the conditional experiment varies with $f$. This measure has mass $G$. Its integrated squared score equals the information of the complete transcript at zero by the conditional score identity in Eq.~\eqref{eq:group-score}, hence dominates $I_Y$. If $T$ is the cost of the indicated group then $\int T\,dP_0=\mathbb E_0 B\le b$. Write $x=d/t\ge1/(2C')$, so $G\le4C'x$. For any real $a>0$, Lemma~\ref{lem:coeff} gives
\begin{equation}\label{eq:groupcoeffFI}
 \big\|[f^j]\big(P_f|_{\{T<a\}}\big)\big\|_1\le G\,2^a(2/x)^j/j! .
\end{equation}
We use arbitrary finite partitions within each cost interval. All estimates below are uniform in these partitions. Common support follows from the finite sign mixture, so a null set of histories stays null throughout the interior. Paths of unbounded cost can be included by counting the disjoint intervals, since termination holds almost surely.

\smpar{The first cost interval.}
For $k\ge1$ define $b_k=k\log_2(2+kx)$, and put $b_*=H_N/2$. For a cell of mass $p(f)$ set $D_p=\sum_{j\ge2}|[f^j]p(f)|$. Nonnegativity at a displacement $h\le1$ opposite to the slope gives $h|p'(0)|\le p(0)+h^2D_p$. Taking $h=\min\{1,|p'(0)|/(2D_p)\}$ when both numerator and denominator are nonzero yields
\[
 \frac{p'(0)^2}{p(0)}\le2|p'(0)|+4D_p\le2p(0)+6D_p.
\]
The limiting cases follow directly. On $T<\min\{b_1,b_*\}$ sum the first bound using Eq.~\eqref{eq:groupcoeffFI}. This gives $O_{C'}(G2^{b_*}/x)=O_{C'}(m_N)$, since $G/x\le4N/d$ and $\sqrt{2+z}\log_2(2+z)/z$ is bounded for $z=bd/N\ge4/C'$. If $b_*<b_1$, the remaining interval $b_*\le T<b_1$ has mass at zero at most $b/b_*$. Here $\sum_p D_p=O_{C'}(G2^{b_1}/x^2)=O_{C'}(1)$. The second bound therefore suffices as $m_N$ is bounded below.

\smpar{Reaching a given cost.}
Use the trigonometric parameter $f=\sin\theta$ and set
\[
 A_k(\theta)=P_{\sin\theta}\{T\ge b_k\},\qquad
 R_k=\sup_{|\theta|\le\pi}\frac{A_k(\theta)}{(1+k|\theta|)^4}.
\]
For $k=1$ expand the complement of $A_1$. Its odd terms cancel in the sum at $\pm\theta$, and the terms of order at least two have total absolute mass $O_{C'}(1)$ as above. Thus $A_1(\theta)\le A_1(\theta)+A_1(-\theta)\le2A_1(0)+O_{C'}(1)$. In particular $b_1R_1=O_{C'}(b)$ since $b_1=O(n)$.

We will sum over $k=1,\rho,\rho^2,\ldots$ for a sufficiently large fixed integer $\rho$. For localization take
\[
 W_k(\theta)=\left|k^{-1}\sum_{a=0}^{k-1}e^{ia\theta}\right|^4.
\]
This even polynomial has degree $2(k-1)$, $W_k(0)=1$, and $W_k(\theta)\le C(1+k|\theta|)^{-4}$ on $[-\pi,\pi]$ by the geometric sum formula. It is at least $(2/\pi)^4$ for $|\theta|\le1/k$.

We need the following derivative estimate. Take $U=W_k A_k$ or the vector $U=(W_k(\theta)p_y(\sin\theta))_y$ for cells of $b_k\le T<b_{\rho k}$. For $a=0,1,2,3$,
\begin{equation}\label{eq:localizedFI}
 \sup_\theta\|U^{(a)}(\theta)\|_1
       \le C_\rho k^a(R_k+k^{-10}).
\end{equation}
For $W_k A_k$ the constant is independent of $\rho$. Here and below constants may depend on $C'$. Indeed $\sup_\theta\|U\|_1\le C R_k$. In the scalar case expand $A_k$ as $G$ minus the mass of $T<b_k$. Write $\sigma=1$ in this case and $\sigma=\rho$ in the vector case. Before multiplying by the window truncate the polynomial in $\sin\theta$ at degree $Mk$ for a large integer $M=M(\sigma,C')$. By Eq.~\eqref{eq:groupcoeffFI} the discarded part after multiplication, including up to three derivatives, has norm at most
\[
 C G(2+\sigma kx)^{\sigma k}
          \sum_{j>Mk} j^3(2e/(jx))^j=O_{\sigma,C'}(k^{-10}).
\]
For this estimate $W_k\sin^j\theta$ has degree at most $j+2k$ and sup norm at most one, so the scalar Bernstein inequality controls its derivatives. Choose $M\ge4\sigma+20$ large enough that $jx/(2e)\ge\sqrt{2+\sigma kx}$ throughout the tail. The resulting geometric sum absorbs $G\le4C'x$ and all fixed powers of $k$ in the bound. Apply Bernstein again to every scalar projection of the remaining polynomial of degree at most $(M+2)k$, using duality between $\ell^1$ and $\ell^\infty$. This proves Eq.~\eqref{eq:localizedFI}.

\smpar{A summable continuation bound.}
For $|\theta|\le1/k$, use $U=W_kA_k$ and $U(\theta)\le U(\theta)+U(-\theta)$. The linear terms cancel. Taylor's formula and the lower bound on the window give
\[
 A_{\rho k}(\theta)\le A_k(\theta)\le
 C A_k(0)+C(k\theta)^2(R_k+k^{-10}).
\]
Divide by $(1+\rho k|\theta|)^4$. For $|\theta|>1/k$ the ratio $(1+k|\theta|)/(1+\rho k|\theta|)$ is at most $2/\rho$. Hence
\[
 R_{\rho k}\le C A_k(0)+C\rho^{-2}(R_k+k^{-10})
\]
with $C$ independent of $\rho$. Multiply by $b_{\rho k}\le\rho(1+\log_2\rho)b_k$ and choose $\rho$ so the coefficient of $b_kR_k$ is at most $1/2$. Since the $b_k$ on this grid at least double, $\sum_k b_k A_k(0)\le2\int T\,dP_0$. Also $\sum_k b_k k^{-10}=O(n)$ because $x\le d$. Summation over finite prefixes and then passage to the limit give
\begin{equation}\label{eq:spendsum}
 \sum_{k=1,\rho,\ldots} b_k(R_k+k^{-10})=O(b).
\end{equation}

\smpar{Information in one interval.}
In the vector case $U_y(0)=p_y(0)$ and $U_y'(0)=p_y'(0)$. Nonnegativity and Taylor's formula on $[-1/k,1/k]$ give
\[
 \frac{U_y'(0)^2}{U_y(0)}
 \le4k^2 U_y(0)+2\sup_{|\theta|\le1/k}|U_y''(\theta)|.
\]
Indeed take a step opposite the slope of size $|U_y'(0)|/\sup|U_y''|$ if this fits, and $1/k$ otherwise. The sum of the individual suprema is at most $\|U''(0)\|_1+\int_{-1/k}^{1/k}\|U'''(\theta)\|_1\,d\theta$. By Eq.~\eqref{eq:localizedFI} the information of the interval is therefore $O_\rho(k^2(R_k+k^{-10}))$.

\smpar{Last interval and summation.}
Let $K_*$ be the last grid point at most $\sqrt t$, also requiring $b_{K_*}\le b$ in the hard case. It exists since $b\ge4n$. If $\rho K_*\le\sqrt t$, the hard cap makes the last ordinary interval exhaustive. Otherwise combine all $T\ge b_{K_*}$ into one region, keeping the individual outcomes. For the $t$ auxiliary signs $\xi_i$ of Sec.~\ref{sec:twoconstraints}, let $S=\sum_i\xi_i$. In each group the likelihood before taking the record is $\prod_i(1+\xi_i\sin\theta)$ with first two derivatives $S$ and $S^2-t$ at zero. Conditional Jensen thus bounds the information in that region by
\[
 \int_{\{T\ge b_{K_*}\}} S^2\,d\widetilde P_0
     =t A_{K_*}(0)+A_{K_*}''(0)
     =O_\rho(K_*^2(R_{K_*}+K_*^{-10})),
\]
where $\widetilde P_0$ includes the signs. The last step uses $t<\rho^2 K_*^2$, Eq.~\eqref{eq:localizedFI} for $W_{K_*} A_{K_*}$ and $|W_{K_*}''(0)|=O(K_*^2)$.

Now $k^2/b_k=k/\log_2(2+kx)$ increases with $k$. Equation~\eqref{eq:spendsum} bounds the information above the first threshold by
\[
 O\!\left(\frac{b K_*}{\log_2(2+K_* x)}\right)
 =O_{C'}(b\sqrt L/n),
\]
since $\log_2(2+d/\sqrt{2L})\asymp_{C'}n$. With a hard cap, $K_*\log_2(2+K_*x)\le b$ implies $K_*\le2b/\log_2(2+bx)$ for large $bx$, by substitution. Monotonicity gives the additional bound $O(b^2/\log_2^2(2+bx))=O(m_L^2)$, adjusting constants for bounded $bx$. Add the first interval and use $I_Y\le J$. This completes the proof of Theorem~\ref{thm:allbudgets}.\hfill$\square$

\smhead{Further Physical Applications}\label{sec:D}\label{sec:applications}
We return to the pairing question in Sec.~\ref{sec:model}. The same operation also tests for entanglement and measures a spatial symmetry. Each application has a different promise on the input.

\smsub{State comparison and correlations between laboratories}\label{sec:baseline}

As in Sec.~\ref{sec:model}, a large swap mean can arise simply because the two local states
are similar. Pair Alice's register with Bob's from another independent
run to measure this background. Subtracting it from the original
mean gives the connected swap signal
\[
 C_F(\rho)=\tr(F\rho)-\tr(\rho_A\rho_B)
 =\frac1d\sum_{A\in\mathcal P_n}
 \big[\langle A\otimes A\rangle-
 \langle A\otimes I\rangle\langle I\otimes A\rangle\big].
\]
Here $\mathcal P_n=\{I,X,Y,Z\}^{\otimes n}$. The expansion follows from
$F=d^{-1}\sum_{A\in\mathcal P_n}A\otimes A$ by Pauli orthogonality.
The signal vanishes on product states and can be nonzero on separable
states. A zero value alone cannot certify independence. For example,
the equal mixture of $|0+\rangle$ and $|1-\rangle$ has maximally mixed
marginals, swap mean $1/2$ and perfect $Z\otimes X$ correlation.

For $L\ge2$ use disjoint pools to estimate the two means. In the
second pool take $A_{2i-1}$ and $B_{2i}$ from disjoint pairs of
runs, discarding the other halves. These effective copies of
$\rho_A\otimes\rho_B$ are independent. With effective batch cap
$\lfloor L/2\rfloor$, tolerance $\eps/2$ and failure budget $\delta/2$
per estimate, the cost and the required copy cap change by at most
constant factors. Direct transmission also suffices in the strictly
one-way model. For both families in Eq.~\eqref{eq:mub} the background
is $1/d$, so $C_F=(1-1/d)f$. The alternatives in item~1 of
Theorem~\ref{thm:main} therefore give matching lower bounds in both
communication models.

\smsub{Distributed entanglement detection}\label{sec:negative}\label{sec:werner}

For any product state, $\tr[F(\alpha\otimes\beta)]=\tr(\alpha\beta)\ge0$.
By convexity, a negative swap mean certifies entanglement. A maximally entangled
state can have a positive swap mean, as the symmetric vector
$d^{-1/2}\sum_j|jj\rangle$ illustrates. Consider the promise
\[
 H_0:\quad\tr(F\rho)\ge0,\qquad H_1:\quad\tr(F\rho)\le-\eps .
\]
To obtain the upper bounds, estimate the mean to $\eps/3$ and compare
with $-\eps/2$. For the converse take $\sigma_0,\sigma_{-a}$ from
Eq.~\eqref{eq:mub}, with $a=5\eps$. Their swap means are $1/d$ and
$1/d-a(1-1/d)\le-\eps$ when $0<\eps\le1/5$ and $d\ge1/\eps$.
The feedback argument in Sec.~\ref{sec:cut-converse} already applies to
either sign. Here we prove that under the one-way rules of
Sec.~\ref{sec:oneway}, every test with both errors at most $\delta$
satisfies
\begin{equation}\label{eq:negativeoneway}
 \mathbb E_0 B+a(1-1/d)N
 \ \ge\ (1-a/d)u\left[\log_2\frac{du}{3eN}\right]_+,\qquad
 u=\frac{(1-2\delta)\ln((1-\delta)/\delta)}{a^2}.
\end{equation}
The null input here is separable, so restricting $H_0$ to separable
states leaves the lower bound intact.

For positive $f$, knowing the earlier preparation labels sufficed to
simulate Bob's earlier registers. A decomposition of $\sigma_{-a}$
into product preparations would contradict its negative swap mean.
We use a classical record and an occasional qubit instead. We will
bound the information about these records required for a successful
test, then deduct the contribution of the extra qubits.

\smpar{Simulating earlier registers.}\label{sec:simnegative}
Let $Q$ denote Alice's concatenated message, with
$S(Q)_c\le B(c)\ln 2$ conditional on her classical record $c$.
Write $\pi_d=I/d$. The channel with normalized Choi state $\sigma_f$ is
\begin{equation}\label{eq:onewaychannel}
 \mathcal T_f(X)=\pi_d\tr X+(f/d)(X^T-\operatorname{diag}X).
\end{equation}
Here $\operatorname{diag}$ keeps only the diagonal. Positivity of
$\sigma_f$ and its maximally mixed input marginal give complete
positivity and trace preservation. To represent the experiment, apply
Alice's instrument to one half of each of $N$ maximally entangled pairs.
The other halves are reference registers $C^N$. Conditioned on $c$,
the state on $QC^N$ is independent of the hypothesis. Applying
$\mathcal T_{-a}$ or $\mathcal T_0$ to the references now gives Bob's
input and the message jointly, since the two operations commute.
The maximally entangled pairs in this representation are part of the
proof and supply no resource to the protocol.

\begin{samepage}
\begin{lemma}[Channel simulation with an occasional qubit]\label{lem:refinement}
For $0\le a\le1$, $\mathcal T_{-a}$ factors through a classical outcome
$Z$ and a register $Q'$ that is a qubit with probability $a(1-1/d)$
and trivial otherwise. The component flag in $Z$ is independent of the
input. With probability $1-a/d$, $Z$ also specifies an orthonormal
pair of vectors, called a frame. The simulation is exact in the
presence of an arbitrary reference.
\end{lemma}
\end{samepage}
\begin{proof}
Decompose the normalized Choi state as
\[
 \sigma_{-a}
 = (1-a)\frac{I}{d^2}
 + a(1-1/d)\frac{I-F}{d(d-1)}
 + \frac{a}{d}\frac{P}{d}.
\]
Each component has first marginal $\pi_d$, so the component flag may
be sampled independently of the input. The last channel measures
in the computational basis and sends its label to the preparation map.
For the first two components, choose the instrument with POVM density
$(d/2)P_S^T$ relative to a uniform orthonormal frame $S=(v,w)$,
where $P_S=|v\rangle\langle v|+|w\rangle\langle w|$. This integrates
to $I$. In the first component discard the postmeasurement system and
prepare $\pi_d$. In the second component retain a qubit via the Kraus
density
\[
 K_S=\sqrt{d/2}\bigl(|0\rangle\langle\bar v|
                       +|1\rangle\langle\bar w|\bigr)
\]
and later apply the isometry $|0\rangle\mapsto |w\rangle$,
$|1\rangle\mapsto-|v\rangle$. On a normalized maximally entangled
vector this produces $(|vw\rangle-|wv\rangle)/\sqrt2$.
Averaging its projector gives $(I-F)/[d(d-1)]$ by unitary invariance.
Equivalently, a common diagonal phase average removes cross terms
between distinct unordered index pairs in the antisymmetric basis,
and permutations equalize the remaining weights.

The output $Z$ records the component and the classical outcome.
The frame isometry uses $Q'$ only in the second component.
Averaging gives the stated Choi matrix, hence the channel identity
also holds on inputs correlated with a memory.
\end{proof}

\smpar{What a useful message must predict.}\label{sec:framenegative}
Let $R$ be any quantum memory correlated with a $d$-dimensional
reference $C$ in state $\xi_{RC}=\xi$. Define
\[
 r(\xi)=\frac1d\left\|(\xi_R^{-1/4}\otimes I)\xi
                  (\xi_R^{-1/4}\otimes I)\right\|_2^2,\qquad
 \varphi_2(x)=x[\ln(dx/(3e))]_+,\quad \varphi_2(0)=0 ,
\]
with inverses on the support and the Hilbert--Schmidt norm.
One quantity controls both the distinguishability of the channel
outputs and the ability to recognize the frame.

\begin{lemma}[Recovery and the frame test]\label{lem:frame}
Let $\zeta=(\operatorname{id}_R\otimes\mathcal T_{-a})(\xi)$, $Y=\xi_R\otimes\pi_d$. Let $Z$ be the classical output when the instrument of Lemma~\ref{lem:refinement} acts on $C$. Then $0\le r(\xi)\le1$ and
\[
 D(\zeta\Vert Y)\le a^2 r(\xi),\qquad
 I(R:Z)\ge(1-a/d)\varphi_2(r(\xi)).
\]
\end{lemma}
\begin{proof}
\emph{Channel output.} We first verify that
\begin{equation}
 D(\zeta\Vert Y)\le
  \|Y^{-1/4}(\zeta-Y)Y^{-1/4}\|_2^2
  \le a^2 r(\xi).
 \label{eq:onewaymetric}
\end{equation}
The second step follows from Eq.~\eqref{eq:onewaychannel}, since the
transpose on $C$ preserves the Hilbert--Schmidt norm, deleting the
diagonal contracts it, and the two weights on the output contribute
$\sqrt d$ before squaring.

For completeness, set $\Delta=\zeta-Y$, $Y_t=Y+t\Delta$ and
$g(t)=D(Y_t\Vert Y)$. Then $g(0)=g'(0)=0$. Differentiating the integral
representation of the logarithm, in an eigenbasis of $Y_t$ with
eigenvalues $x_j>0$ for $0\le t<1$, gives
\[
 g''(t)=\sum_{j,k}|\Delta_{jk}|^2
 \frac{\ln x_j-\ln x_k}{x_j-x_k}
 \le\operatorname{Tr}(\Delta Y_t^{-1/2}\Delta Y_t^{-1/2})
 \le\frac{\operatorname{Tr}(\Delta Y^{-1/2}\Delta Y^{-1/2})}{1-t}.
\]
Use the continuous divided difference at equal arguments. The first
bound follows from $|\sinh x|\ge |x|$. The second follows from
$Y_t\ge(1-t)Y$, operator antitonicity of the inverse square root,
and monotonicity of $\operatorname{Tr}(\Delta A\Delta B)$ in each
positive argument. Integrating against $1-t$ proves the first step
of Eq.~\eqref{eq:onewaymetric}, including singular endpoints by continuity.

\emph{Recovery.}
By the pretty-good recovery identity of Berta, Coles and
Wehner~\cite{bcw}, $r(\xi)$ is the overlap with a maximally entangled
state after a suitable decoding of $R$.
To check the normalization, work on the support of $\xi_R$. In an eigenbasis of $\xi_R$ with positive
eigenvalues $s_j$, write $\xi=\sum_{j,k}|j\rangle\langle k|\otimes A_{jk}$.
The decoder $\mathcal R:R\to C'$ specified by
\[
 \mathcal R(|j\rangle\langle k|)=
 \frac{A_{kj}^T}{\sqrt{s_js_k}}
\]
has positive Choi matrix, the full transpose of $\xi$ conjugated by
$\xi_R^{-1/2}\otimes I$, and is trace preserving on the support.
For $\gamma=(\mathcal R\otimes\operatorname{id}_C)(\xi)$,
\[
 \operatorname{Tr}(\Phi\gamma)=
 \frac1d\sum_{j,k}\frac{\operatorname{Tr}(A_{kj}A_{jk})}
 {\sqrt{s_js_k}}=r(\xi)\in[0,1].
\]

\emph{Frame test.}
Decode $R$ into $C'$ and test whether $C'$ lies in the span of
the two recorded vectors. This test uses only $C'$ and $Z$.
In either frame component the averaged effect on $C'C$ before
the frame measurement is
\[
 G_2=\frac d2\,\mathbb E_S\,P_S\otimes P_S^T
   =\Phi+\frac{2d-1}{d^2-1}(I-\Phi).
\]
Indeed the average before partial transposition commutes with every
$V\otimes V$, hence lies in the span of $I$ and $F$. To see the last
fact directly, diagonal phases and permutations restrict its terms to
$|jj\rangle\langle jj|$, $|jk\rangle\langle jk|$ and
$|jk\rangle\langle kj|$ with common coefficients in each class for
$j\ne k$. Invariance under a two-coordinate Hadamard rotation forces
the first coefficient to be the sum of the other two. The displayed
identity now follows from $\operatorname{Tr}G_2=2d$ and
$\operatorname{Tr}(\Phi G_2)=1$. Thus the pass probability is at least
$r(\xi)$. For a product of the memory and frame marginals,
perform the same test on the product of the decoded marginal
and $\xi_C$. Its singlet overlap is at most $1/d$, so the
pass probability is at most
\[
 \frac1d+\left(1-\frac1d\right)\frac{2d-1}{d^2-1}
 =\frac3{d+1}\le\frac3d.
\]
The binary relative entropy bound of Sec.~\ref{sec:oneway} gives
at least $\varphi_2(r(\xi))$ nats of mutual information in each
frame component. Their total weight is $1-a/d$, with a flag independent of the memory.
\end{proof}

A finite set of frames suffices. Use the uniform reference measure
on unordered pairs of distinct vectors in a uniformly chosen basis
of a complete set of mutually unbiased bases \cite{mub}. The wedge
vectors of each basis form an orthonormal basis of the
antisymmetric subspace.
For the frame test, write $D_0=(I+F)/(d+1)$ for the mean equality
projector from Sec.~\ref{sec:families}. Counting terms with equal
and distinct vector indices gives
\[
 \frac d2\mathbb E_S P_S\otimes P_S
   =D_0+\frac{I-D_0}{d-1}.
\]
Partial transposition gives the same $G_2$. Thus the finite
instrument has both required moments.

\smpar{Accounting for the extra qubits.}\label{sec:entropynegative}
Apply the simulation to the references in order. At fixed $c$, write
$Z_i,Q_i'$ for its outputs and $R_i=Q Q'_{<i}$. The retained qubits
may help predict later frame outcomes.

\begin{lemma}[Entropy cost of the extra qubits]\label{lem:debit}
For every such $c$ outside a null set, with all entropies evaluated conditionally on $c$,
\[
 \sum_{i=1}^N I(R_i:Z_i\mid Z_{<i})\le S(Q)+Na(1-1/d)\ln 2 .
\]
\end{lemma}
\begin{proof}
Set $s_i=S(Q Q'_{\le i}\mid Z_{\le i})$. Then $s_0=S(Q)$ and $s_N\ge0$ because the conditioning register is classical. Since the instrument acts only on $C_i$, discarding its outputs preserves the earlier memory marginal. The chain rule gives
\begin{align*}
 I(R_i:Z_i\mid Z_{<i})
 &=s_{i-1}-S(R_i\mid Z_{\le i})\\
 &=s_{i-1}-s_i+S(Q'_i\mid R_i Z_{\le i}) .
\end{align*}
Conditioning on $R_i$ can only reduce the last entropy. Given $Z_{\le i}$ the output $Q'_i$ is trivial except on the flagged component, where its entropy is at most $\ln 2$. Thus the last term is at most $a(1-1/d)\ln 2$. Sum over $i$ and telescope.
\end{proof}

Fix $c$ and $h=Z_{<i}$, and let $\xi^{c,h}$ be the state of $R_iC_i$
immediately before the $i$th channel. Write $\zeta^{c,h}$ for its
output on $R_i B_i$ under the alternative, and $\Omega_f$ for the
joint state of the record, message and Bob's inputs. The null state
at fixed $c$ is $\omega_Q^c\otimes\pi_d^{\otimes N}$.
By Lemma~\ref{lem:refinement}, $Z_{<i}Q'_{<i}$ can generate $B_{<i}$,
so conditioning on the former can only decrease the conditional
entropy of $B_i$. As in Eq.~\eqref{eq:chainpgm}, we obtain
\begin{align*}
 D(\Omega_{-a}\Vert\Omega_0)
 &=\sum_i\mathbb E_c[\ln d-S(B_i\mid QB_{<i})_c]\\
 &\le \sum_i\mathbb E_{c,h}
 D(\zeta^{c,h}\Vert \xi^{c,h}_{R_i}\otimes\pi_d)
 \le a^2 U,\qquad
 U=\sum_i\mathbb E_{c,h} r(\xi^{c,h}).
\end{align*}
Here the entropy in the first line is evaluated under the alternative.
The decision requires $U\ge u$ by binary data processing.
Applying the second bound of Lemma~\ref{lem:frame} to the same
conditional states, using convexity and monotonicity of $\varphi_2$,
then applying Lemma~\ref{lem:debit}, gives
\[
 (1-a/d)N\varphi_2(u/N)
 \le\sum_i\mathbb E_c I(R_i:Z_i\mid Z_{<i})_c
 \le [\mathbb E_0 B+Na(1-1/d)]\ln 2.
\]
This proves Eq.~\eqref{eq:negativeoneway}. At the copy cap of
Theorem~\ref{thm:main}, the extra qubits supply at most $O(\eps N)$
bits while the test requires $\Omega_C(nN)$ bits. This completes
the one-way bound for the negative witness.

\smpar{Separability under a Werner promise.}

For a general input the test above detects entanglement only along
one direction. For Werner states~\cite{werner} it decides separability
at a specified trace-distance gap. Write $P_\pm=(I\pm F)/2$ and
\[
 \omega_x=\frac{1+x}{2}\frac{P_+}{\tr P_+}
          +\frac{1-x}{2}\frac{P_-}{\tr P_-},\qquad -1\le x\le1.
\]
Apply the same Haar unitary in the two laboratories, with fresh
shared randomness on every run, then forget the unitary.
The resulting twirl sends any input $\rho$ to $\omega_x$ with
$x=\tr(F\rho)$. Invariance under $U\otimes U$ fixes the two sectors
as in the frame test, and preservation of the swap mean fixes
their weights. For $x\ge0$ this state can be obtained by twirling
a pure product with squared overlap $x$.

For $x<0$, any state $\tau$ with positive partial transpose (PPT)
has $\tr(F\tau)=d\tr(\Phi\tau^\Gamma)\ge0$. Since
$\|F\|_\infty=1$, $\tfrac12\|\omega_x-\tau\|_1\ge -x/2$.
The separable state $\omega_0$ attains that distance by the two
sector weights. Thus
\[
 \min_{\tau\ {\rm separable}}\tfrac12\|\omega_x-\tau\|_1
 =\min_{\tau\ {\rm PPT}}\tfrac12\|\omega_x-\tau\|_1
 =\tfrac12\max\{0,-x\}.
\]
A test on this family for separability versus distance at least
$\eps/2$ solves the preceding witness problem after a free twirl.
This reduction preserves the maximally mixed null input, the copy
cap, the reset rule and the direction of communication. Conversely,
the witness test suffices on the promised family. Both costs in
Eq.~\eqref{eq:law} therefore apply.

\smsub{Reflection of a spin interval}\label{sec:reflection}

Consider a contiguous interval of $2n$ spins, one half on each
processor. Each site can measure its contribution to the total
magnetization and the two records can be added. Reflection of the
interval pairs a spin on one side with its mirror image on the
other. Let $J$ reverse the order of the $n$ spins within one half.
On basis strings $u,v$,
\[
 (I\otimes J)F(I\otimes J)|u,v\rangle=|Jv,Ju\rangle .
\]
Thus partial reflection $\mathcal R$ is a swap conjugated
by a local permutation. It acts trivially outside the interval.
For its mean $Z_{\mathcal R}=\tr(\rho\mathcal R)$ on an arbitrary
interval state $\rho$, the optimal costs in both communication
models equal those for the swap. Indeed $J^2=I$, so the same local
permutation also reduces the swap to reflection.

\smpar{Normalized readout.}
Studies of reflection-protected phases~\cite{elben} also use
\[
 \widetilde Z_{\mathcal R}=\frac{Z_{\mathcal R}}{\sqrt p},\qquad
 p=\frac{\tr\rho_A^2+\tr\rho_B^2}{2}.
\]
The normalization adds a second measurement problem. For
$p\ge1/4$, $L\ge2$ and $d/2\ge\eps^{-2}$, estimating this ratio
has the same worst-case communication orders as Eq.~\eqref{eq:law}
for a sufficiently large copy-cap constant. The inputs range over
interval states satisfying the purity condition. We make no lower
bound claim for ground states of a specified Hamiltonian or for
identifying a phase under a model promise.

Use a separate pool to measure local swaps between pairs of fresh
runs. The two signs in a pair can be correlated. Their average lies
in $[-1,1]$ and has mean $p$, and their measurement costs no quantum
communication. Clip the resulting estimate $\widehat p$ to $[1/4,1]$.
Since $|Z_{\mathcal R}|\le1$, the mean value theorem gives
\[
 \left|\frac{\widehat Z}{\sqrt{\widehat p}}
       -\frac{Z_{\mathcal R}}{\sqrt p}\right|
 \le 2|\widehat Z-Z_{\mathcal R}|+4|\widehat p-p| .
\]
Use tolerances $\eps/4$ and $\eps/8$ for the numerator and purity
respectively, with failure probability at most $\delta/2$ for each.

The hard inputs of Sec.~\ref{sec:families} have small marginal
purities. To increase them while retaining a constant fraction of
the signal, reserve a local level for a known product state.
Work in the relabeled coordinates, put $D=d/2$,
and let $V$ embed a $D$-dimensional register into a subspace
orthogonal to $|0\rangle$. With a fresh shared fair coin per run
the laboratories can turn an input $\omega$ into
\[
 \rho=\tfrac12|0,0\rangle\langle0,0|+
       \tfrac12(V\otimes V)\omega(V\otimes V)^\dagger
\]
without communication or any extra copies. For the hard family
$\omega=\sigma_f$ in dimension $D$ both marginals are $I/D$.
Consequently
\[
 p=(1+D^{-1})/4,\qquad
 \widetilde Z_{\mathcal R}
       =\frac{1+\operatorname{Tr}(F_D\omega)}{\sqrt{1+D^{-1}}}.
\]
Estimating this ratio gives the original swap mean to at most
$\sqrt{2}\eps$ error. In particular the two points $0,5\eps$ give a
ratio gap $5\eps(1-1/D)/\sqrt{1+1/D}>2\eps$ for $D\ge4$.
The reduction uses at most one original copy per transformed
run, respects resets and preserves separability on the nonnegative
half of the path. The lower bounds follow from
Theorem~\ref{thm:main} in dimension $D$, since $\log_2 D=n-1$.

\smpar{Access to only one run at a time.}
The local swap measurement of purity requires two runs in the same
batch. For $L=1$ and $p\ge1/4$, even with unrestricted quantum
communication within a run, the fixed-confidence copy complexity
for small $\eps$ is
\[
 \Theta\!\left(\max\{\eps^{-2},\sqrt d/\eps\}\right).
\]
Measure the numerator globally on individual runs. Estimate each
marginal purity by splitting additional runs into two independent
pools and applying the single-copy inner-product estimator of
Anshu, Landau and Liu~\cite{anshu}. The same clipping argument gives
the upper bound.

For the converse, let $\alpha,\beta$ be two unknown pure
states in a $(d-1)$-dimensional subspace orthogonal to $|0\rangle$.
Write $\omega=(\alpha+\beta)/2$ and $\pi_0=|0\rangle\langle0|$.
On the product input
$\rho=[(\pi_0+\omega)/2]\otimes\pi_0$ in the relabeled coordinates,
\[
 Z_{\mathcal R}=\tfrac12,\qquad p=\tfrac18(5+\operatorname{Tr}\omega^2),
 \qquad
 \operatorname{Tr}(\alpha\beta)=4/\widetilde Z_{\mathcal R}^{\,2}-11.
\]
The inverse has bounded derivative on the physical range.
Thus an estimate of the ratio to accuracy $\eps$ gives a pure-state
overlap estimate to $O(\eps)$ after clipping. Any one-run operation,
including all communication and auxiliary systems, induces a POVM
on the first register because the other register is known.
Two parties separately holding $\alpha$ and $\beta$ can simulate
this POVM using shared randomness. Choose $\pi_0,\alpha,\beta$ with
probabilities $1/2,1/4,1/4$. The chosen party measures locally and
broadcasts the outcome. Only the outcome goes into the simulated
history. At most one copy of either state is consumed per run.
Since the original protocol retains only classical information
between runs, the simulation is exact even for adaptive measurements.
The pure-state lower bound of Ref.~\cite[Theorem~5]{anshu} applies in
dimension $d-1$ for $d\ge4$. For $d=2$ take
$\rho=[s\pi_0+(1-s)|1\rangle\langle1|]\otimes\pi_0$ near $s=1/2$.
The ratio $s/\sqrt{1-s+s^2}$ has nonzero derivative there, so
an accurate estimate would distinguish two Bernoulli biases
$\Theta(\eps)$ apart. This requires $\Omega(\eps^{-2})$ samples.
Consequently, when $d\eps^2\to\infty$,
a second coherent copy changes whether $O(\eps^{-2})$ copies suffice
even with a free quantum link.

\smhead{Resource Limits and Finite-Size Performance}\label{sec:E}
We first remove the quantum channel, then allow transmission after local screening. We close with explicit communication and memory costs for the protocols of Sec.~\ref{sec:A}.

\smsub{Sample cost without a quantum channel}\label{sec:free}

If the two laboratories share no entanglement and exchange only
classical messages, the pairing of registers changes even the
\emph{sample} complexity. At fixed confidence, estimating the
overlap of independent inputs requires
$\Theta(\max\{\eps^{-2},\sqrt d/\eps\})$ copies~\cite{anshu}.
This also holds for the overlap of the marginals of a joint state.
The disjoint pairing of Sec.~\ref{sec:baseline} gives the upper
bound at a factor of two in samples, and product states give the
lower bound. In contrast, estimating the same-run expectation of $F$
or $W$ requires
\[
 \Theta(dH/\eps^2),\qquad H=\ln(1/\delta),
\]
in the worst case, even on separable inputs and with arbitrary
collective local operations and classical interaction.
For instance, at $\eps=d^{-1/2}$ and fixed confidence, marginal
overlap costs $\Theta(d)$ samples while same-run exchange costs
$\Theta(d^2)$.

\smpar{Information without a quantum channel.}
For the local question in Theorem~2 of the Letter we need the source $\rho_f$ at $f=0$. The equality test below gives $J/(d+1)$. Conversely, apply Eq.~\eqref{eq:low-cost-coeff} to the entire experiment with $b=0$ and $t=N$. For the cells of any partition write $D_p=\sum_{j\ge2}|[f^j]p(f)|$. The nonnegativity argument in Sec.~\ref{sec:adaptivefi} gives
\[
 I_Y\le 2\sum_p|p'(0)|+4\sum_pD_p
 \le 4N/d+4(e^{2N/d}-1-2N/d).
\]
This partition-independent bound is $O_{C'}(N/d)$ for $N\le C'd$. The finite-error sample lower bound for unrestricted sample counts uses a different subfamily at an interior point.

\smpar{Where the extra factor of $d$ enters.}
Take $\sigma_f$ from Eq.~\eqref{eq:mub} at the two interior points
$f=1/2$ and $f=1/2+5\eps$, for $0<\eps\le1/20$. The gap in
either mean is $5\eps(1-1/d)>2\eps$. The partial transposes
\[
 \sigma_f^\Gamma=\frac{I+f(d\Phi-P)}{d^2}
\]
are positive and diagonal in the sectors $\Phi,P-\Phi,I-P$.
Only the first two carry information, and their total probability
is $1/d$. Conditional on these sectors the probability of $\Phi$
is $r_f=(1+(d-1)f)/d$. Both values lie in $[1/2,7/8]$. Thus for
the two parameters $f,g$,
\[
 D(\sigma_f^\Gamma\Vert\sigma_g^\Gamma)
 =d^{-1}D_{\rm bin}(r_f\Vert r_g)
 \le\frac{(r_f-r_g)^2}{d\,r_g(1-r_g)}=O(\eps^2/d).
\]
Transposing Bob's part of each measurement effect gives another
valid measurement, since all effects of unassisted local protocols
are PPT. Applied to the transposed states it reproduces the original
outcome law, so even the whole transcript is a processing of the
sector labels. The binary decision requires $\Omega(H)$ relative
entropy. Additivity on independent copies proves the lower bound.

\smpar{A matching local measurement.}
Pick a basis uniformly from a complete set of mutually unbiased
bases and measure both registers in it. The mean equality effect
is $(I+F)/(d+1)$ by Sec.~\ref{sec:families}. For $x=\tr(F\rho)$
the match probability is $(1+x)/(d+1)$, so
\[
 T=(d+1)\mathbf 1_{\rm equal}-1,\qquad
 \mathbb E T=x,\qquad \mathbb E T^2=d+(d-1)x\le2d-1 .
\]
For the source $\rho_f$, shifting one list by a run changes the
probability from $1/d+(1-1/d)f/(d+1)$ to $1/d$.
For $W=F-P$, subtract the computational-basis match probability,
estimated on a separate pool. A median of $O(H)$ independent
averages, each on $O(d/\eps^2)$ runs, suffices by Chebyshev's
inequality and a binomial tail bound.

\smpar{The particular test at independence.}
The interior alternatives above differ from the pair
$\rho_0,\rho_a$ in the Letter, where $a=5\eps$. For the latter
the positive partial transposes have trace distance
$a(d-1)/d^2$, since $V_*^\Gamma=(d^2\Phi-I)/(d+1)$.
A telescoping sum bounds their $k$-copy distance by
$ka(d-1)/d^2$. As in data hiding~\cite{egg,mw}, the transposed
measurement must achieve distance at least $1/3$, giving
$\Omega(d/\eps)$ copies at fixed confidence. With strictly one-way
classical communication Sec.~\ref{sec:oneway} gives the stronger
$\Omega(d/\eps^2)$, attained by the local comparison above. These
arguments leave a gap for interactive classical testing of this pair.

\smsub{Sending qubits only on matching blocks}\label{sec:screen}

An intermediate protocol shows why a bound on expected total
communication must allow screening. Randomly permute the labels
of the common random basis, then divide them into blocks of size
$k=2^b\le d$. Measure and compare only the block labels, preserving
coherence within blocks. When the labels agree, send the $b$-qubit
state within that block to Bob, equivalently teleport it using
$b$ newly distributed Bell pairs. Let $Y$ be the resulting swap
sign on a match and zero otherwise. Distinct basis labels fall
in the same block with probability $(k-1)/(d-1)$. The mean match
effect is therefore
\[
 \Pi_{\rm match}=A I+B_1 F,\qquad
 A=\frac{dk-1}{d^2-1},\qquad B_1=\frac{d-k}{d^2-1}.
\]
Each block-pair projector for a match commutes with $F$.
The mean signed effect is $\Pi_{\rm match} F$, so
\[
 p=\Pr(\mathrm{match})=A+B_1x,\qquad
 \mathbb E Y=B_1+Ax,\qquad
 \operatorname{Var}\!\left(\frac{Y-B_1}{A}\right)
     =\frac{p-(B_1+Ax)^2}{A^2}.
\]
The expected cost is $bp$ qubits per copy. For $d=8$, $b=1$ and
$x=0$ this is $5/21$. Theorem~\ref{thm:cut-test} allows such
screening, including decisions based on previous outcomes.
A different resource model supplies calibrated noisy auxiliary
states to distinguish extremal Werner states from the full records
of local Bell measurements~\cite{cho}. Our accounting charges each
Bell half sent to establish an ideal link.

\smsub{Finite communication, memory and rounds}\label{sec:worked}\label{sec:hardware}

Here the criterion is an additive error bound on every input, with
success probability at least $2/3$. The information fractions in
Sec.~\ref{sec:precision} instead refer to local sensitivity at one
source parameter. For the error criterion we compare two explicit
implementations at $n=20$. All costs count forward qubits, including
those used to distribute Bell pairs. With a teleportation implementation
the same numbers count Bell pairs required.

\smpar{Six equal batches.}
Set $\eps=t^{-1/2}$ and allow at most $6t$ pairs of data registers.
Direct transmission uses only $3t$ pairs. Each measured swap sign
has variance $1-\mu^2$, so their average has mean square error at
most $1/(3t)$. The clock uses all $6t$ pairs. For a batch of $t$
choose
\[
 q_*(t)=\min\{q\in\mathbb Z_{\ge1}:(t-1)\lambda_q\le1\},\qquad
 w(t)=2n+\lceil\log_2t\rceil+1 .
\]
By Eq.~\eqref{eq:batchvariance} each batch has variance at most
$2/t$. Averaging six independent scores attains the same mean
square error bound. Both protocols therefore meet the error
criterion by Chebyshev's inequality. For instance, at $t=48$,
$47\lambda_{10}<0.884$ and the six batches cost
$6\cdot10\cdot47=2820$ qubits. At $t=4096$ the clock already
requires $81{,}920$ coherent data qubits per site.
Table~\ref{tab:finitecost} compares these implementations without
claiming an optimal finite-size threshold.

\begin{table}[htbp]\normalsize
\centering
\caption{Forward qubits at $\eps=t^{-1/2}$. The direct cost is
$3tn$. The coherent cost is $6q_*(t)w(t)$, with $6q_*(t)$ replies.
The last column divides coherent cost by direct cost.}
\label{tab:finitecost}
\begin{tabular}{rrrrr}
\toprule
$t$ & $q$ & Direct & Coherent & Ratio\\
\midrule
16   & 5   & 960       & 1,350  & 1.406\\
48   & 10  & 2,880     & 2,820  & 0.979\\
64   & 12  & 3,840     & 3,384  & 0.881\\
256  & 24  & 15,360    & 7,056  & 0.459\\
1024 & 49  & 61,440    & 14,994 & 0.244\\
4096 & 100 & 245,760   & 31,800 & 0.129\\
\bottomrule
\end{tabular}
\end{table}
\smpar{One batch or several.}
For a specified error $\eps$, take a common cap of
$\lceil6/\eps^2\rceil$ pairs. Direct transmission uses
$\lceil3/\eps^2\rceil$ of them. With full access the clock can
use one batch of size $t=\lceil6/\eps^2\rceil$, paying
$q_*(t)w(t)$ qubits. The variance is at most $2/t\le\eps^2/3$.
Since $\lambda_q\sim\pi^2/(4q^2)$, this takes
$q_*(t)\sim\pi\sqrt6/(2\eps)$ calls as $\eps\to0$.
The leading factor of about $3.85$ counts calls alone. Each call
also carries a data port, Bell halves and control labels.

\begin{table}[htbp]\normalsize
\centering
\caption{Same error and confidence, different link costs. A pair consists of one 20-qubit register per site. The last column counts all transmitted qubits. For direct transmission a call sends one register. For the clock it implements one remote controlled swap.}
\label{tab:errorcost}
\begin{tabular*}{0.96\linewidth}{@{\extracolsep{\fill}}llrrrr}
\toprule
$\eps$ & Protocol & Pairs used & Calls & Qubits per call & Total qubits\\
\midrule
$0.1$  & Direct       & 300 & 300 & 20 & 6,000\\
       & One batch    & 600 & 37 & 51 & 1,887\\
\midrule
$0.01$ & Direct       & 30,000 & 30,000 & 20 & 600,000\\
       & Six batches  & 60,000 & $6\times156$ & 55 & 51,480\\
       & One batch    & 60,000 & 384 & 57 & 21,888\\
\bottomrule
\end{tabular*}
\end{table}

At $t=60{,}000$, $(t-1)\lambda_q$ equals $1.001368$ and $0.996180$
to six decimal places at $q=383$ and $384$, respectively.
Table~\ref{tab:errorcost} gives a cost ratio
$600{,}000/21{,}888\simeq27.41$ between direct transmission and
the single batch. The latter needs $1{,}200{,}000$ data qubits
per site. Bob returns $21{,}888$ classical bits in $384$ rounds.
Alice reports one of $769$ outcomes in a further $10$ classical
bits. With access to $10{,}000$ pairs at a time, six batches
reduce the data memory per site to $200{,}000$ qubits. They use
$936$ replies and six $9$-bit reports. These counts concern the
specified implementation. We claim no optimality for the number
of classical bits or rounds.

Tightening the error by a factor of ten multiplies the direct
cost by $100$. The single-batch cost increases by
$(384/37)(57/51)\simeq11.60$, including the changes in call
count and address width. At $\eps=0.01$, directly sending
all $60{,}000$ of Alice's registers would cost $1{,}200{,}000$ qubits and give
a smaller variance bound. Both comparisons credit the direct
protocol for meeting the target with fewer copies.

\smpar{Holding local sensitivity fixed instead.}
Fix $n=20$, $N=L=65{,}536$ and a budget $b=228{,}000$ qubits. Here we compare the fractions of $J$ retained on $\rho_f$ at $f=0$. Sending $b/n=11{,}400$ registers directly retains $11{,}400/N$ of $J$. Even if Alice encodes all $N$ registers jointly, Eq.~\eqref{eq:sharpone} gives, for $\mathbb E_0 B\le b$,
\[
 \frac{I_Y}{J}\le 1-\frac{nN-b}{a_d N(1-d^{-2})}
 \simeq 0.1739517 < 0.174 .
\]
The clock uses $q=4000$ calls at $2n+1+\lceil\log_2 N\rceil=57$ qubits each, so $B=b$ on every execution. Section~\ref{sec:precision} gives
\[
 \frac{I_Z}{J}\ge \frac{1}{1+(N-1)\lambda_q}
 \simeq 0.9900022 > 0.99 .
\]
Bob sends $228{,}000$ classical bits in $4000$ replies. Alice sends a final $13$-bit report. Each laboratory holds $nN=1{,}310{,}720$ data qubits. Direct transmission would require $\lceil0.99N\rceil$ registers, or $1{,}297{,}620$ qubits, to retain $99\%$. The two tables above use a different criterion, a uniform additive error guarantee.
\end{document}